\documentclass[%
twocolumn,
amsmath,
amssymb,
aps,
prb,
floatfix,
]{revtex4-2}

\usepackage{graphicx}
\usepackage{bm} 
\usepackage{bbold} 
\usepackage{physics}
\usepackage{comment}
\usepackage{hyperref}
\usepackage[dvipsnames]{xcolor}

\usepackage{accents}
\newcommand{\dbtilde}[1]{\accentset{\approx}{#1}}
\newcommand{\DD}{D}

\newcommand{\hc}{\text{H.c.}}
\newcommand{\XI}{X_{\mathrm{I}}}
\newcommand{\YI}{Y_{\mathrm{I}}}
\newcommand{\ZI}{Z_{\mathrm{I}}}
\newcommand{\XII}{X_{\mathrm{II}}}
\newcommand{\YII}{Y_{\mathrm{II}}}
\newcommand{\ZII}{Z_{\mathrm{II}}}

\newcommand{\kett}[1]{{|#1\rangle\!\rangle}}
\newcommand{\braa}[1]{{\langle\!\langle #1|}}

\newcommand{\Vol}{{\text{Vol}}}
\newcommand{\tm}{{\widetilde{m}}}

\newcommand{\up}{{\uparrow}}
\newcommand{\dn}{{\downarrow}}

\begin{document}

\tolerance 10000
\title{Diffusive Hydrodynamics in Noisy Quantum Systems from Strong-to-Weak Spontaneous Symmetry Breaking: Approach from Microscopic Path Integral}

\author{Dani Asafov}
\email{dani.asafov@kuleuven.be}
\affiliation{Institute for Theoretical Physics, KU Leuven, Celestijnenlaan 200D, 3001 Leuven, Belgium} \affiliation{Department of Physics and Institute for Quantum Information and Matter,
California Institute of Technology, Pasadena, California 91125, USA}

\author{Olexei I. Motrunich}
\email{motrunch@caltech.edu}
\affiliation{Department of Physics and Institute for Quantum Information and Matter,
California Institute of Technology, Pasadena, California 91125, USA}

\begin{abstract}
Controlled development for field-theoretical description of hydrodynamic behaviors in microscopic models is an important and challenging problem.
By analyzing two important examples with physical U(1) symmetry, we develop a systematic approach for deriving effective field theory of strong-to-weak U(1)$\times$U(1) symmetry breaking  from microscopic path integral.
We first focus on spinless fermions with ``incoherent'' on-site noise and coherent fermion hopping and short-range interactions.
In this case we find that strong-to-weak symmetry breaking can be understood as eta-pairing of fermions from different copies of the Hilbert space (or, equivalently, different layers of the Keldysh countor). Consequently, quadratically dispersing charge diffusion mode is understood as a spin-wave-like fluctuation of the Cooper pairing field on a spherical saddle-point manifold.
We study the effects of coherent interactions using field-theoretic techniques of trace-log expansion and perturbative treatment in the interaction.
We find that, besides renormalization of the diffusion constant, the interactions also have qualitative effect encapsulated in non-conserving terms for the hydrodynamic mode boson, which then produce subleading but singular contributions to density-density autocorrelations.
We further support the field theory analysis with direct perturbative treatment in the super-Hamiltonian language.
As the second case, we consider spin-$\frac{1}{2}$ Brownian circuits with on-site $Z$ and two-site $XXZ$ generators and arrive at a CP$^1$ theory where, besides the gapless mode associated with the diffusion of the density of the conserved longitudional magnetization, we can track a gapped mode associate with the transverse magnetization that becomes gapless upon approaching SU(2)-symmetric point.
Curiously, unlike in case of coherent two-cite interactions, we find that Brownian two-cite interactions do not produce any subleading corrections to the density-density autocorrelation.
\end{abstract}

\date{\today}
\maketitle
%


\tableofcontents

\section{Introduction}
\label{sec:intro}
Understanding emergence of hydrodynamics in chaotic quantum systems and its effect on information dynamics is a major goal of many-body quantum physics. In the past decade, a significant progress has been made in understanding the fluctuating hydrodynamics through the lens of effective field theories (EFT) ~\cite{Liu_Lectures, crossley_dissipative, Landry_2020, Delacretaz_boulder, Corrections_to_Diffusion}.
As an important recent development, it has been shown that the effective theory of U(1)$\times$U(1) Strong-to-Weak Spontaneous Symmetry Breaking (SW-SSB) ~\cite{Lee2023quantum, Kim2024error, Ogunnaike2023unifying, Moudgalya2023Symm2GS, Huang2024hydrodynamics, Sala2024spontaneous, Lessa2025strong, Guo2025quantum, Hauser2026strong, SWSSB_review} describes diffusive hydrodynamics in systems with charge conservation.
More precisely, such symmetry breaking should give rise to quadratically dispersing Goldstone mode that is responsible for long-time density-density correlations, associated with hydrodynamics.
Such perspective is powerful, as it provides a universal mechanism for emergence of hydrodynamic behavior. 
However, deriving such effective field theory and extracting hydrodynamic information given a microscopic model has proven to be challenging.
Currently, very limited works are available~\cite{Discrete_particle_swssb, Mittal_criticality} and universal, widely accepted prescription is still missing.
At the same time, a lot of success in understanding diffusive hydrodynamics came from studying Brownian systems with U(1) symmetries~\cite{Khemani_Emergence, Rakovszky_Diffusive, Ogunnaike2023unifying, Moudgalya2023Symm2GS, v8x8-ft81, Bernard_Jin_QSEP_original, Bauer_Bernard_Jin_Spin_Chains, Medvedyeva_Eisler_Prosen, MFT_Diffusion}, where we highlight Ref.~\cite{Bernard_Jin_QSEP_original} that established macroscopic fluctuation theory for many-body quantum systems. 
In this broader context, our work aims to establish a rather universal route to extracting hydrodynamic information of Brownian quantum systems and to form a bridge between different approaches studying interaction effects on the hydrodynamic mode in U(1) symmetric systems, connecting effective field theory description in Ref.~\cite{Corrections_to_Diffusion, Delacretaz_boulder, Huang2024hydrodynamics}, description in terms of interacting magnons in Ref.~\cite{McRoberts2025exact}, fluctuating hydrodynamics description in Refs.~\cite{v8x8-ft81, Bernard_Jin_QSEP_original, MFT_Diffusion, Bauer_Bernard_Jin_Spin_Chains}, and pairing of local ``histories'' picture in Refs.~\cite{Nahum_Operator, Garrat_Histories}.
We achieve this using field theory approaches derived from microscopic path integrals for several models of interest.

Concretely, we explore hydrodynamic tails in noisy quantum many body (QMB) models with U(1) symmetry.
We study long-time autocorrelation functions in (generalized) Brownian circuits realizing random unitary dynamics in such systems.
We develop field-theoretic description of several models in the double space formalism, with emphasis on precise microscopic derivations and treatments of such field theories, which we hope will be useful also more generally.
We connect appearance of hydrodynamic tails with SW-SSB that occurs in these theories, emphasizing special character related to strictly degenerate ground state manifolds and the corresponding order having Bose-Einstein Condensate (BEC) character rather than conventional superfluid nature.

This program follows original developments of the commutant algebra approach to characterize unconventional symmetries in Refs.~\cite{Moudgalya2022CA4HSF, Moudgalya2023CA4standardH, Moudgalya2022CA4QMBS} and of formulations of commutant calculations as ground state problems in the operator space in Ref.~\cite{Moudgalya2023Num4CA}, which connected the spectrum of the corresponding super-operators (referred to as super-Hamiltonians in what follows) to hydrodynamic modes appearing due to the underlying physical symmetries.
References~\cite{Ogunnaike2023unifying, Moudgalya2023Symm2GS, Watanabe2024critical, Huang2024hydrodynamics} pointed out that the ground states of the super-Hamiltonians, by the very setup of the problem, have particular symmetry breaking that has been dubbed SW-SSB in other contexts~\cite{Lee2023quantum, Sala2024spontaneous, Lessa2025strong, Guo2025quantum, SWSSB_review}.
References~\cite{Ogunnaike2023unifying, Moudgalya2023Symm2GS} also emphasized one aspect of the SW-SSB occurring in the corresponding super-Hamiltonians, namely that they are frustration-free by construction and hence their ground states have BEC-like character, as opposed to usual superfluid character for usual symmetry breaking of a U(1) symmetry.
As a consequence, low-energy excitations of these super-Hamiltonians are not linearly-dispersing Goldstone modes but instead are free-boson-like on top of a BEC ground state, and hence exhibit quadratic dispersion.
This ties in with hydrodynamic modes expected in generic QMB dynamics in systems with such symmetries.

In this paper, we describe this phenomenon using field theory approaches.
As our primary example, we study a fermionic system under Brownian circuits with on-site potential noise and with coherent hopping.
In the super-Hamiltonian language in the fermion double space, the ground states realize so-called $\eta$-pairing states between the fermions in the two ``layers'' (using ``bilayer'' visualization of the fermion double space).
$\eta$-pairing states are an example of BEC-like states of Cooper pairs as opposed to superfluid states of Cooper pairs in regular superconductors.
The pairing tendencies arise naturally since the noisy on-site potential gives rise to attractive interaction between the fermions in the two layers, and can be encoded by decoupling this interaction into the pairing channel.
We develop field theory description of this pairing in the double space that is also capable of capturing the BEC-like character, where besides the gapless phase mode of the pairing order parameter there is also a gapless mode associated with decoupling into the appropriate particle-hole channel.
The full theory is then capable of encoding the exact ground state degeneracy in the super-Hamiltonian mentioned above, as well as gapless quadratically dispersing excitations that have free boson character on top of these BEC-like ground states.
This then provides a precise description of the SW-SSB appropriate in the fermion double space setup.

In the treatment of the fermionic system, we can see the appearance of the diffusion mode---which we will call ``magnon'' appropriate when the $\eta$-pairing states are viewed as a ferromagnetic manifold---already in models where the generators of the Brownian circuits are fermionic bilinears.
In fact, in this case the single magnon excitation is a free boson particle and its dispersion is known exactly, $\epsilon_{\text{magnon}}(q) = D_0 q^2$, where $D_0$ then has the meaning of diffusion coefficient~\cite{Medvedyeva_Eisler_Prosen, Penc2026linear, Moudgalya2023Symm2GS, Moudgalya2026CA4SZM, Chang_Shu_SWSSB}.
However, to see this in the field theory treatment requires careful decoupling of the effective noise-induced attractive interaction between the double space fermions that contains both pairing and density channels (and one more gapped channel), which we develop.

It is then especially interesting and important to study what happens with the magnon when the system has genuine interactions of the physical fermions.
By introducing appropriate ``plasma field'' decouplings of the short-range repulsive interactions in the fermion double space description, we then develop field-theoretic description of the interaction effects.
The language of the ``magnons'' is particularly convenient for this, where we derive effective field theory for the magnon fields upon integrating out all other fields using high-order trace-log expansion and perturbative treatment of the interactions to quadratic order in the coupling.
First, we find renormalization of the diffusion constant due to interactions.
Even more interestingly, we find magnon non-conserving quartic (interaction) terms for the magnons, which is a non-linearity that can lead to subleading but singular effects on the single magnon propagation.
This is achieved within standard field theory techniques, even if tedious at times.
The approach and results are further supported by studying the same model using degenerate perturbation theory directly in the super-Hamiltonian language.
We thus achieve the aimed-for bridge between different approaches.

As another example, we extend the study from Ref.~\cite{Moudgalya2023Symm2GS} to more general super-Hamiltonians in spin-1/2 systems with U(1) symmetry with XXZ character.
We develop a particular path integral in the double space formalism that exposes the BEC character of the ground states, showcases quadratic dispersion of low-energy excitations associated with the diffusive mode for the longitudional magnetization, and also allows study of gapped excitations associated with gapped diffusion of the transverse magnetization.
We can deform our particular model to realize a larger SU(2) physical symmetry, where we observe closing of the gap for the transverse magnetization diffusion mode.
Furthermore, we point out that these models realize ``perfect'' or ``non-interacting'' diffusion due to additional non-generic features in them.
For the dominant qualitative behaviors of the hydrodynamic tails, we expect that these extraneous features are not important, but we also discuss more general super-Hamiltonians removing these features that would allow study of fully generic diffusion.

We conclude this introduction with a brief recap of our technical starting point, namely the super-Hamiltonian approach to study operator dynamics under Brownian circuits~\cite{Moudgalya2023Num4CA, Moudgalya2023Symm2GS, Ogunnaike2023unifying}.
Given a set of local Hamiltonian terms $\hat{h}_\alpha$ with time-random couplings $J_\alpha(t)$ and few extensive local terms $\hat{G}_\mu$ with non-random couplings $K_\mu$, we generate random unitary circuits (generalized Brownian circuits) using short time evolutions under $\hat{H} = \sum_\alpha J_\alpha(t) \hat{h}_\alpha + \sum_\mu K_\mu \hat{G}_\mu$.
In the ``white noise'' limit for the random couplings $J_\alpha(t)$, the time-averaged dynamics of operators is described by the super-operator (a.k.a.\ ``super-Hamiltonian,'' although it can be non-Hermitian)
\begin{equation}
\mathcal{P} = -i \sum_\mu K_\mu {\mathcal L}_{\hat{G}_\mu} + \sum_\alpha \kappa_\alpha {\mathcal L}_{\hat{h}_\alpha}^\dagger {\mathcal L}_{\hat{h}_\alpha} ~,
\end{equation}
where a Liouvillian super-operator obtained from a physical operator $\hat{g}$ acts as
\begin{equation}
{\mathcal L}_{\hat{g}}(\hat{O}) := [\hat{g}, \hat{O}] ~.
\label{eq:Lg_def}
\end{equation}
For a given observable $\hat{A}$, its randomness-averaged evolution under such Brownian circuits is then given by
\begin{equation}
\overline{\hat{A}(t)} = e^{-\mathcal{P} t} (\hat{A}(0)) ~.
\end{equation}
We refer to App.~H$\,$2 in Ref.~\cite{Moudgalya2023Symm2GS} for a derivation.
This then allows study of randomness-averaged dynamical correlations, and in particular hydrodynamic tails associated with conservation laws.
Throughout, we also use notations from Ref.~\cite{Moudgalya2023Symm2GS} for double space representation of operators and super-operators, while we present needed fermion double space development in App.~\ref{app:fermionic_double_space}.

While the above presentation of the super-Hamiltonian focuses on obtaining hydrodynamic tails in autocorrelations, we note that essentially identical super-operators (up to overall sign convention) appear as Lindbladian operators in studies of open quantum systems.
In that context, the $\kappa_\alpha$ terms are often referred to as ``dissipation'' or ``noise,'' while the $K_\mu$ terms are referred to as ``coherent evolution,'' and we will frequently use such suggestive names also in the random unitary circuit context.
More importantly, while one asks questions differently in the open system context (evolution of density matrices) compared to the Brownian circuit context (evolution of local operators), some of the developments we present can be useful broadly including also in open systems, which we will highlight in some places.

The paper is organized as follows.
Section~\ref{sec:fermions_free_diffusion} presents field theory derivation and diffusion mode description in fermion systems with U(1) symmetry, first without fermion interactions.
Section~\ref{sec:fermions_interaction_effects} then adds interactions and studies their quantitative and qualitative effects on the diffusion mode propagator.
Section~\ref{sec:spinhalf} presents CP$^{N-1}$ field theory description of super-Hamiltonians in spin-1/2 systems with U(1) symmetry, connecting also to systems with SU(2) symmetry.
Appendices provide provide important additional technical support.
We conclude with some discussion and outlook in Sec.~\ref{sec:outlook}.

\section{Fermion models with U(1) symmetry}
\label{sec:fermions_free_diffusion}
In this section, we will consider fermion models with U(1) symmetry and will characterize SW-SSB in the corresponding super-Hamiltonians that is responsible for the long-time hydrodynamic tails.
In the fermion double space, the on-site identity (in the Brownian circuit setting) or the infinite-temperature ``state'' (vectorized density matrix in the Lindbladian open system setting) looks like
\begin{equation}
\kett{\mathbb{1}} = \mathcal{N} (\kett{\circ \circ} + \kett{\bullet \bullet} ) = \mathcal{N} e^{\psi^\dagger_{\text{top}} \psi^\dagger_{\text{bottom}}} \kett{\circ \circ} ~,
\end{equation}
which resembles a ``Cooper pair'' formed between fermions in the two layers.
The formation of Cooper pairs between fermions in two copies of the double Hilbert space was emphasized in the work~\cite{Su_spin_liquid}, and can be interpreted as a specific case of ``local pairing of Feynman histories,'' introduced in the context of random quantum circuits~\cite{Nahum_Operator, Keyserlingk_numeric_operator, Garrat_Histories, Zhou_Membrane, annurev:/content/journals/10.1146/annurev-conmatphys-031720-030658}.
In this paper, we will expand on this picture in more details, particularly as far as the diffusion mode is concerned.

It is natural to attempt writing a BCS-like field theory through Hubbard-Stratonovich effective pairing fields, as done in standard textbooks like~\cite{Altland&Simons, Nagaosa_CMT, Quantum_Phases_of_Matter}.
However, we will see that complete description requires going beyond BCS thinking and requires additional fields to correctly capture the ground state manifold and low-energy excitations.
Namely, as will become clear, we need to capture ``eta-pairing'' type physics~\cite{Moudgalya2020eta, Mark2020eta, Pakrouski2020many}.

\subsection{Super-Hamiltonian in the fermion double space}
We review precise formulation of the fermion double space and the corresponding super-Hamiltonian in App.~\ref{app:fermionic_double_space}, starting with general physical Hamiltonian and noise model.
For concreteness, here we write the simplest super-Hamiltonian on the 1d chain
\begin{align}
& \mathcal{P} = \mathcal{P}_{\text{kin}} + \mathcal{P}_{\text{int}} + \mathcal{P}_{\text{dis}} \,, \\
& \mathcal{P}_{\text{kin}} = i \frac{J}{2} \sum_j \! \Big[(c_{j,t}^\dagger c_{j+1,t} + \hc)
- (c_{j,b}^\dagger c_{j+1,b} + \hc) \Big] \,, \nonumber \\
& \mathcal{P}_{\text{int}} = -i \frac{1}{2} \sum_{j,j'} u_{jj'} (n_{j,t} n_{j',t} - n_{j,b} n_{j',b}) \,, \nonumber \\
& \mathcal{P}_{\text{dis}} = \frac{\gamma}{2} \sum_j (c_{j,t}^\dagger c_{j,t} - c_{j,b}^\dagger c_{j,b})^2 \,. \nonumber
\end{align}

\subsection{Path integral in the fermion double space and decoupling into eta-pairing fields}
We develop path integral for calculations with $e^{-\mathcal{P} t}$ in the fermion double space working with the fermion operators $c_t, c_b$ in the standard way~\cite{Shankar1994rg}, with the Grassmann field variables $\psi_t, \psi_b$ appearing in the kets and $\bar{\psi}_t, \bar{\psi}_b$ appearing in the bras in the initial path integral development.
We first focus on the $\mathcal{P}_{\text{kin}} + \mathcal{P}_{\text{dis}}$ parts, for which we obtain the following action

\begin{widetext}
\begin{equation}
\begin{aligned}
S = \int dt\, \sum_j\, \bigg\{ & \bar{\psi}_{t,j} \frac{\partial\psi_{t,j}}{\partial t} + \bar{\psi}_{b,j} \frac{\partial\psi_{b,j}}{\partial t} + i \frac{J}{2} \left[(\bar{\psi}_{t,j} \psi_{t,j+1} + \bar{\psi}_{t,j+1} \psi_{t,j}) - (\bar{\psi}_{b,j} \psi_{b,j+1} + \bar{\psi}_{b,j+1} \psi_{b,j}) \right] + \\ 
& + \frac{\gamma}{2}(\bar{\psi}_{t,j} \psi_{t,j} + \bar{\psi}_{b,j} \psi_{b,j}) - \gamma \bar{\psi}_{t,j} \bar{\psi}_{b,j} \psi_{b,j} \psi_{t,j} \bigg\} ~.
\end{aligned}
\label{eq:the_starting_action}
\end{equation}
\end{widetext}
This can be also viewed as a variant of a Keldysh action for fermionic Lindblandian dynamics \cite{Open_quantum_univ, SciPost_Open_Quantum, THOMPSON2023169385}, where the effective Lindblandian was obtained by integrating out the on-site noise. The main difference from the standart Keldysh construction is that both "top" and "bottom" layers are ordered in the same way, while in Keldysh one layer is ordered "forward" in time, and another is "backward". Compare to the regular Keldysh our construction has certain disadvantages, but it is still suitable for calculating autocorrelation functions and is slightly easier to connect with the super-Hamiltonian language. 

The energy term $-\gamma \bar{\psi}_t \bar{\psi}_b \psi_b \psi_t$ with $\gamma > 0$ resembles the usual attractive interactions between fermions with different ``spins''---here, top and bottom ``flavors.''
Seeing how the infinite temperature state resembles a Cooper-pair condensate, one can attempt to decouple this term through the ``Cooper channel''
\begin{equation}
e^{\gamma \bar{\psi}_t \bar{\psi}_b \psi_b \psi_t} = \int \mathcal{D}\bar{\Delta} \mathcal{D}\Delta \, e^{-\frac{|\Delta|^2}{\gamma} + \Delta \bar{\psi}_t \bar{\psi}_b + \bar{\Delta} \psi_b \psi_t} ~.
\label{eq:Cooper_channel}
\end{equation}
However, one must remember that the Hubbard-Stratonovich decouplings of this type have an ambiguity.
One can imagine separating the term into two parts,
\begin{equation}
\bar{\psi}_t \bar{\psi}_b \psi_b \psi_t = \alpha (\bar{\psi}_t \bar{\psi}_b) (\psi_b \psi_t) + \frac{1 - \alpha}{2} (\bar{\psi_t} \psi_t +\bar{\psi_b} \psi_b)^2 ~,
\end{equation}
and decoupling the first part in the Cooper channel and the second part in the ``density channel.''
This ambiguity is not unusual~\cite{Altland&Simons}. 
In our system, every different $\alpha$ will lead us to a different saddle point and a different unique (up to varying the phase of $\Delta$) ground state of the ``mean-field'' Hamiltonian. One can crudely think of this as trying to represent the unusual ``ferromagnetic-like'' ground state manifold of eta-pairing ground states of the super-Hamiltonian (see App.~\ref{app:instability_of_the_saddle_point} for more details).
Unfortunately, working at any such fixed $\alpha$ does not capture the exact degeneracy of this manifold, and hence does not have the low-energy mode associated with the ``density'' direction of the eta-pairing.
One might think we could try to make $\alpha$ dynamical; however, we do not know how to formulate this.
This motivates us to seek a somewhat different decoupling of the interactions in a way that captures the degeneracy of the ferromagnetic-like manifold at the saddle-point level.

To do this, we will draw an inspiration from Stoner magnetism~\cite{Quantum_Phases_of_Matter} for the corresponding pseudospin $S_{1,2,3}$ representing the eta-pairing, together with an additional field $S_0$:
\begin{align}
& S_1 = \frac{\bar{\psi}_t \bar{\psi}_b + \psi_b \psi_t}{2}, \quad
S_2 = \frac{\bar{\psi}_t \bar{\psi}_b - \psi_b \psi_t}{2i} ~, \\
& S_3 = \frac{\bar{\psi}_t \psi_t - \psi_b \bar{\psi}_b - 1}{2} ~, \quad
S_0 = \frac{\bar{\psi}_t \psi_t + \psi_b \bar{\psi_b}}{2} ~.
\label{eq:pseudospin}
\end{align}
Note that the definition of $S_3$ is natural from the point of view of the eta-pairing operators organized into the pseudospin $\eta^\dagger = c_t^\dagger c_b^\dagger$, $\eta = c_b c_t$, $\eta_z = \frac{1}{2} (c_t^\dagger c_t + c_b^\dagger c_b - 1)$, evaluated when the Grassmann fields $\psi_t, \psi_b$ appear in the kets and $\bar{\psi}_t, \bar{\psi}_b$ in the bras, as in our path integral development.
On the other hand, $S_0$ can be also viewed naturally as representing the $z$-component of the ``spin'' $\frac{1}{2} (c_t^\dagger c_t - c_b^\dagger c_b)$ in the same setting.
We have organized the Grassmann fields in the above expressions for $S_3$ and $S_0$ in preparation for convenient Nambu-like writing that we will soon use:
\begin{equation}
S_\alpha = \frac{1}{2} (\bar{\psi}_t, \psi_b) \,\sigma_\alpha
\begin{pmatrix}
\psi_t \\
\bar{\psi}_b
\end{pmatrix}
- \frac{1}{2} \delta_{\alpha,3} ~, \quad \alpha = 0,1,2,3 ~,
\end{equation}
with $\sigma_{1,2,3}$ being the Pauli matrices and $\sigma_0$ the identity matrix.
One can check that
\begin{align}
& S_1^2 = S_2^2 = \frac{1}{2} \bar{\psi}_t \bar{\psi}_b \psi_b \psi_t ~, \\
& S_3^2 = \frac{1}{2} \bar{\psi}_t \bar{\psi}_b \psi_b \psi_t - \frac{1}{2}(\bar{\psi_t} \psi_t - \psi_b \bar{\psi_b}) + \frac{1}{4} ~, \\
& S_0^2 = -\frac{1}{2} \bar{\psi}_t \bar{\psi}_b \psi_b \psi_t ~, \\
& \sum_{\alpha = 0}^3 S_\alpha^2 = \bar{\psi}_t \bar{\psi}_b \psi_b \psi_t - \frac{1}{2} (\bar{\psi}_t \psi_t - \psi_b \bar{\psi}_b) + \frac{1}{4} ~.
\end{align}

With these observations in hand, we can perform the following ``decoupling'' of all terms containing $\gamma$:
\begin{equation}
e^{\gamma \bar{\psi}_t \bar{\psi}_b \psi_b \psi_t - \frac{\gamma}{2} (\bar{\psi}_t \psi_t + \bar{\psi}_b \psi_b)} = \int \mathcal{D}\,\vec{n} \, e^{-\gamma \sum_{\alpha=0}^3 \left(\frac{n_\alpha^2}{4} + n_\alpha S_\alpha \right)} ~,
\end{equation}
(omitting constant factors).
Here $\vec{n} = \begin{pmatrix} n_0, n_1, n_2, n_3 \end{pmatrix}^T$ is a four-component real vector at each space-time point; $n_{\alpha = 1,2,3}$ represent all possible channels of the (eta-pairing) pseudo-spin, while the $n_0$ channel, as we will see, provides just the right balancing to obtain the ferromagnetic-like manifold as degenerate saddle points.

Notably, $n_1 - i n_2$ has the same structure as the complex field $\Delta$ that we discussed as a possible decoupling of the interactions in the Cooper channel as in Eq.~(\ref{eq:Cooper_channel}).
Therefore, a Strong-to-Weak Spontaneous Symmetry Breaking at the saddle-point level will correspond to the field $\Delta$ (or the fields $n_1, n_2$) acquiring a non-zero saddle-point value.
Now, starting from the action Eq.~(\ref{eq:the_starting_action}) and after the above decouplings, the new action is 
\begin{widetext}
\begin{equation}
\begin{aligned}
S = \int dt\, \sum_j\, \bigg\{ & \bar{\psi}_{t,j} \frac{\partial\psi_{t,j}}{\partial t} + \bar{\psi}_{b,j} \frac{\partial\psi_{b,j}}{\partial t} + i \frac{J}{2} \left[(\bar{\psi}_{t,j} \psi_{t,j+1} + \bar{\psi}_{t,j+1} \psi_{t,j}) - (\bar{\psi}_{b,j} \psi_{b,j+1} + \bar{\psi}_{b,j+1} \psi_{b,j}) \right] + \\
& + \sum_{\alpha=0}^3 \Big[\frac{\gamma}{4}n_{\alpha,j}^2 + \frac{\gamma}{2} n_{\alpha,j} \begin{pmatrix}
\bar{\psi}_{t,j} & \psi_{b,j}
\end{pmatrix}
\sigma_\alpha
\begin{pmatrix}
\psi_{t,j} \\
\bar{\psi}_{b,j}
\end{pmatrix} \Big] - \frac{\gamma}{2} n_{3,j}  \bigg\} ~.
\end{aligned}
\label{eq:Total_Action_Before_integrating_out_fermions}
\end{equation}
Integrating out the fermions, we obtain the effective action for the fields $\{n_\alpha \}$:
\begin{equation}
S = \int dt\, \sum_j\, \left(\sum_{\alpha=0}^3 \frac{\gamma}{4} n_{\alpha,j}^2 - \frac{\gamma}{2} n_{3,j} \right)
- \text{Tr}\left[\log\left(\left[\frac{\partial}{\partial t} + i \frac{J}{2} (\delta_{j,j+1} + \delta_{j+1,j}) + n_{0,j} \right] \hat{\sigma}_0 + n_{1,j} \hat{\sigma}_1 + n_{2,j} \hat{\sigma}_2 + n_{3,j} \hat{\sigma}_3 \right) \right] ~.
\label{eq:full_effective_action}
\end{equation}
\end{widetext}

\subsection{Saddle Points} \label{sec:saddle_points}
We proceed with the analysis of the saddle points for the effective action Eq.~(\ref{eq:full_effective_action}).
We assume that the saddle-point amplitudes $n_{\alpha,j}(t) = N_\alpha$ are uniform in space and time.
The saddle point equations can be written as
\begin{equation}
N_\alpha +
\Big\langle \begin{pmatrix}
\bar{\psi}_{t,j} & \psi_{b,j}
\end{pmatrix}
\sigma_\alpha
\begin{pmatrix}
\psi_{t,j} \\
\bar{\psi}_{b,j}
\end{pmatrix} \Big\rangle_0 - \delta_{\alpha,3} = 0 ~,
\label{eq:saddle_point_fermion_action}
\end{equation}
where $\langle \dots \rangle_0$ denotes expectation values with respect to the quadratic saddle-point action.

We perform calculations by going to momentum and frequency modes, where we use the following convention:
\begin{equation}
f_j(t) = \int \frac{d\omega}{2\pi} \sqrt{\frac{a}{L}} \sum_k f_{k,\omega} e^{i k a j - i \omega t} ~,
\end{equation}
where $a$ is the lattice spacing, $L$ is the system length (so that $L/a$ is the number of sites in the chain), and $k = \frac{2 \pi m}{L} \in (-\pi/a, \pi/a],~ m \in \mathbb{Z}$.
In what follows, for conciseness we will often use combined label for the momentum and frequency, e.g., $K = (k,\omega)$, with natural shorthands like $-K = (-k,-\omega)$, $K = 0$ if $(k,\omega) = (0,0)$, etc.
Furthermore, we will often replace $\int\frac{d \omega}{2 \pi} \sum_k$ with shorthand $\sum_{K = (k,\omega)}$ or even simply $\sum_K$.

The saddle point fermion action is
\begin{equation}
S_{0,\text{ferm}} = \sum_{K,K'} 
\begin{pmatrix}
\bar{\psi}_{t,K} & \psi_{b,-K}
\end{pmatrix}
(G_0^{-1})_{K,K'}
\begin{pmatrix}
\psi_{t,K'} \\
\bar{\psi}_{b,-K'} 
\end{pmatrix},
\end{equation}
where for later convenience we have introduced matrix $\hat{G}_0^{-1}$ that is diagonal in the momentum-frequency labels:
\begin{widetext}
\begin{equation}
(\hat{G}_0^{-1})_{K, K'} =
\begin{pmatrix}
-i(\omega - \epsilon_k) + \frac{\gamma}{2} (N_0 + N_3) & \frac{\gamma}{2} (N_1 - i N_2) \\
\frac{\gamma}{2} (N_1 + i N_2) & -i(\omega - \epsilon_k) + \frac{\gamma}{2} (N_0 - N_3)
\end{pmatrix} \delta_{K,K'} ~,
\label{eq:G0inv}
\end{equation}
with the appropriate meaning $\delta_{K,K'} = 2\pi \delta(\omega - \omega') \delta_{k,k'}$ in our Fourier transform conventions.

We have
\begin{equation}
\begin{aligned}
\hat{G}_0 &= 
\frac{-1}{(\omega-\epsilon_k + i \frac{\gamma}{2} N_0)^2 + \frac{\gamma^2}{4}(N_1^2 + N_2^2 + N_3^2)} \begin{pmatrix}
-i(\omega - \epsilon_k) + \frac{\gamma}{2}(N_0 - N_3) & -\frac{\gamma}{2}(N_1 - i N_2) \\
-\frac{\gamma}{2}(N_1 + i N_2) & -i(\omega - \epsilon_k) + \frac{\gamma}{2}(N_0 + N_3)
\end{pmatrix} \delta_{K, K'} \\ 
& = \begin{pmatrix}
\langle \psi_{t,K} \bar{\psi}_{t,K}  \rangle_0 & \langle \psi_{t,K} \psi_{b,-K} \rangle_0 \\
\langle \bar{\psi}_{b,-K} \bar{\psi}_{t,K} \rangle_0 & \langle \bar{\psi}_{b,-K} \psi_{b,-K} \rangle_0
\end{pmatrix} \delta_{K,K'} ~.
\end{aligned}
\label{eq:G_0_expectation values}
\end{equation}
\end{widetext}

We can express equations for $N_\alpha$ as
\begin{equation}
\begin{aligned}
& N_0 = -\frac{a}{L} \sum_k \int\frac{d \omega}{2 \pi} \big(\langle \bar{\psi}_{t,K} \psi_{t,K} \rangle_0 + \langle \psi_{b,-K} \bar{\psi}_{b,-K} \rangle_0 \big) ~, \\
& N_1 = -\frac{a}{L} \sum_k \int\frac{d \omega}{2 \pi} \big(\langle \bar{\psi}_{t,K} \bar{\psi}_{b,-K} \rangle_0 +\langle \psi_{b,-K} \psi_{t,K} \rangle_0 \big) ~, \\
& N_2 = -\frac{1}{i} \frac{a}{L} \sum_k \int\frac{d \omega}{2 \pi} \big(\langle \bar{\psi}_{t,K} \bar{\psi}_{b,-K} \rangle_0 - \langle \psi_{b,-K} \psi_{t,K} \rangle_0 \big) ~,  \\
& N_3 - 1 = -\frac{a}{L} \sum_k \int\frac{d \omega}{2 \pi} \big(\langle \bar{\psi}_{t,K} \psi_{t,K} \rangle_0 - \langle \psi_{b,-K} \bar{\psi}_{b,-K} \rangle_0 \big) ~. 
\end{aligned}
\label{eq:saddle-pont_expectations}
\end{equation}
When evaluating $\int d \omega \,\langle \bar{\psi}_{t,K} \psi_{t,K} \rangle_0$ and $\int d \omega  \,\langle \psi_{b,-K} \bar{\psi}_{b,-K} \rangle_0$ one needs to be careful and remember about the original time-ordering of the terms, namely that $\bar{\psi}_{t} \psi_{t}$ should be understood as $\bar{\psi}_{t}(t+\varepsilon) \psi_{t}(t-\varepsilon)$ with $\varepsilon = 0^+$, while $\psi_{b} \bar{\psi}_{b}$ should be understood as $\psi_{b}(t-\varepsilon) \bar{\psi}_{b}(t+\varepsilon)$, since in our initial path integral developments the Grassman fields $\psi_t$ and $\psi_b$ are in the kets while $\bar{\psi}_t$ and $\bar{\psi}_b$ are in the bras and hence appear slightly later in time than the $\psi_t$ and $\psi_b$ fields.
To account for this, we can introduce appropriate ``regularization'' 
\begin{equation}
\begin{split}
&\langle\bar{\psi}_{t,K} \psi_{t,K} \rangle_0 = \frac{ \left[-i(\omega-\epsilon_k) + \frac{\gamma}{2}(N_0-N_3) \right] e^{-i 0^+ \omega}}{(\omega - \epsilon_k + i\frac{\gamma}{2} N_0)^2 + \frac{\gamma^2}{4}(N_1^2 + N_2^2 + N_3^2)} ~, \\
& \langle \psi_{b,-K} \bar{\psi}_{b,-K} \rangle_0 = \frac{ \left[-i(\omega - \epsilon_k) + \frac{\gamma}{2}(N_0 + N_3) \right] e^{i 0^+ \omega}}{(\omega - \epsilon_k + i\frac{\gamma}{2} N_0)^2 + \frac{\gamma^2}{4}(N_1^2 + N_2^2 + N_3^2)} ~,
\end{split}
\label{eq:regularization}
\end{equation}
where ``$0^+$'' is an infinitesimal positive number.
Evaluating the frequency integrals by appropriately closing the contour in the complex plane and assuming that $N_0 < \sqrt{N_1^2 + N_2^2 + N_3^2}$, we obtain
\begin{align*}
& N_0 = \frac{a}{L} \sum_k \left( \frac{N_3}{2 \sqrt{N_1^2 + N_2^2 + N_3^2}} - \frac{1}{2} \right) (1 - 1) ~, \\
& N_1 = \frac{a}{L} \sum_k \frac{N_1}{\sqrt{N_1^2 + N_2^2 + N_3^2}} ~, \\
& N_2 = \frac{a}{L} \sum_k \frac{N_2}{\sqrt{N_1^2 + N_2^2 + N_3^2}} ~, \\
& N_3 - 1 = \frac{a}{L} \sum_k \left(\frac{N_3}{2 \sqrt{N_1^2 + N_2^2 + N_3^2}} - \frac{1}{2} \right) (1 + 1) ~.
\end{align*}
The solutions to these equations are
\begin{equation}
N_0 = 0 ~, \qquad N_1^2 + N_2^2 + N_3^2 = 1 ~.
\label{eq:saddle_point}
\end{equation}
It is easy to see that the saddle-point manifold for $(N_1, N_2, N_3)$ is a sphere.

The saddle-point equation does not constrain the values further.
To fix the saddle point, we need to choose an initial condition.
To simplify further calculations, we are going to choose
\begin{equation}
N_1 = 1~, ~~ N_2 = 0~, ~~ N_3 = 0 ~.
\label{eq:saddleN1.eq.1}
\end{equation}
This choice corresponds to the half-filling of the fermions in the double space, or the ``infinite temperature'' state in the initial Lindbladian language (see appendix \ref{appendix:states_and_saddle-points} for the correspondence between saddle-point solutions and states).

For later convenience, note that at this saddle point
\begin{equation}
(\hat{G}_0^{-1})_{K,K'} =
\begin{pmatrix}
-i(\omega - \epsilon_k) & \frac{\gamma}{2} \\
\frac{\gamma}{2} & -i(\omega - \epsilon_k)
\end{pmatrix} \delta_{K,K'} ~,
\label{eq:G0_at_half_filling}
\end{equation}
which can be diagonalized using unitary in the flavor space $U = \frac{1}{\sqrt{2}}
\begin{pmatrix}
1 & -1 \\
1 & 1
\end{pmatrix}$ (marking the momentum-space diagonal $K'=K$ by simply $K$)
\begin{equation}
\begin{aligned}
& (\hat{G}_0^{-1})^{\text{rot.}}(K) = U^\dagger \hat{G}_0^{-1}(K) U = \\
& = \begin{pmatrix}
-i(\omega-\epsilon_k) + \frac{\gamma}{2} & 0 \\
0 & -i(\omega-\epsilon_k) - \frac{\gamma}{2}
\end{pmatrix} ~.
\end{aligned}
\label{eq:diagonalization}
\end{equation}

\subsection{Fluctuations and diffusion}
We are interested in low-energy fluctuations around the saddle point.
However, as we do not expect $\gamma$ to be small, we, strictly speaking, can not say that the fluctuations are small.
Nevertheless, we know that the system exhibits diffusive behavior on the long scales.
One solution would be to introduce multiple flavors and do a large-$N$ treatment.
We, however, take a different route.

We write fields $n_{\alpha,j}(t) = N_\alpha + \tilde{n}_{\alpha,j}(t)$, where $\tilde{n}_\alpha$ are fluctuations around the saddle point.
Since the macroscopic behavior of the system is universal and given by the Strong-to-Weak Spontaneous Symmetry Breaking, we assume that there exists a characteristic cutoff $\Omega_{\text{cutoff}}$,
fluctuations with frequencies above which do not contribute significantly to the low-energy behavior.
As we expect the system to exhibit diffusion, we can expect this cutoff to be defined by the characteristic ``diffusive'' time, given as $\Omega_{\text{cutoff}} \propto \frac{D}{a^2}$, where D is a (yet unknown) diffusion constant, and $a$ is the lattice scale (momentum cutoff of $1/a$).

We can separate
\begin{equation}
\tilde{n}_\alpha = \tilde{n}_{\alpha, \text{slow}} + \tilde{n}_{\alpha, \text{fast}}
\end{equation}
such that 
\begin{equation}
\begin{aligned}
& \tilde{n}_{\text{slow}}(\omega, k) = \tilde{n}(\omega, k) ~~\text{for}~~ \omega \leq \Omega_{\text{cutoff}} ~, \\
& \tilde{n}_{\text{fast}}(\omega, k) = \tilde{n}(\omega, k) ~~\text{for}~~ \omega > \Omega_{\text{cutoff}} ~.
\end{aligned}
\end{equation}
From here on, we are going to assume that $\tilde{n}_{\text{fast}}$ are decoupled from $\tilde{n}_{\text{slow}}$, and that the slow fluctuation can be treated perturbatively. 
As the fast fluctuations no longer enter our action, we get rid of the subscript and use simply $\tilde{n} \approx \tilde{n}_{\text{slow}}$.

Expanding the fields in the action Eq.~(\ref{eq:full_effective_action}) near the saddle point Eq.~(\ref{eq:saddleN1.eq.1}), we obtain
\begin{equation}
\begin{aligned}
S &= \sum_Q \sum_\alpha \frac{\gamma}{4} \tilde{n}_{\alpha,-Q} \tilde{n}_{\alpha,Q} + \frac{\gamma}{2} \sqrt{\frac{L}{a}} (\tilde{n}_{1,Q=0} - \tilde{n}_{3,Q=0}) \\
& - \text{Tr}\left[\log\left(\hat{G}_0^{-1} + \hat{V} \right)\right] ~,
\label{eq:action_with_fluctuations}
\end{aligned}
\end{equation}
where $\hat{G}_0$ is defined via Eq.~(\ref{eq:G0inv}) with saddle point values $N_\alpha$ taken corresponding to the half-filling, Eq.~(\ref{eq:saddleN1.eq.1}), and $\hat{V}$ is defined as
\begin{equation}
\hat{V}_{K,K'} = \frac{\gamma}{2} \sqrt{\frac{a}{L}} (\tilde{n}_{0,Q} \hat{\sigma}_0 + \tilde{n}_{1,Q} \hat{\sigma}_1 + \tilde{n}_{2,Q} \hat{\sigma}_2 + \tilde{n}_{3,Q} \hat{\sigma}_3)
\label{eq:perturbations}
\end{equation}
with $Q = K - K'$.
Again, our assumption is that despite $\gamma$ being large, fluctuations below the cutoff are sufficiently small to justify the perturbative treatment.

Proceeding with the standard treatment of functional determinants (see any of the references~\cite{Altland&Simons, auerbach, Quantum_Phases_of_Matter, Nagaosa_CMT, Srednicki_QFT}), we get
\begin{align}
S &= \sum_Q \sum_\alpha \frac{\gamma}{4} \tilde{n}_{\alpha,-Q} \tilde{n}_{\alpha,Q} + \frac{\gamma}{2} \sqrt{\frac{L}{a}}  (\tilde{n}_{1,Q=0} - \tilde{n}_{3,Q=0}) \\
& - \text{Tr}[\hat{G}_0 \hat{V}] + \frac{1}{2}\text{Tr}[(\hat{G}_0 \hat{V})^2] - \frac{1}{3}\text{Tr}[(\hat{G}_0 \hat{V})^3] + \dots
\label{eq:quadratic_action_no_int}
\end{align}
As we expand our action around the saddle point, the contribution $\text{Tr}[\hat{G}_0 \hat{V}]$ will simply cancel the terms linear in fluctuations.

When working with the second and higher order terms, it is convenient to use the diagonalization transofrmation in Eq.~(\ref{eq:diagonalization}), which gives 
\begin{align}
& \hat{G}_0^{\text{rot.}}(K) = \begin{pmatrix}
g_R(\omega, k) & 0 \\ 0 & g_A(\omega, k)
\end{pmatrix} ~, \\
& g_R = \frac{1}{-i(\omega-\epsilon_k) + \frac{\gamma}{2}} ~, \quad
g_A = \frac{1}{-i(\omega-\epsilon_k) - \frac{\gamma}{2}} ~.
\end{align}
In this basis, $\hat{V}$ becomes 
\begin{equation}
\hat{V}^{\text{rot.}}_{K,K'} = \frac{\gamma}{2} \sqrt{\frac{a}{L}} (\tilde{n}_{0,Q} \hat{\sigma}_0 + \tilde{n}_{1,Q} \hat{\sigma}_3 - \tilde{n}_{2,Q} \hat{\sigma}_2 + \tilde{n}_{3,Q} \hat{\sigma}_1) ~.\label{eq:perturbations, transformed}
\end{equation}

We expect that at the quadratic order, the fields $\tilde{n}_2, \tilde{n}_3$ are gapless and correspond to the ``magnon'' fluctuations.
To organize the calculations, we can construct a complex-valued magnon field
\begin{equation}
\Delta_Q = \tilde{n}_{3,Q} + i \tilde{n}_{2,Q} ~, \quad
\bar{\Delta}_Q = \tilde{n}_{3,-Q} - i \tilde{n}_{2,-Q} ~.
\end{equation}
This gives
\begin{equation}
\begin{aligned}
& \hat{V}^{\text{rot.}}_{K,K'} = \frac{\gamma}{2} \sqrt{\frac{a}{L}}(\tilde{n}_{0,Q} \hat{\sigma}_0 + \tilde{n}_{1,Q} \hat{\sigma}_3 + \widehat{\Delta}_Q), \, \\
& \widehat{\Delta}_Q =  
\begin{pmatrix}
0 & \Delta_Q \\ \bar{\Delta}_{-Q} & 0
\end{pmatrix} ~.
\end{aligned}
\label{eq:perturbations with magnons}
\end{equation}
We are interested in the quadratic order in $\hat{V}$.
As $\sum_K g_R(K+Q) g_R(K) = 0$ and $\sum_K g_A(K+Q) g_A(K) = 0$ due to the causality, we can focus on the terms that only involve $\widehat{\Delta}$.
Thus 
\begin{equation}
\text{Tr}[(\hat{G}_0 \hat{V})^2] 
= \frac{\gamma^2}{4} \frac{a}{L} \text{Tr}[(\hat{G}_0^{\text{rot.}} \widehat{\Delta})^2]
= \sum_Q \frac{\gamma^2}{2} \Pi_Q \bar{\Delta}_Q \Delta_Q ~,
\label{eq:quadratic_terms}
\end{equation}
where we have defined $\Pi_Q$ as
\begin{equation}
\Pi_Q = \frac{a}{L} \sum_K g_R(K+Q) g_A(K) ~.
\end{equation}
Evaluating the integral over frequencies, and using the small momentum $qa \ll 1$ approximation, we get for $Q = (q,\nu)$
\begin{align}
\Pi_Q &= \int_{-\pi}^\pi \frac{d(ka)} {2\pi}\frac{-1}{\gamma -i \left[\nu + 2 J \sin(ka) \sin(\frac{qa}{2})\right]} \approx \\
& \approx -\frac{1}{\gamma} + \frac{1}{\gamma^2} \left[-i\nu + \frac{(Ja)^2}{2\gamma} q^2 \right] + \dots,
\label{eq:Polarization_bubble}
\end{align}
where we have used the limit of the strong noise $J \ll \gamma$; we have also assumed small frequency roughly corresponding to the scaling regime $\nu \sim (J a q)^2/\gamma$, thus neglecting higher powers of $\nu$.
Substituting this into the action gives
\begin{align}
S_{\text{eff}} &= \sum_Q \left( \frac{\gamma}{4} \tilde{n}_{0,-Q} \tilde{n}_{0,Q} + \frac{\gamma}{4} \tilde{n}_{1,-Q} \tilde{n}_{1,Q} \right) + \\
&+ \sum_Q \frac{1}{4} \left[-i\nu + \frac{(Ja)^2}{2\gamma}q^2 \right] \bar{\Delta}_Q \Delta_Q ~.
\label{eq:diffusive_action}
\end{align}
\newline
We see that the propagator $\langle \Delta_Q \bar{\Delta}_Q \rangle$ has a diffusive character. 
The diffusion constant is
\begin{equation}
D_0 = \frac{(Ja)^2}{2\gamma} ~.
\label{eq:diffusion_non-renorm}
\end{equation}
The diffusion constant coincides with previous results~\cite{Medvedyeva_Eisler_Prosen, Penc2026linear}
(see also direct calculation working in the super-Hamiltonian language in App.~\ref{app:exacthydro4freeferm}).
Moreover, since we introduced the cutoff as $\Omega_{\text{cutoff}} \propto D_0 \frac{1}{a^2}$, we now see that the fluctuations of the fields $\tilde{n}_0, \tilde{n}_1$ on the ``coarse-grained'' space-time, $\langle \tilde{n}_0(x,t)^2 \rangle$, $\langle \tilde{n}_1(x,t)^2 \rangle$, are given by $\approx \frac{1}{\gamma} \int_{-\Omega_{\text{cutoff}}}^{\Omega_{\text{cutoff}}} d\nu \propto \frac{J^2}{\gamma^2} \ll 1$.

The gapless ``magnon'' variables $\Delta$, $\bar{\Delta}$ are more subtle.
In general, to correctly capture the diffusive mode, one needs to work with ``phase variables'' that parametrize the ground state manifold.
However, if we are interested in the lowest order, then working with the effective magnon fields the way we defined them is sufficient.
We provide the quadratic field theory for the phase variables in App.~\ref{appendix:Action_in_phase_variables}.

We also note that in the present case (i.e., before including the physical fermion interactions), none of the terms at higher order can drive us out of the one magnon-space.
Specifically, the terms $\text{Tr}[(\hat{G}_0 \hat{V})^p]$ can only produce contributions of the form $(\bar{\Delta} \Delta)^\ell$ (i.e., with an equal number of $\bar{\Delta}$ and $\Delta$ fields).
These are magnon-conserving terms, and they do not affect the one-magnon correlation function. 
This is a consequence of the fact that the space of fermionic bilinears is closed under the evolution when both the coherent part and the jump operators are fermionic bilinears.

\section{Physical fermion interaction effect}
\label{sec:fermions_interaction_effects}
It is of much interest to study how coherent interactions can modify the diffusive behavior.
For concreteness, we consider a repulsive short range interactions 
$U = \frac{1}{2} \sum_{j \neq j'} u_{jj'} n_j n_{j'}$ with
\begin{equation}
u_{jj'} = u(j-j') = \delta_{j \neq j'} u_0 e^{-\lambda a |j-j'|} ~,
\end{equation}
with $\lambda a \sim 1$.
The original action Eq.~(\ref{eq:the_starting_action}) is modified to $S + S_{\text{int}}$ with
\begin{align*}
S_{\text{int}} =-i \frac{1}{2} \frac{a}{L} \sum_{Q, K_1, K_2} & u_q \Big[\bar{\psi}_{t,K_1+Q} \psi_{t,K_1} \bar{\psi}_{t,K_2-Q} \psi_{t,K_2} \\
& - \bar{\psi}_{b,K_1+Q} \psi_{b,K_1} \bar{\psi}_{b,K_2-Q} \psi_{b,K_2} \Big] ~,
\end{align*}
where
\begin{equation}
\begin{aligned}
u_q &= 2u_0 e^{-\lambda a} \frac{\cos(qa) - e^{-\lambda a}}{1 + e^{-2\lambda a} - 2 e^{-\lambda a} \cos(qa)} \approx \\
& \approx \frac{2\lambda a u_0}{(\lambda a)^2 + (q a)^2} ~,
\end{aligned}
\label{interaction definition}
\end{equation}
and the last expression is formally for $\lambda a \ll 1$ and $q a \ll \sqrt{\lambda a}$, but we will use it also for $\lambda a \lesssim 1$ and $q a \lesssim \sqrt{\lambda a}$. 

We can decouple the interactions using Hubbard-Stratanovich transformation and ``plasma'' fields
\begin{align}
& e^{i \frac{a}{L} \sum_{Q, K_1, K_2} \frac{u_q}{2} \bar{\psi}_{t,K_1+Q} \psi_{t,K_1} \bar{\psi}_{t,K_2-Q} \psi_{t,K_2}} = \\
& = \int \mathcal{D}\phi_t e^{-i\sum_Q\frac{1}{2 u_q} \phi_{t,-Q} \phi_{t,Q} - i \sqrt{\frac{a}{L}} \sum_{Q, K} \phi_{t,Q} \bar{\psi}_{t, K+Q}\psi_{t,K}} ~, \nonumber \\
& e^{-i \frac{a}{L} \sum_{Q, K_1, K_2} \frac{u_q}{2}\bar{\psi}_{b,K_1+Q} \psi_{b,K_1} \bar{\psi}_{b,K_2-Q} \psi_{b,K_2}} = \\
& = \int \mathcal{D}\phi_b e^{i\sum_Q \frac{1}{2u_q}\phi_{b,-Q} \phi_{b,Q} + i \sqrt{\frac{a}{L}} \sum_{Q,K} \phi_{b,Q} \bar{\psi}_{b,K+Q}\psi_{b,K}} ~, \nonumber
\end{align}
with real-valued $\phi_{b/t,j}(t)$.
We can introduce $\phi_{\text{cl}}$ and $\phi_{\text{qu}}$ such that
\begin{equation}
\phi_{t/b} = \phi_{\text{cl}} \pm \phi_{\text{qu}} ~,
\end{equation}
and we obtain action
\begin{widetext}
\begin{equation}
\tilde{S}_{\text{int}} = i \sum_Q \frac{1}{u_q} (\phi_{\text{cl},-Q} \phi_{\text{qu},Q} + \phi_{\text{qu},-Q} \phi_{\text{cl},Q})
+ i \sqrt{\frac{a}{L}} \sum_{Q,K} \begin{pmatrix}
\bar{\psi}_{t,K+Q} &
\psi_{b,-(K+Q)}
\end{pmatrix}
[\phi_{\text{cl},Q} \hat{\sigma}_0 + \phi_{\text{qu},Q} \hat{\sigma}_3]
\begin{pmatrix}
\psi_{t,K} \\ \bar{\psi}_{b,-K}
\end{pmatrix} 
\end{equation} ~.
\end{widetext}
Now, we are interested in obtaining an effective field theory for the ``diffusion'' fields $\{n_\alpha \}$ after integrating out both the fermionic fields and the plasma (interaction) fields.

After integrating out the fermions, we consider a saddle point for the plasma fields that is uniform in space and time, $\phi_{\text{cl}/\text{qu},j}(t) = \phi_{\text{cl}/\text{qu}}^{(0)}$.
It is easy to see that ansatz with $\phi_{\text{qu}}^{(0)} = 0$ works, where $\phi_{\text{cl}}^{(0)}$ simply acts as a shift (``chemical potential'') of $\epsilon_k$ in the fermion propagators, and its value in the half-filled case is
\begin{equation}
\phi_{\text{cl}}^{(0)} = -\frac{u_{q=0}}{2} = -\frac{u_0}{\lambda a} ~.
\label{eq:phicl0}
\end{equation}

We will consider fluctuations about the saddle point,
$\phi_{\text{cl}/\text{qu}} = \phi_{\text{cl}/\text{qu}}^{(0)} + \tilde{\phi}_{\text{cl}/\text{qu}}$, and will eventually integrate these out perturbatively assuming $u$ to be small.
Then, our effective action of interest will take the form 
\begin{widetext}
\begin{equation}
\begin{aligned}
S &= \sum_Q \sum_\alpha \frac{\gamma}{4} \tilde{n}_{\alpha,-Q} \tilde{n}_{\alpha,Q} + \frac{\gamma}{2} \sqrt{\frac{L}{a}} (\tilde{n}_{1,Q=0} - \tilde{n}_{3,Q=0}) \\
& -\log\left(\int \mathcal{D}[\phi_{\text{cl}}, \phi_{\text{qu}}]
\exp\left\{
-i \sum_Q \frac{1}{u_q} (\phi_{\text{cl},-Q} \phi_{\text{qu},Q} + \phi_{\text{qu},-Q} \phi_{\text{cl},Q}) + \text{Tr}\left[\log\left(\hat{G}_0^{-1} + \hat{V} \right)\right]\right\} \right) ~,
\end{aligned}
\label{Action_with_fluctuations_and_interactions}
\end{equation}
\end{widetext}
where we have modified $\hat{G}_0^{-1}$ from Eq.~(\ref{eq:G0inv}) by $\epsilon_k \to \epsilon_k + \phi_{\text{cl}}^{(0)}$ and modified $\hat{V}$ from Eq.~(\ref{eq:perturbations with magnons}) such that
\begin{equation}
\hat{V}_{K,K'} \to \hat{V}_{K,K'} + i \sqrt{\frac{a}{L}} \left(\tilde{\phi}_{\text{cl},Q} \hat{\sigma}_0 +  \tilde{\phi}_{\text{qu},Q} \hat{\sigma}_3 \right) ~.
\label{eq:transformed_perturbations}
\end{equation}

\subsection{Quadratic order and ``self-consistent propagator'' for the plasma fields}
We will eventually want to integrate out also the plasma fields $\phi_{\text{cl}/\text{qu}}$, but first we focus on integrating out the fermions and obtaining effective action for the combined set $\{\tilde{n}_\alpha, \tilde{\phi}_{\text{cl}/\text{qu}} \}$.
We already considered the quadratic action in the absence of interactions.
We now need to obtain the quadratic action also for the plasma fields.
For that we need to expand the $\text{Tr}[\log(...)]$ up to the second order in the fields.
The $\text{Tr}[\hat{G}_0 \hat{V}]$ annihilates the linear contribution in the fluctuating fields because of the saddle point conditions.
The calculation of $\text{Tr}[\hat{G}_0 \hat{V} \hat{G}_0 \hat{V}]$ can be obtained straightforwardly, by replacing
$\bar{\Delta}_Q \to \bar{\Delta}_Q + i \frac{\gamma}{2} \tilde{\phi}_{\text{qu},-Q}$,
$\Delta_Q \to \Delta_Q + i\frac{\gamma}{2} \tilde{\phi}_{\text{qu},Q}$ in Eq.~(\ref{eq:quadratic_terms}).
This gives us the quadratic action for the $\{\tilde{n}_\alpha, \phi_{\text{cl}/\text{qu}} \}$ (i.e., before integrating out the plasma fields):
\begin{widetext}
\begin{equation}
\begin{aligned}
& S_{\text{eff},\text{quad}} = \sum_Q \left( \frac{\gamma}{4} \tilde{n}_{0,-Q} \tilde{n}_{0,Q} + \frac{\gamma}{4} \tilde{n}_{1,-Q} \tilde{n}_{1,Q} \right)
+ i \sum_Q \frac{1}{u_q} (\tilde{\phi}_{\text{cl},-Q} \tilde{\phi}_{\text{qu},Q} + \tilde{\phi}_{\text{qu},-Q} \tilde{\phi}_{\text{cl},Q}) \; + \\
& + \sum_{Q=(q,\nu)} \left\{ \frac{1}{4} \left[-i\nu + \frac{(Ja)^2}{2\gamma}q^2 \right] \bar{\Delta}_Q \Delta_Q 
+ \frac{1}{\gamma} \tilde{\phi}_{\text{qu},-Q} \tilde{\phi}_{\text{qu},Q} - \frac{i}{4} \left[\tilde{\phi}_{\text{qu},-Q} (\Delta_Q + \bar{\Delta}_{-Q}) + (\Delta_{-Q} + \bar{\Delta}_Q) \tilde{\phi}_{\text{qu},Q} \right] \right\} ~.
\end{aligned}
\label{effective_action_with_interactions}
\end{equation}
\end{widetext}

To be integrating out the plasma fields in a consistent manner, we need to first ``diagonalize'' the above action.
To this end, we define 
\begin{equation}
\tilde{\phi}_{\text{cl},Q}^\prime = \tilde{\phi}_{\text{cl},Q} - \frac{u_q}{4} (\Delta_Q + \bar{\Delta}_{-Q}) ~,
\end{equation}
and notice that in the quadratic action the fields $\tilde{\phi}_{\text{cl}}^\prime$ and $\tilde{\phi}_{\text{qu}}$ decoupled from the fields $\tilde{n}_\alpha$,
$S_{\text{quad}} = S_{\text{quad},\Delta} + S_{\text{quad},\phi}$, with
\begin{equation}
S_{\text{quad},\tilde{\phi}} = \sum_Q \begin{pmatrix}
    \tilde{\phi}_{\text{qu},-Q} & \tilde{\phi}_{\text{cl},-Q}^\prime
\end{pmatrix} \begin{pmatrix}
    \frac{1}{\gamma} & \frac{i}{u_q} \\ \frac{i}{u_q} & 0
\end{pmatrix} \begin{pmatrix}
    \tilde{\phi}_{\text{qu},Q} \\\tilde{\phi}_{\text{cl},Q}^\prime
\end{pmatrix}  ~.
\end{equation}

As defined, the field $\tilde{\phi}_{\text{cl}}^\prime$ is real-valued in the space-time; hence $\tilde{\phi}_{\text{cl},-Q}^\prime = (\tilde{\phi}_{\text{cl},Q}^\prime)^*$ in the momentum-frequency domain, which we have used or a more compact writing.
The action is complex-valued, but it is easy to calculate the ``propagators'' of the fields $\tilde{\phi}_{\text{cl}}^\prime$ and $\tilde{\phi}_{\text{qu}}$ with respect to it:
\begin{align}
& \langle \tilde{\phi}_{\text{cl},Q}^\prime \tilde{\phi}_{\text{cl},-Q}^\prime \rangle_{S_{\text{quad},\tilde{\phi}}} = \frac{u_q^2}{2\gamma} ~, \label{eq:propagaotr_cl_cl} \\
& \langle \tilde{\phi}_{\text{qu},Q} \tilde{\phi}_{\text{cl},-Q}^\prime \rangle_{S_{\text{quad},\tilde{\phi}}} = \frac{-i u_q}{2}~, \\
& \langle \tilde{\phi}_{\text{qu},Q} \tilde{\phi}_{\text{qu},-Q} \rangle_{S_{\text{quad},\tilde{\phi}}} = 0 ~.
\label{eq:propagators}
\end{align}

Given these propagators, it is fair to call the fields $\tilde{\phi}_{\text{cl}}^\prime$ and $\tilde{\phi}_{\text{qu}}$ as massive.
We can then use the action $S_{\text{quad},\tilde{\phi}}$ and the corresponding propagators as a reference action for subsequent integrating out of the $\tilde{\phi}_{\text{cl}}^\prime$ and $\tilde{\phi}_{\text{qu}}$ fields organized perturbatively in $u$.
That is, the rest of the terms in the expansion of the $\text{Tr}[\log(...)]$,
\begin{equation}
\delta S[\tilde{n}_\alpha, \tilde{\phi}_{\text{cl}}^\prime, \tilde{\phi}_{\text{qu}}] = -\frac{1}{3} \text{Tr}[(G_0 V)^3] + \frac{1}{4} \text{Tr}[(G_0 V)^4] + \dots ~,
\end{equation}
will be treated as a perturbation.
This then gives us the effective action 
\begin{equation}
\begin{aligned}
S &= \sum_Q \frac{1}{4}\left[-i\nu+D_0q^2\right]\bar{\Delta}_Q\Delta_Q \\
& + \langle \delta S \rangle_{S_{\text{quad},\tilde{\phi}}} - \frac{1}{2} \left( \langle (\delta S)^2 \rangle_{S_{\text{quad},\tilde{\phi}}} - \langle \delta S \rangle_{S_{\text{quad},\tilde{\phi}}}^2 \right) + \dots
\label{Action_with_fluctuations_and_interactions_2.0}
\end{aligned}
\end{equation}
where we have used standard cummulant expansion of $-\log\langle e^{-\delta S} \rangle_{S_{\text{quad},\tilde{\phi}}}$ to quadratic order since this will contain all terms $O(u^2)$.
Note that we have already neglected the fields $\tilde{n}_0$ and $\tilde{n}_1$ and are focusing on the effective action for the diffusion mode formed from the fields $\tilde{n}_2$ and $\tilde{n}_3$ as before, and we will do the same in what follows.
Also, we need to express $\hat{V}$ in terms of the fields $\Delta, \bar{\Delta}$ and $\tilde{\phi}_{\text{cl}}^\prime$, $\tilde{\phi}_{\text{qu}}$.
This is easy to achieve, and we obtain, after the same Keldysh rotation as earlier,
\begin{equation}
\begin{aligned}
\hat{V}^\prime_{K,K'} = \sqrt{\frac{a}{L}} \Big[& \frac{\gamma}{2} \hat{\Delta}_Q + i\tilde{\phi}_{\text{qu},Q} \hat{\sigma}_1 + i \tilde{\phi}_{\text{cl},Q}^\prime \hat{\sigma}_0 + \\
& + i \frac{u_q}{4} (\Delta_Q + \bar{\Delta}_{-Q}) \hat{\sigma}_0 \Big] ~.
\label{eq:final_form_perturbations}
\end{aligned}
\end{equation}

\subsection{Rules for diagrams}
\begin{figure}
\includegraphics[width=\linewidth]{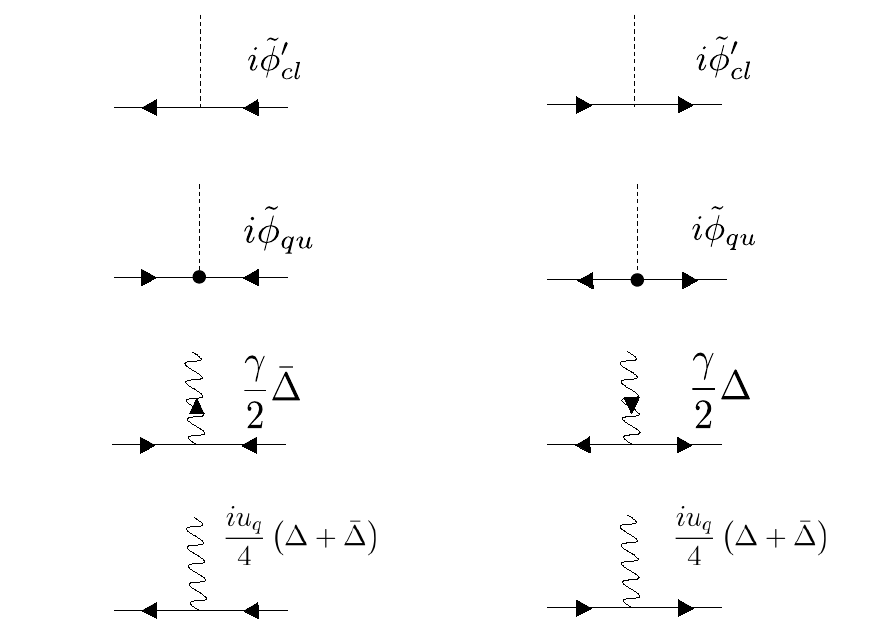}
\caption{The possible nodes that the diagrams consist of, their weights, and how they are attached to the fermionic propagators (black lines).
In our diagrams, the ``time direction'' goes from right to left. 
This means that the fermionic propagator with arrow pointing to the left corresponds to $g_R(\omega,k)$, and the one with the arrow to the right corresponds to $g_A(\omega,k)$.}
\label{fig:nodes}
\end{figure}

To obtain the contribution from interactions, it is convenient to portray the contributions 
$\langle \delta S \rangle_{S_{\text{quad},\tilde{\phi}}} - \frac{1}{2} \left(\langle (\delta S)^2 \rangle_{S_{\text{quad},\tilde{\phi}}} - \langle \delta S \rangle_{S_{\text{quad},\tilde{\phi}}}^2 \right) + \dots$
in Eq.~(\ref{Action_with_fluctuations_and_interactions_2.0}) diagrammatically.
The diagrams are going to consist of the fermionic loops, nodes corresponding to the magnon fields $\bar{\Delta}$ and $\Delta$, and nodes corresponding to the plasma fields $\phi_{\text{cl}}$ and $\phi_{\text{qu}}$ that are contracted with other plasma fields. 
Each node has a ``weight'' and connects with two fermionic propagators in a way that corresponds to
Eq.~(\ref{eq:final_form_perturbations}) and is depicted in Fig.~\ref{fig:nodes}.

The weights of the $\tilde{\phi}$-$\tilde{\phi}$ contractions (``propagators'') are given by Eq.~(\ref{eq:propagators}).
We are going to be interested in the corrections due to interactions up to the second order in $u$. In addition, as we are working at half-filling, there is a ``charge conjugation'' and spatial inversion symmetry, which restricts us to \textbf{only fermionic loops with "even" number of fermionic propagators}.
This together gives us no diagrams proportional to $u_0$, and four possible types of diagrams of order $u^2_0$ we need to consider:
\begin{itemize}
\item The diagrams with one $\langle \tilde{\phi}^\prime_{\text{cl}} \tilde{\phi}^\prime_{\text{cl}}\rangle $ contraction.
\item The diagrams with two $\langle \tilde{\phi}_{\text{qu}} \tilde{\phi}^\prime_{\text{cl}}\rangle$ contractions.
\item The diagrams with no contractions and two $(\bar{\Delta}+\Delta)$ nodes.
\item The diagrams with one $\langle \tilde{\phi}_{\text{qu}} \tilde{\phi}^\prime_{\text{cl}} \rangle$ contraction and one $(\bar{\Delta}+\Delta)$ node.
\label{list:possible_diagrams}
\end{itemize}
Drawing all the respective diagrams will give us the effective field theory where interactions are included up to the order $\frac{u_0^2}{\gamma^2}$.
Let us, however, go over some important details.

\begin{figure}[h]
\centering
\includegraphics[width=\linewidth]{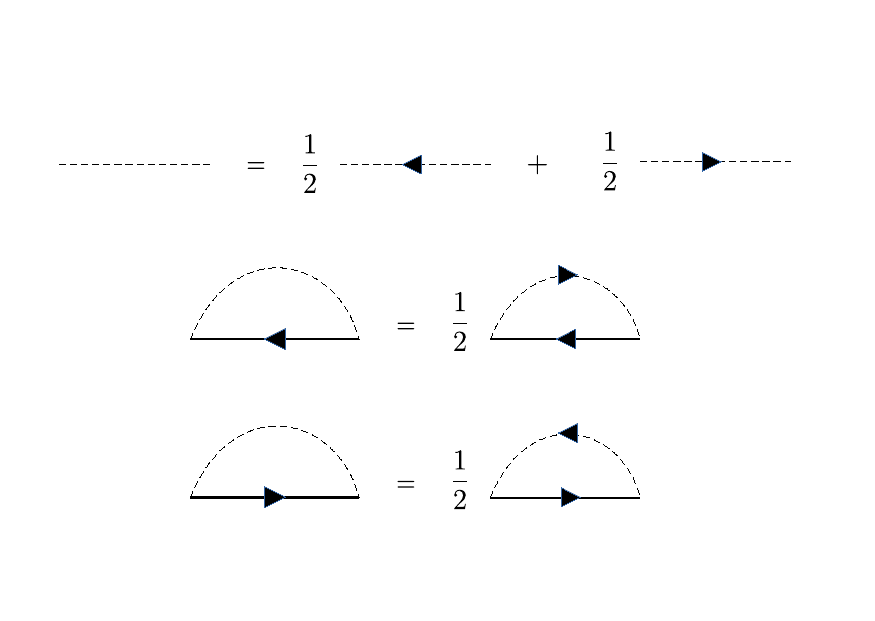}
\caption{Decomposition of the propagator for scalar fields into ``forward'' and ``backward.''
Due to the causality, when working with the ``arch'' diagram only one of the propagators can contribute.}
\label{fig:arch}
\end{figure}

First, there is some subtlety with the interaction field (plasma field) propagators.
When such an interaction line connects two ends of a single fermionic line, we cannot close the frequency integration contour in the complex plane and, therefore, we need to regularize the expression. To do that, we separate the propagator for the scalar fields into "forward" and "backward" contributions and introduce "casual" regularization in a similar way we did with fermionic loops: $\int d\nu \to \int d\nu e^{-i 0^+ \nu}$ for the ``forward'' plasma field propagator and appropriate modification $\nu \to -\nu$ for the ``backward'' one.
Due to causality reasons, only one contribution (either from forward, or from backward) can survive.
This is illustrated in Fig.~\ref{fig:arch}.

Second, we note that when we evaluate the integral over the interaction field momentum $q$, we, for simplicity, replace $u_q \approx u_{q=0}= \frac{2u_0}{\lambda a}$.

\begin{figure}[h]
\includegraphics[width=\linewidth]{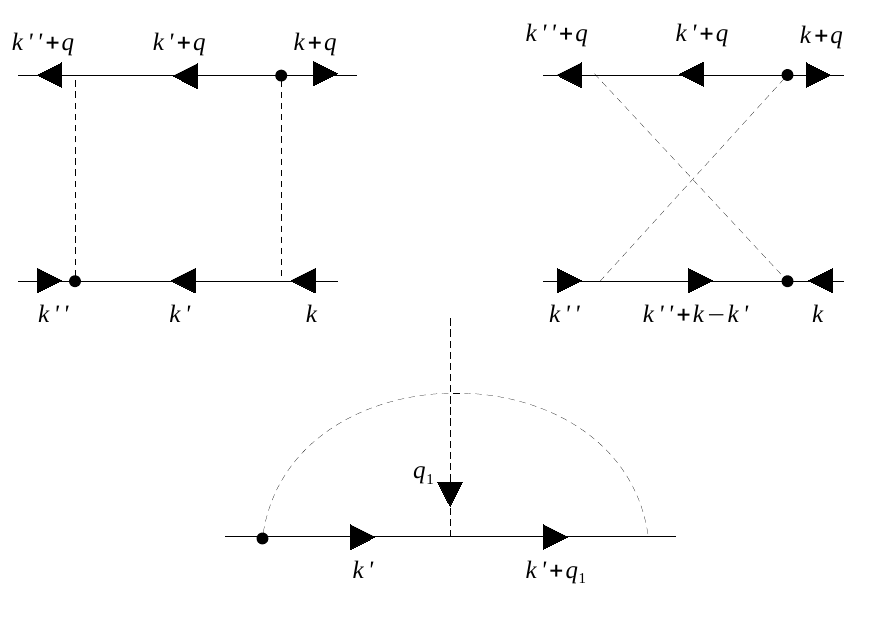} 
\caption{The diagrams that are equal to $0$ due to the ``casuality'':
Because of the structure of these elements, they can be reduced to integration of a product of two fermionic propagators over $\int d\omega' \int dk'$.
From the pictures it is clear that the poles for these propagators lie in the same semi-plane in the frequency integration, and therefore those diagrams are $0$.}
\label{fig:casuality_zero}
\end{figure}

\begin{figure}[h]
\includegraphics[width=\linewidth]{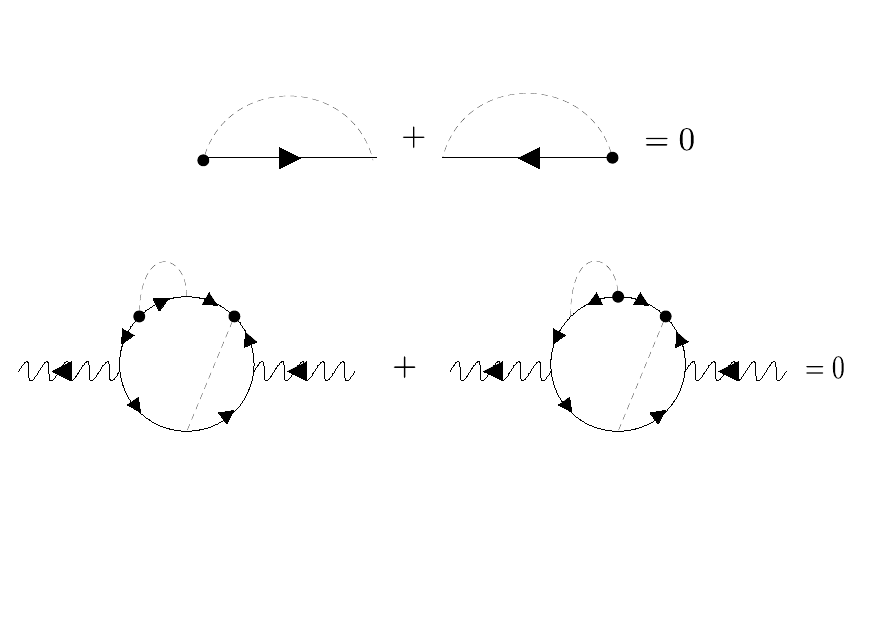}
\caption{The presence of such an arch makes a diagram disappear upon cancellation, as one can always find a complementary diagram that differs from the original by exchanging $g_R(\omega,k)$ and $g_A(\omega,k)$.
An example is illustrated in the bottom half of the figure.}
\label{fig:small_bubble_zero}
\end{figure}

Next, we can simplify the diagrammatics by noticing that the presence of some elements always makes a diagram equal to zero.
Such elements are illustrated in Figs.~\ref{fig:casuality_zero} and \ref{fig:small_bubble_zero}.
Figure~\ref{fig:casuality_zero} illustrates elements that are equal to $0$ because of the causality reasons.

Another element that renders the diagram zero is the arch
in Fig.~\ref{fig:small_bubble_zero}. 
Even though each arch on its own is not zero, however, because of how those diagrams are structured, one can always find a complementary diagram where the fermionic propagator inside the arch is facing in the opposite direction, thus resulting in the cancellation between the two diagrams.

In the text below we will, for brevity, omit all the diagrams which are equal $0$.

Finally, we note that although evaluating the diagrams seems cumbersome, in the limit $\frac{J}{\gamma} \ll 1$ it is relatively simple, as we can Taylor expand the propagators after evaluating the integral over frequencies, as we did in Eq.~(\ref{eq:Polarization_bubble}).
The evaluation follows a simple algorithm and can be done using Mathematica software.

\subsection{Renormalization of the diffusion constant}
\label{subsec:Drenorm}
\begin{figure}[h]
\includegraphics[width=\linewidth]{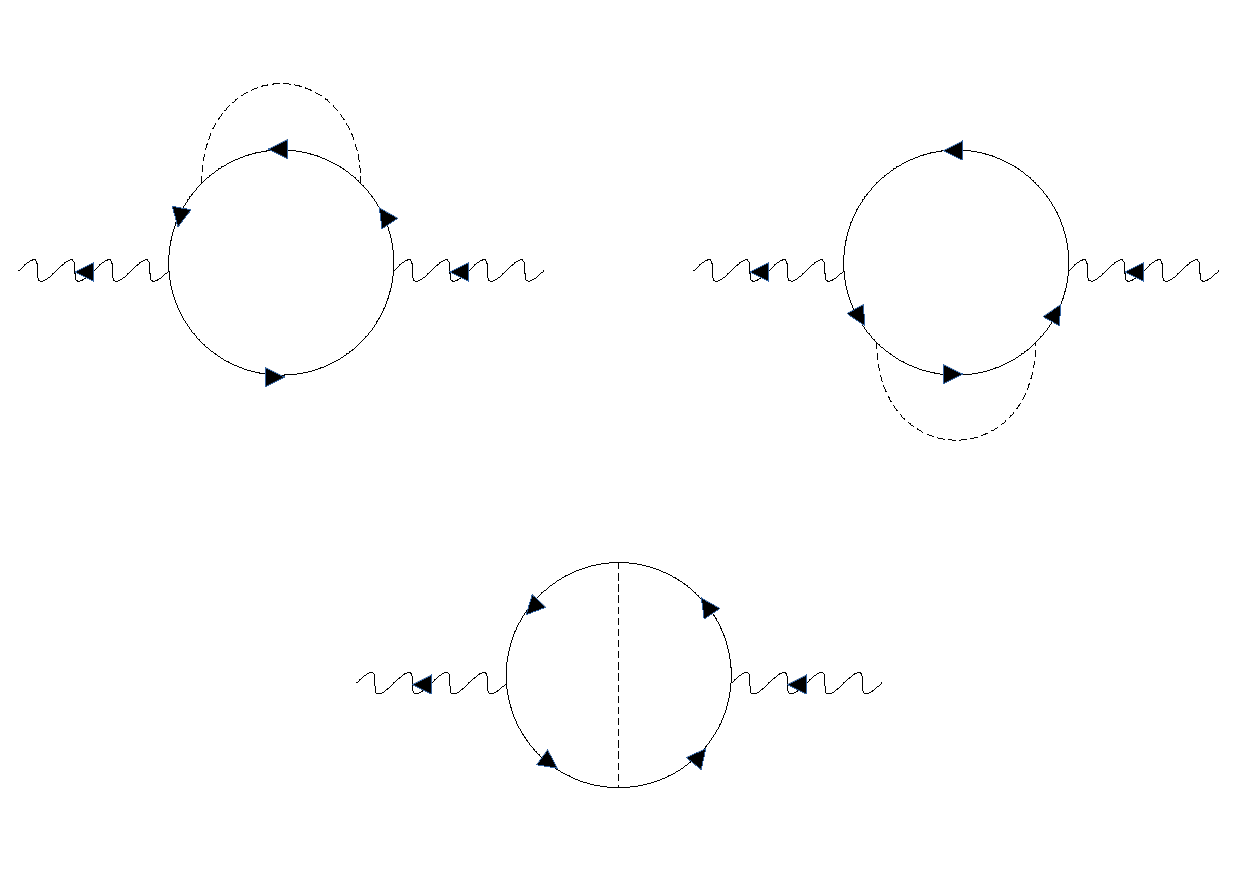} 
\caption{The contributions $\frac{1}{4} \Sigma_1(\nu, q) \bar{\Delta}_Q \Delta_Q$. 
The ``dashed'' line corresponds to the propagator $\langle \phi_{\text{cl}} \phi_{\text{cl}} \rangle$.
}
\label{Diffusion_renoormalization_1}
\end{figure}

\begin{figure}[h]
\includegraphics[width=\linewidth]{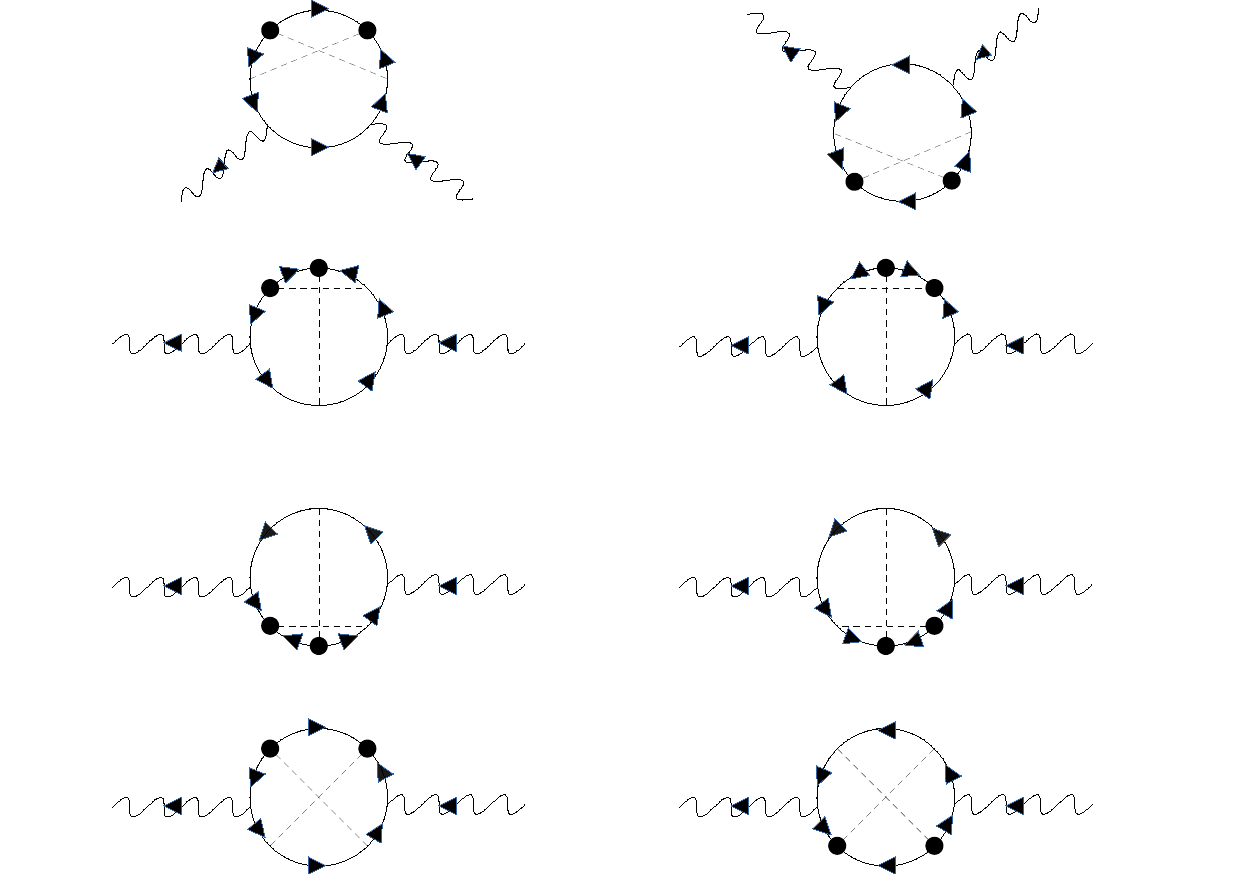}
\caption{The contributions $\frac{1}{4} \Sigma_2(\nu, q) \bar{\Delta}_Q \Delta_Q$.
The ``dashed'' line with a ``dot'' on one end corresponds to the propagator $\langle \phi_{\text{cl}} \phi_{\text{qu}} \rangle$, where the ``dot'' indicates the position of $\phi_{\text{qu}}$, in accordance with the conventions in Fig.~\ref{fig:nodes}.}
\label{fig:Diffusion_Renormalization_2}
\end{figure}

We begin with evaluation of the renormalization of the quadratic magnon action by the interactions.
To do that, we need to sum all the contracted vertices that have only two ``wiggly'' nodes from Fig.~\ref{fig:nodes}. 
Due to the causality, the terms $\bar{\Delta} \bar{\Delta}$ and $\Delta \Delta$ are absent (more precisely, the diagrams that are needed for such contributions always contain elements from Fig.~\ref{fig:casuality_zero} and are, therefore, equal to zero).
Hence, we are only interested in vertices with one $\Delta$ and one $\bar{\Delta}$.
At the lowest order in interactions, there are two contributions: vertices with one contraction $\langle \tilde{\phi}_{\text{cl},Q}^\prime \tilde{\phi}_{\text{cl},-Q}^\prime \rangle$ that are illustrated in Fig.~\ref{Diffusion_renoormalization_1}, and vertices with two contractions $\langle \tilde{\phi}_{\text{qu},Q} \tilde{\phi}_{\text{cl},-Q}^\prime \rangle$ in Fig.~\ref{fig:Diffusion_Renormalization_2}. 
We will denote these contributions correspondingly as $\frac{1}{4} \Sigma_1(\nu, q) \bar{\Delta}_Q \Delta_Q$ and $\frac{1}{4} \Sigma_2(\nu,q) \bar{\Delta}_Q \Delta_Q$.
Our renormalized quadratic part of the magnon action then takes the form
\begin{equation}
S_{\text{quad},\text{eff}} = \sum_Q \frac{1}{4} \left[-i\nu + D_0 q^2 + \Sigma_1(\nu,q) +\Sigma_2(\nu,q) \right] \bar{\Delta}_Q \Delta_Q ~.
\end{equation} 
As the interactions do not add any constraints on the saddle-point manifold in Eq.~(\ref{eq:saddle_point}), they do not gap out the quadratic propagator for the magnon fields.
Instead, we expect them to renormalize the diffusion constant.
Indeed, evaluating $\Sigma_1(\nu,q)$ and $\Sigma_2(\nu,q)$ gives us
\begin{align}
& \Sigma_1(\nu, q) = -\frac{2u_0^2}{\gamma^2 (\lambda a)^2} \frac{(Ja)^2}{2\gamma} q^2 ~, \\
& \Sigma_2(\nu, q) = \frac{1}{2} \frac{u_0^2}{\gamma^2 (\lambda a)^2} \frac{(Ja)^2}{2\gamma} q^2 ~,
\end{align}
where all contributions are proportional to the square of ``incoming'' momentum.
We can then write our quadratic action as
\begin{equation}
S_{\text{quad}} = \sum_Q \frac{1}{4} \left[-i\nu + D q^2 \right] \bar{\Delta}_Q \Delta_Q ~, 
\end{equation}
where we have defined the renormalized diffusion constant as 
\begin{equation}
D = \left(1 - \frac{3}{2} \frac{u_0^2}{2\gamma^2 (\lambda a)^2} \right) D_0 ~,
\label{eq:renormalized_diffusion}
\end{equation}
with $D_0$ given in Eq.~(\ref{eq:diffusion_non-renorm}) representing the case without physical fermion interactions.
This qualitatively agrees with the results of Ref.~\cite{MFT_Diffusion} that were obtained by Macroscopic Fluctuation Theory (MFT) when expanded to quadratic order in the interaction strength $u_0$.
In App.~\ref{appendix:Perturvative_super-Hamiltonian}, we also present an alternative derivation using degenerate perturbation theory in the super-Hamiltonian language.
Comparing to the direct perturbation theory calculation, the result in Eq.~(\ref{eq:diffusion_non-renorm}) gives qualitatively similar behavior, but seems to overestimate the effect of interactions by the factor of $\frac{3}{2}$. 
Such overestimations frequently appear in large-$N$ treatments of Heisenberg ferromagnets~\cite{auerbach}.

\begin{figure}[h]
\includegraphics[width=\linewidth]{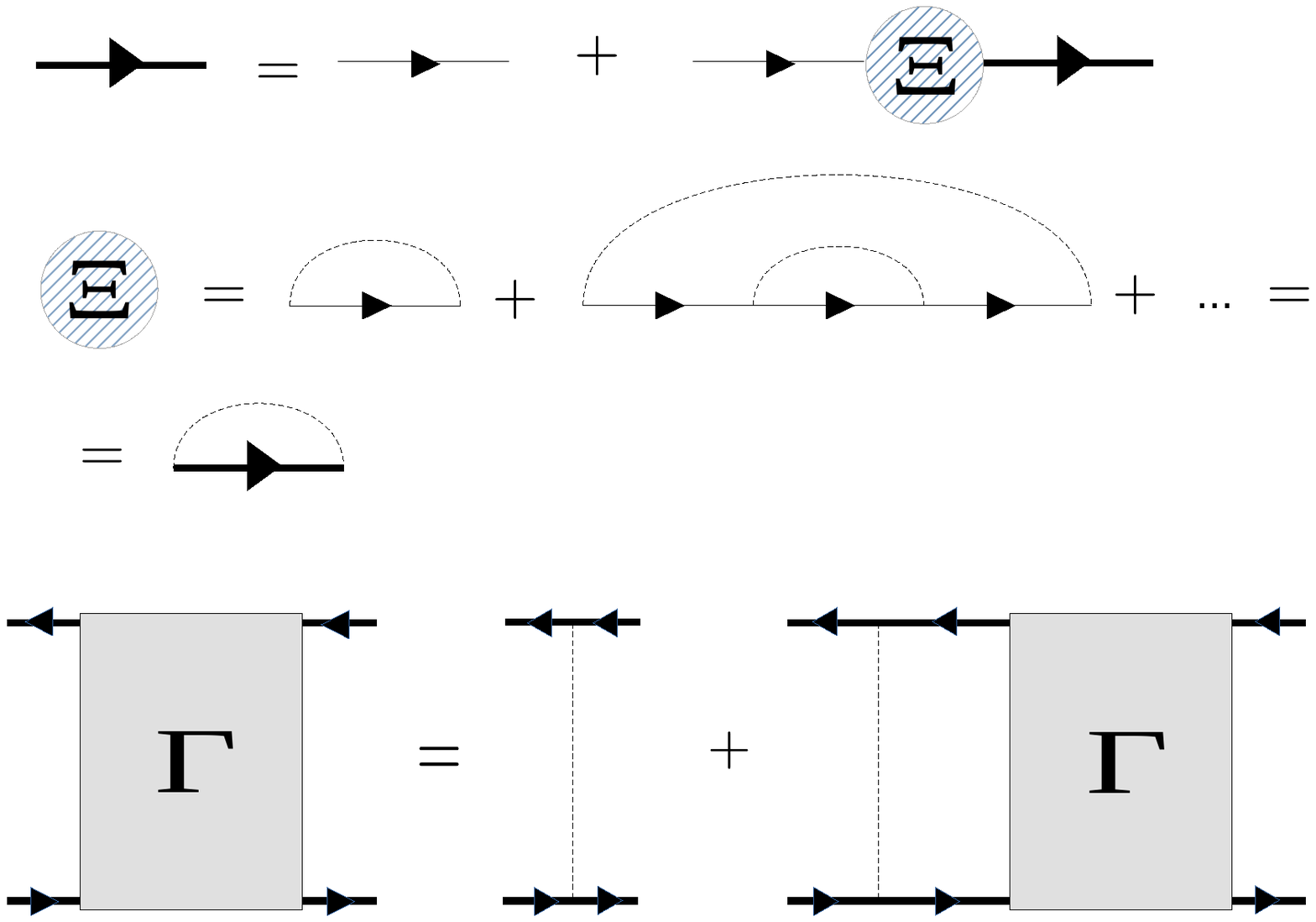}
\caption{The Non-Crossing Approximation series.
\newline
The first line of the figure illustrates the Dyson series, the second defines the fermionic self-energy as summation over the "rainbow" diagrams, and the third defines an irreducible vertex with Maki-Thompson contribution (\cite{Maki_supercond, Thomps_supercond.}).}
\label{fig:NCA_definition}
\end{figure}

Interestingly, there is a further  connection with the MFT predictions.
We can go beyond the first order in perturbation theory and re-sum all the diagrams in Fig.~\ref{Diffusion_renoormalization_1} into a series as shown in Fig.~\ref{fig:NCA_definition}.
This series is traditionally called the ``Non-Crossing Approximation'' (``NCA'' for brevity).
Of course, a self-consistent treatment of the perturbation theory would require us to also include the diagrams from Fig.~\ref{fig:Diffusion_Renormalization_2}. 
We, however, ignore this at the moment.

\begin{figure}
\centering \includegraphics[width=\linewidth]{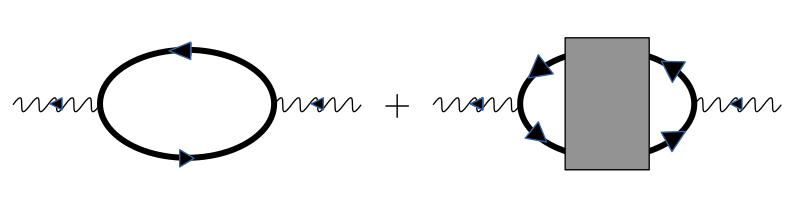}
\caption{``Dressed'' polarization bubble.
This contribution amounts to including all ``NCA'' diagrams, including the ``empty'' bubble from Eq.~(\ref{eq:Polarization_bubble}).}
\label{fig:Dressed_polarization_bubble}
\end{figure}
This resummation procedure reduces to finding solutions for two self-consistency equations:
\newline
one for the fermionic self-energy $\Xi(K)$:
\begin{equation}
\Xi(K) = \frac{-u_0^2}{\gamma (\lambda a)^2} \frac{a}{L} \sum_Q \frac{e^{\mp i0^+\nu}}{-i(\omega \pm \nu -\varepsilon_{k \pm q}) \pm \frac{\gamma}{2} - \Xi(K)} ~,
\label{eq:fermionic_NCA_self-energy}
\end{equation}
and the other for the irreducible vertex $\Gamma(K,K',Q)$:
\begin{equation}
\begin{split}
&\Gamma(K',K,Q) = -\frac{2u^2_0}{\gamma(\lambda a)^2} - \\
& - \frac{2u^2_0}{\gamma (\lambda a)^2}\frac{a}{L}\sum_{K''}g^{dr}_R(K''+Q)g^{dr}_A(K'') \Gamma(K'',K,Q) ~.
\end{split}
\label{eq:irreducible vortex}
\end{equation}
The factor $\frac{-2u^2_0}{\gamma (\lambda a)^2}$ is coming from the propagator Eq.~(\ref{eq:propagaotr_cl_cl}) and an additional $\frac{1}{2}$ in Eq.~(\ref{eq:fermionic_NCA_self-energy}) is coming from the rule for the ``arch'' diagrams in Fig.~\ref{fig:arch}.
The ``$\pm$'' defines whether we work with ``forward'' or ``Backward'' fermionic propagators.
Assuming that $\Xi(K) = \Xi(\omega,k) \approx \Xi(k)$ and $\Gamma(K',K,Q) \approx \Gamma(Q)$ gives us:
\begin{equation}
\Xi(K) = \mp \frac{u_0^2}{\gamma (\lambda a)^2}
\end{equation}
for the fermionic self-energy;
\begin{equation}
g^{\text{dr}}_{R/A}(\omega, k) = \frac{1}{-i(\omega - \varepsilon_k) \pm \frac{\gamma}{2}(1 + \frac{2 u_0^2}{\gamma^2 (\lambda a)^2})}
\end{equation}
for the ``dressed'' Green's function; and
\begin{equation}
\Gamma(Q) = -\frac{2u^2_0}{\gamma (\lambda a)^2}\frac{1}{1+\frac{2u^2_0}{\gamma(\lambda a)^2}\Pi^{\text{dr}}(Q)}
\label{eq:irreducible_vertex}
\end{equation}
for the ``irreducible vertex.''
We define $\Pi^{\text{dr}}(Q)$ by analogy with Eq.~(\ref{eq:Polarization_bubble})
\begin{equation}
\begin{split}
& \Pi^{dr}(Q)=  \frac{a}{L} \sum_K g_R^{\text{dr}}(K+Q) g_A^{\text{dr}}(K) \approx \\ 
& \approx -\frac{1}{\gamma(1+\frac{2u^2_0}{\gamma^2(\lambda a)^2})} + \frac{\left[-i\nu + \frac{D_0q^2}{(1+\frac{2u^2_0}{\gamma^2(\lambda a)^2})} \right] }{\gamma^2(1+\frac{2u^2_0}{\gamma^2(\lambda a)^2})^2} ~.
\end{split}
\end{equation}
Using this to evaluate the contributions in Fig.~\ref{fig:Dressed_polarization_bubble} and expanding in $\nu, q$ we can obtain the effective action restricted to ``NCA'' contributions as:
\begin{equation}
\begin{split}
S_{\text{quad}}^{\text{NCA-only}} & =  \sum_Q \frac{1}{4} \left[\gamma+\gamma^2\Pi(Q)+\gamma^2\Gamma(Q)\Pi^2(Q)\right] \bar{\Delta}_Q \Delta_Q = \\
& = \sum_Q \frac{1}{4} \left[-i\nu + \frac{D_0 q^2}{1 + \frac{2u_0^2}{\gamma^2 (\lambda a)^2}} \right] \bar{\Delta}_Q \Delta_Q ~.
\end{split}
\end{equation}
From this we can extract the diffusion constant:
\begin{equation}
D_{\text{NCA}} = \frac{D_0}{1 + \frac{2u_0^2}{\gamma^2 (\lambda a)^2}} ~.
\end{equation}
The full result of Ref.~\cite{MFT_Diffusion} can be reformulated as: 
\begin{equation}
D_{\text{MFT}} = D_0 \left[ \frac{1}{1+\left(\frac{u_{\text{eff}}}{\gamma_{\text{eff}}} \right)^2} + \frac{\frac{1}{2} \left(\frac{u_{\text{eff}}}{\gamma_{\text{eff}}} \right)^2}{1 + \left(\frac{u_{\text{eff}}}{\gamma_{\text{eff}}} \right)^2} \right] ~,
\end{equation}
with some model-dependent effective strengths of the interaction $u_{\text{eff}}$ and noise $\gamma_{\text{eff}}$.
Comparing the two results, we can see that the form of $D_{\text{NCA}}$ is very similar to the first part of the of $D_{\text{MFT}}$, up to the definition $\frac{u_{\text{eff}}}{\gamma_{\text{eff}}}$.

This suggests that the MFT result can be obtained through some diagrammatic resummation.
However, implementing such resummation scheme is beyond the scope of this paper and we leave it for future work.

\subsection{Qualitative corrections to the diffusion}
\label{subsec:Dqualcorr}
We are interested in obtaining the corrections to diffusion predicted from the EFT in Ref.~\cite{Corrections_to_Diffusion}.
In the absence of interactions, the space of fermionic bilinears is closed under the evolution, and there are no such corrections.
In Sec.~\ref{sec:spinhalf}, we will see that adding the two-cite interactions $Z_j Z_{j+1}$ to the generators of Brownian circuits with zero mean (hence entering only ``dissipative'' parts) also does not produce any IR-divergent corrections. 
However, the presence of coherent such interactions (i.e., generators of Brownian circuits whose amplitudes have non-zero mean) can produce such corrections.
This is because coherent interactions generate terms that do not conserve the number of magnons, e.g., of the form 
\begin{equation}
\frac{a}{16L} \sum_{Q,Q',Q''} R(Q,Q',Q'') \bar{\Delta}_{Q-Q'-Q''} \bar{\Delta}_{Q''} \bar{\Delta}_{Q'} \Delta_{Q} + \text{c.c.} ~,
\label{eq:definition_of_Gamma}
\end{equation}
where we have taken out the factor $\frac{1}{16}$ coming from $(\frac{\gamma}{2})^4$ for convenience.
We will consider only $R(Q,Q',Q'') \propto q^2$.

Below we investigate such terms and show that they, indeed, lead to the IR-divergent corrections described in Ref.~\cite{Corrections_to_Diffusion}.
Before we proceed, it is worth noting that the ``magnon'' variables in the way we defined them are not ``true'' gapless variables (see App.~\ref{appendix:Action_in_phase_variables}).
Therefore they, generally, are not suitable to work with beyond the terms quadratic in $\bar{\Delta}$, $\Delta$.
However, they are convenient to illustrate the mechanism of ``magnon non-conservation,'' and we expect the calculation done in these variables to still capture the IR-divergent corrections up to a numerical coefficient.
 
\begin{figure}
\centering
\includegraphics[width=0.8\linewidth]{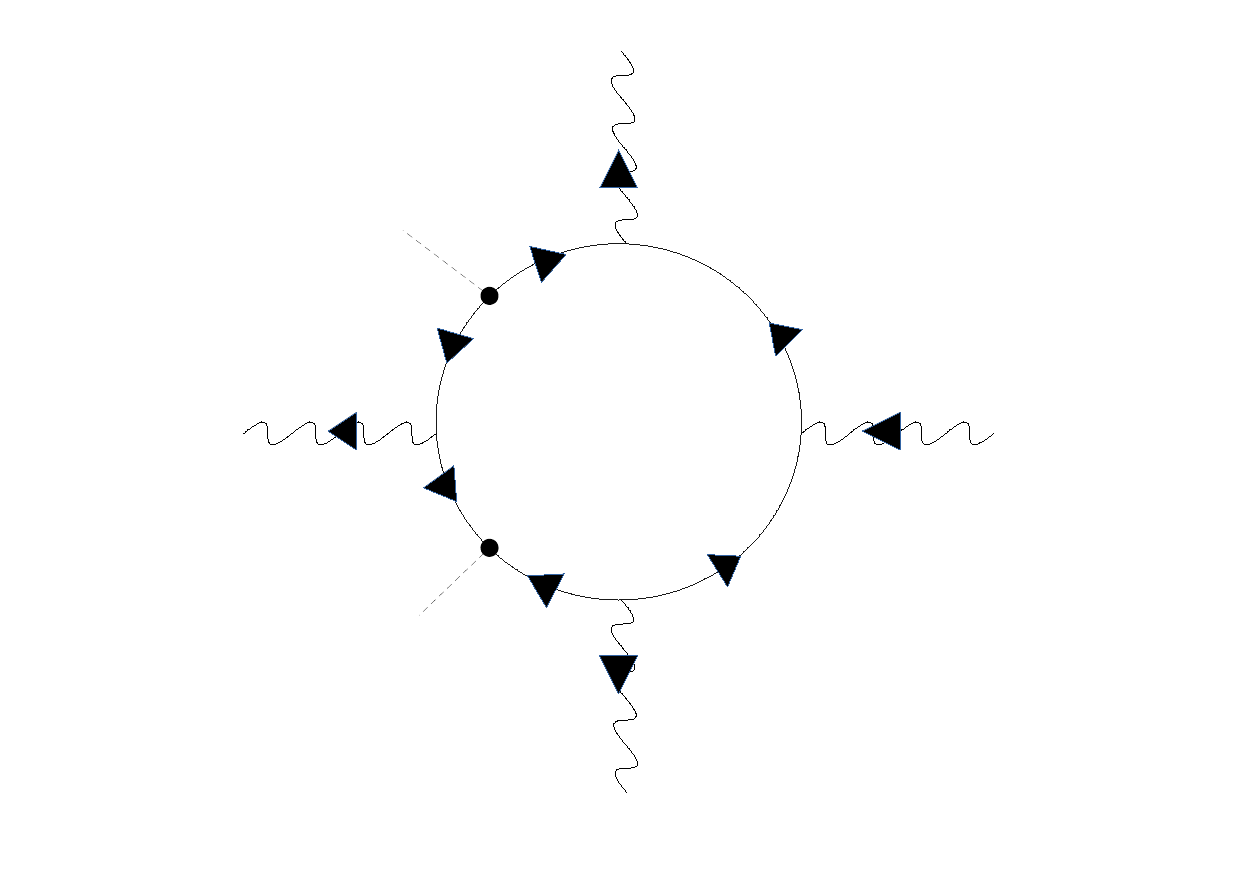}
\caption{An illustration of how the presence of the $\phi_{\text{qu}}$ node gives rise to ``magnon non-conserving'' terms.
The $\phi_{\text{qu}}$ node should be located between two outgoing (or incoming) magnon lines.}
\label{fig:template_particle_non_conserving}
\end{figure}

There are two possible ways to get ``magnon non-conserving'' terms.
One is to have the $\bar{\Delta} + \Delta$ nodes---the ``wiggly'' lines without arrows in Fig.~\ref{fig:nodes}.
The other is to insert the $\tilde{\phi}_{\text{qu}}$ node between two $\bar{\Delta}$ or $\Delta$ nodes, as illustrated in Fig.~\ref{fig:template_particle_non_conserving}.
Let us consider all possible diagrams listed in Sec.~\ref{list:possible_diagrams} that correspond to four-magnon terms and are magnon non-conserving.

\begin{figure}[h]
\includegraphics[width=\linewidth]{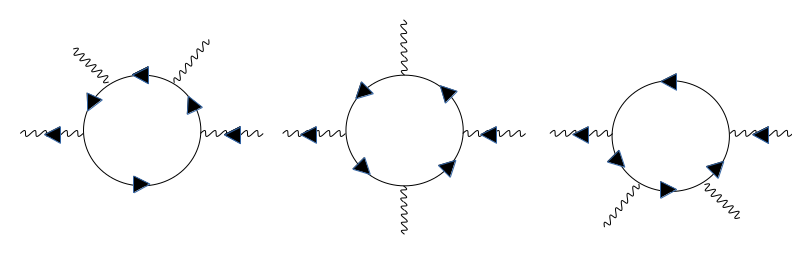}
\caption{The magnon non-conserving terms coming from the fermionic loops with $(\bar{\Delta} + \Delta)$ nodes defined in Fig.~\ref{fig:nodes}.
The momentum $q$ is assigned to the incoming ``magnon,'' $q-q'-q''$ to the outgoing, and $q'$ and $q''$ are assigned to the arrowless lines.}
\label{fig:non-conserving_nodes}
\end{figure}

First, we account for the contributions only with ``wiggly, arrowless'' lines, which are illustrated in Fig.~\ref{fig:non-conserving_nodes}. 
Formally, such diagrams produce both magnon-conserving $\bar{\Delta} \bar{\Delta} \Delta \Delta$ and magnon non-conserving $\bar{\Delta} \bar{\Delta} \bar{\Delta} \Delta$ contributions.
We are going to be interested only in the latter.

Following the form Eq.~(\ref{eq:definition_of_Gamma}), we will denote the magnon non-conserving contribution from this diagrams as $R_1(Q,Q',Q'')$.
Evaluating it we obtain
\begin{equation}
R_1(Q,Q',Q'') = -\frac{2 D_0 u_0^2}{\gamma^2 \lambda^2} q \, q' \, q'' \, (q - q' - q'') ~.
\end{equation}
This is proportional to $q^4$ and, therefore, of the higher order in momenta then what we are interested in.

\begin{figure}
\includegraphics[width=\linewidth]{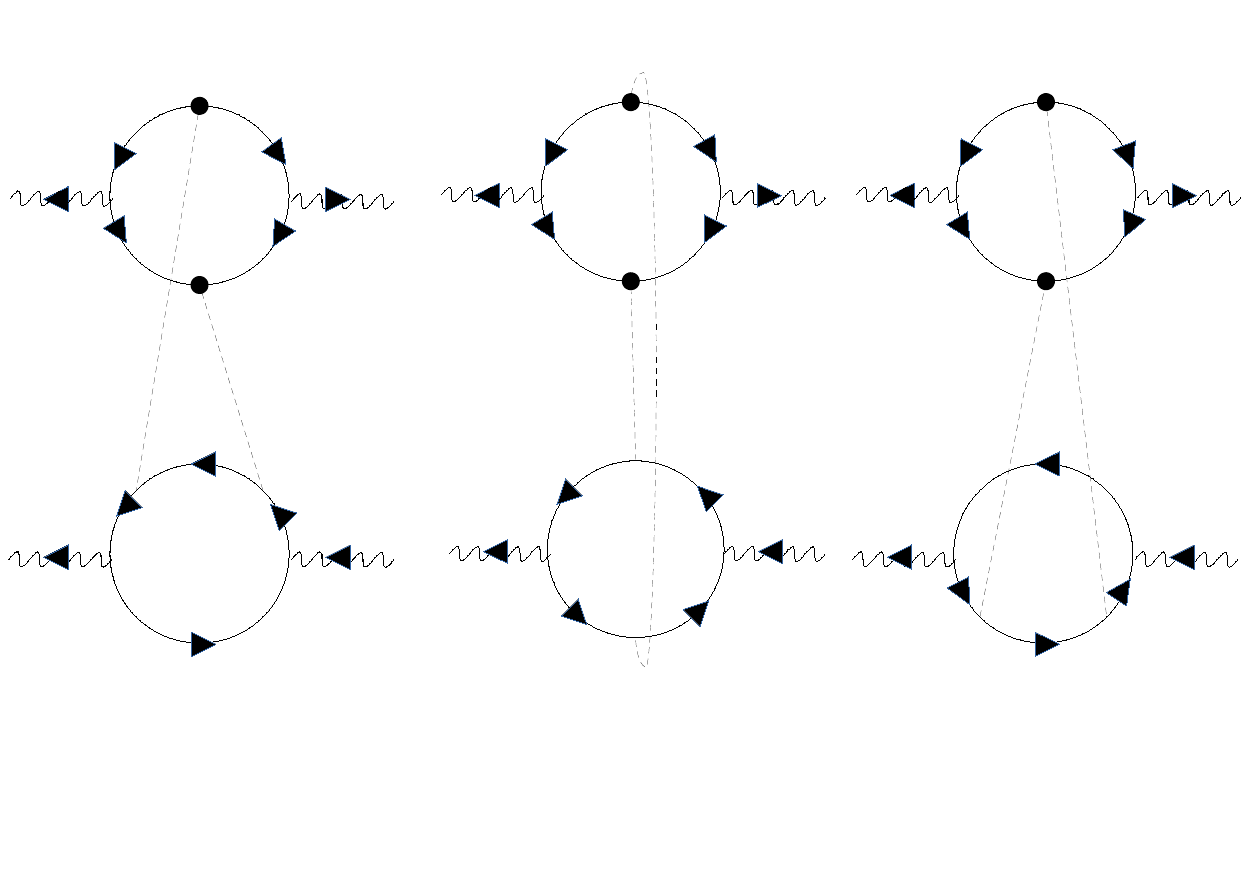} 
\caption{The magnon non-conserving terms obtained from merges of two fermionic loops.
The momentum $q$ is assigned to the ``incoming'' magnon line, and momenta $q'$, $q''$, $q-q'-q''$ are assigned to the ``outgoing'' lines.
Note that, as these contributions come from the term $\langle (\delta S)^2 \rangle_{S_{\text{quad},\tilde{\phi}}} - \langle \delta S \rangle_{S_{\text{quad},\tilde{\phi}}}^2$ in Eq.~(\ref{Action_with_fluctuations_and_interactions_2.0}), they come with an additional factor of $-\frac{1}{2}$.
 The total contribution of such diagrams to the effective action is $R_2$ in Eq.~(\ref{eq:merges}).
}
\label{fig:merges}
\end{figure}

\begin{figure*}
\centering
\includegraphics[width=\textwidth]{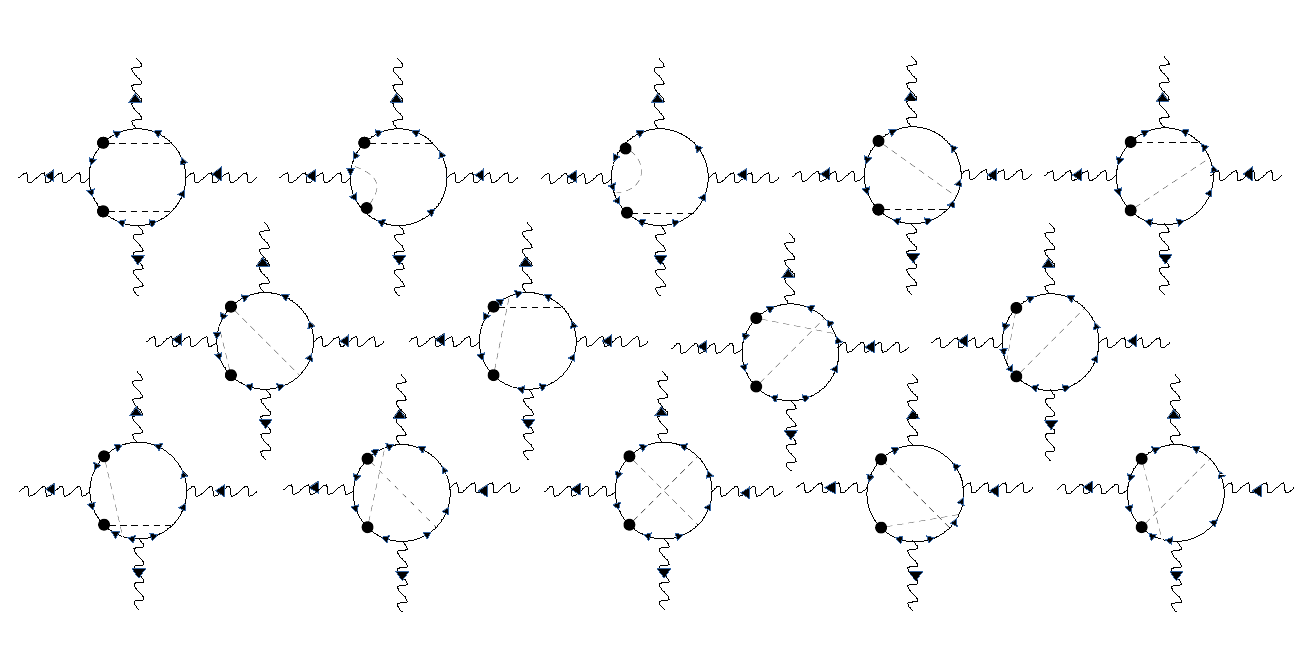}
\caption{Non-vanishing magnon non-conserving contributions coming from contractions of 8-point vertices.
As before, the momentum $q$ is assigned to the incoming magnon line, and $q'$, $q''$, $q-q'-q''$ to the outgoing ones.
 The total contribution of such diagrams to the effective action is $R_3$ in Eq.~(\ref{eq:magnon_non_conserving_term}).}
\label{fig:Non_conserving_contributing_terms}
\end{figure*}

Next, we turn to the contributions with two $\langle \tilde{\phi}_{\text{qu}} \tilde{\phi}_{\text{cl}}\rangle$ contractions. They come in two different forms: merging two 4-point vertices together and contracting 8-point vertices.
Such contributions are respectively illustrated in Figs.~\ref{fig:merges} and \ref{fig:Non_conserving_contributing_terms}, and we will denote them correspondingly as $R_2(Q,Q',Q'')$ and $R_3(Q, Q',Q'')$.
Direct evaluation of the diagrams in Fig.~\ref{fig:merges} gives us 
\begin{equation}
R_2(Q,Q',Q'') = \frac{D_0 u_0^2}{6 \gamma^2 (\lambda a)^2} q^2 ~.
   \label{eq:merges}
\end{equation}
\newline
We are left with evaluating the terms in Fig.~\ref{fig:Non_conserving_contributing_terms}.
These contributions are obtained by inserting the nodes attached to $\tilde{\phi}_{\text{cl}}$ into the vertex in Fig.~\ref{fig:template_particle_non_conserving} in all possible configurations, and then going over all possible contractions of $\tilde{\phi}_{\text{qu}}$ and $\tilde{\phi}_{\text{cl}}$.
Evaluating all the contributions, we get
\begin{equation}
R_3(Q,Q',Q'') = - \frac{D_0 u_0^2}{3 \gamma^2 (\lambda a)^2} q^2 ~.
\label{eq:magnon_non_conserving_term}
\end{equation}

\begin{figure*}
\includegraphics[width=\textwidth]{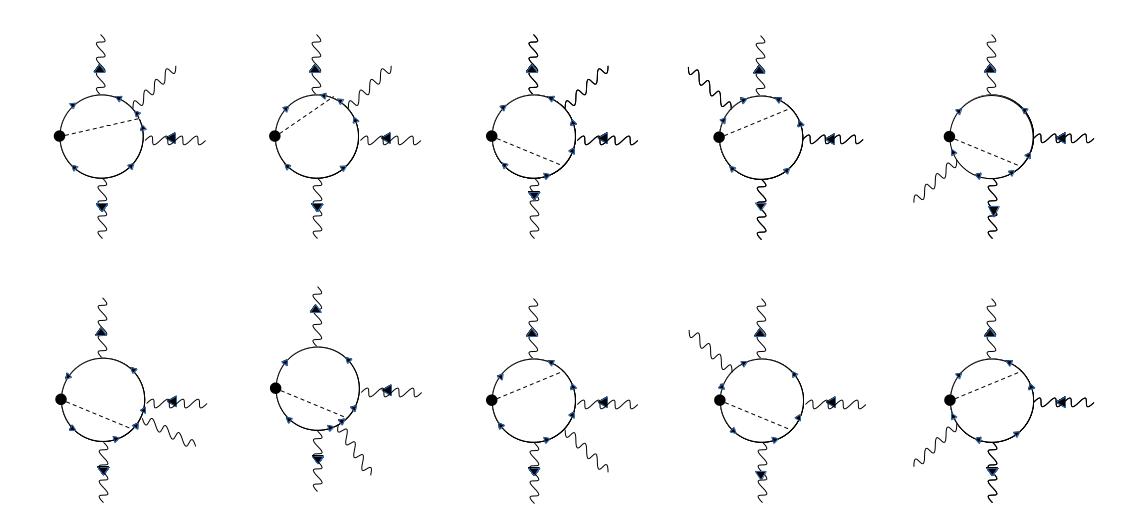}
\caption{The terms with one contraction $\langle \phi_{\text{qu}} \phi_{\text{cl}} \rangle$ and one node $(\bar{\Delta} + \Delta)$ (as illustrated in Fig.~\ref{fig:nodes}).
As we are interested only in magnon non-conserving contribution, the ``arrowless'' line should be treated as an ``outgoing'' line.
As before, we assign the momentum $q$ to the ``incoming'' magnon line, and $q'$, $q''$, $q-q'-q''$ to the rest. The total contribution of such diagrams to the effective action is $R_4$ in Eq.~(\ref{eq:new_non-conserving_contributions}).}
\label{fig:New_non_conserving_terms}
\end{figure*}

Finally, we calculate the terms that have one contraction $\langle\tilde{\phi}_{\text{qu}}\tilde{\phi}_{\text{cl}}\rangle$ and a non-conserving node $(\bar{\Delta}+\Delta)$, which are illsutrated on the figure \ref{fig:New_non_conserving_terms}. Extracting the symmetrized coefficient for the corresponding non-conserving term, we get:
\begin{equation}
\begin{split}
R_4(Q,&Q',Q'') = \frac{2u_0^2}{ \gamma^2 (\lambda a)^2} \bigg[ \frac{i}{3} \nu + 3 D_0 q^2 - \\
& - D_0 \frac{q'^2 + q''^2 + (q-q'-q'')^2}{3} \bigg] ~.
\end{split}
\label{eq:new_non-conserving_contributions}
\end{equation}

\begin{figure}[h]
\includegraphics[width=0.6\linewidth]{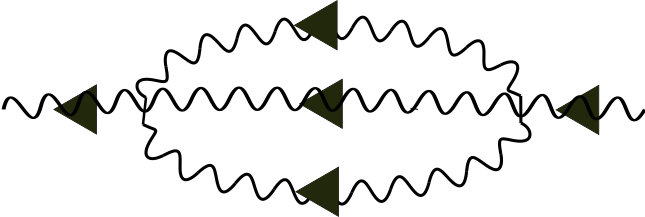}
\caption{The self-energy diagram that is responsible for the IR-divergent contribution.}
\label{fig:IR-divergent_contribution}
\end{figure}

Adding up all the contributions $R_1$ through $R_4$ together, we obtain:
\begin{equation}
\begin{split}
R(Q,& Q^\prime, Q^{\prime\prime}) = \frac{u_0^2}{6 \gamma^2 (\lambda a)^2} \bigg[35 D_0 q^2 + \\
+4\bigg(i\nu -&D_0 \big((q-q^\prime-q^{\prime\prime})^2 + {q^\prime}^2 + {q^{\prime\prime}}^2 \big)\bigg) \bigg] ~.
\end{split}
\end{equation}
Let us now consider the action
\begin{equation}
\begin{split}
& S_{\text{eff}} = \sum_Q \frac{1}{4} \left[-i\nu + D q^2 \right] \bar{\Delta}_Q \Delta_Q + \\
& + \frac{a}{16 L} \sum_{Q,Q',Q''}R(Q,Q^\prime,Q^{\prime\prime}) \Delta_Q \bar{\Delta}_{Q'} \bar{\Delta}_{Q''} \bar{\Delta}_{Q-(Q'+Q'')} + \text{c.c.} \\
& + \dots ~,
\end{split}
\label{eq:non-conserving_action}
\end{equation}
where we have neglected all the ``magnon-conserving'' terms.
We can estimate the contribution of the shown magnon non-conserving quartic terms by evaluating the self-energy in Fig.~\ref{fig:IR-divergent_contribution}.
Note that strictly evaluating this contribution gives us also a small ``mass'' term for the magnon field.
This is because, as we mentioned before, $\bar{\Delta}$, $\Delta$ are not ``true'' gapless variables; such mass term would not appear for the appropriate ``phase variables'' described in App.~\ref{appendix:Action_in_phase_variables}.
We will hence focus only on the IR-divergent contribution from this diagram and ignore other contributions.
Evaluating this contribution gives us
\begin{equation}
\Sigma(\nu, q)_{\text{IR diverg.}} = \bigg(\frac{35}{16}\bigg)^2 \frac{D_0^2 u_0^4}{36 \gamma^4 (\lambda a)^4}\, q^4 \log\left(-i\nu + D_0\frac{q^2}{3} \right) ~,
\label{IR-divergent_correction}
\end{equation} 
where the frequency-dependent terms have been absorbed the "mass" and diffusion renormalization.

The $q^4 \log\left(-i\nu + D\frac{q^2}{3} \right)$ is exactly the form of IR divergent corrections that were obtained in the effective field theory in Ref.~\cite{Corrections_to_Diffusion} and in certain kinetically constraint models in Ref.~\cite{McRoberts2025exact}.
As was shown in Ref.~\cite{Corrections_to_Diffusion}, it leads to the late-time autocorrelation behavior of the form
\begin{equation}
A\frac{1}{\sqrt{t}} + B \frac{\log t}{t^{\frac{3}{2}}} ~, \qquad
B \propto \frac{u_0^4}{\gamma^4 (\lambda a)^4} ~.
\end{equation}
These corrections can also be derived using perturbation theory in the strong-noise limit.
Such a derivation is provided in App.~\ref{appendix:Perturvative_super-Hamiltonian}, where the answer differs from the field theory only by a numerical coefficient of order $O(1)$.

\section{Spin-1/2 Brownian circuits with U(1) symmetry} 
\label{sec:spinhalf}
In this section, we will revisit the super-Hamiltonian treatment from Ref.~\cite{Moudgalya2023Symm2GS} of Brownian circuit models for spin-1/2 systems with U(1) symmetry.
We describe each spin-1/2 degree of freedom using Pauli matrices $X_j, Y_j, Z_j$, where $j$ is the lattice site label.
Throughout, we use the $Z$-basis as the computational basis, e.g., when performing the Choi-Jamiolkowski operator-to-state mapping in the double space formalism.

Reference~\cite{Moudgalya2023Symm2GS} studied Brownian circuits generated by terms $\{Z_j\}$ and $\{X_j X_k + Y_j Y_k\}$, while for reasons that will become clear we will generalize from XX to XXZ generators: $\{X_j X_k + Y_j Y_k + \Delta Z_j Z_k\}$ with some anisotropy parameter $\Delta$, which for simplicity we take to be the same on all bonds.

\subsection{Super-Hamiltonian in the double space}
We follow Ref.~\cite{Moudgalya2023Symm2GS} for all super-Hamiltonian developments and notations.
For each physical site $j$, working in the double space formulation for operators, we have two spin-1/2 degrees of freedom, described by independent Pauli matrix vectors $\vec{\sigma}_{j,t} = (X_{j,t}, Y_{j,t}, Z_{j,t})$ and $\vec{\sigma}_{j,b} = (X_{j,b}, Y_{j,b}, Z_{j,b})$, visualized as being in the ``top'' or ``bottom'' layer of the ``bilayer'' picture of the double space.
Assuming no coherent terms (i.e., all couplings in the Brownian circuits have zero average value), we obtain the following super-Hamiltonian
\begin{equation}
\mathcal{P} = \sum_j h_j \mathcal{L}_{Z_j}^2 + \sum_{\langle jk \rangle} J_{jk} \mathcal{L}_{XXZ_{jk}}^2 ~,
\label{eq:superH4spinhalf}
\end{equation}
with positive couplings $h_j$ and $J_{jk}$ (since they arise as variances of random physical couplings).
We have
\begin{equation}
\mathcal{L}_{Z_j}^2 = 2 (1 - Z_{j,t} Z_{j,b}) ~,
\label{eq:L_Z_j}
\end{equation}
and
\begin{widetext}
\begin{equation}
\begin{aligned}
\mathcal{L}_{XXZ_{jk}}^2 &= 
2 \Big[ 2 - Z_{j,t} Z_{k,t} - Z_{j,b} Z_{k,b} - (X_{j,t} X_{k,t} + Y_{j,t} Y_{k,t}) (X_{j,b} X_{k,b} + Y_{j,b} Y_{k,b}) \Big] 
+ 2 \Delta^2 \big(1 - Z_{j,t} Z_{k,t} Z_{j,b} Z_{k,b} \big)
\\
& - 2\Delta \Big[ (X_{j,t} X_{k,t} + Y_{j,t} Y_{k,t}) (1 + Z_{j,b} Z_{k,b}) + (X_{j,b} X_{k,b} + Y_{j,b} Y_{k,b}) (1 + Z_{j,t} Z_{k,t}) \Big] ~.
\end{aligned}
\label{eq:LXXZjk}
\end{equation}
\end{widetext}

If we are looking for the ground state of this super-Hamiltonian, we can perform direct analysis as in Ref.~\cite{Moudgalya2023Symm2GS}.
We first minimize the on-site terms $\mathcal{L}_{Z_j}^2$, concluding that on each physical site (each rung of the bilayer) we must have $Z_{j,t} Z_{j,b} = 1$, which defines ``composite spin'' subspace spanned by $\{|\up_t \up_b\rangle\!\rangle, |\dn_t \dn_b\rangle\!\rangle\}$ on each rung.
Examining the action of $\mathcal{L}_{XXZ_{jk}}^2$ in this subspace, we find that it preserves this subspace and acts as a ferromagnetic Heisenberg term $4 (1 - \vec{\widetilde{\sigma}}_j \cdot \vec{\widetilde{\sigma}}_k)$, where $\vec{\widetilde{\sigma}}$ refers to Pauli operators defined for the composite spins.
(As explained in App.~\ref{appendix:good_variables}, this is special for the chosen generators and is not true for more general Brownian circuit generators; what is true in general is that the ground states are in this composite spin space and have specific form of the ferromagnetic manifold with maximal total spin.)
Note that this $\mathcal{L}_{XXZ_{jk}}^2|_{\text{comp.}}$ happens to be independent of $\Delta$.
From here, e.g., we can immediately take results from Ref.~\cite{Moudgalya2023Symm2GS} about the ground state manifold and $Z$-$Z$ physical spin autocorrelations.

In App.~\ref{appendix:good_variables} we discuss this and more general super-Hamiltonians further, casting them using what we call ``good variables,'' namely two new two-level degrees of freedom (in tensor product) for each physical site.
The above-mentioned results become clear in these variables, hence we refer to this appendix for details of such direct demonstration.

With this understanding and ability to check against such direct super-Hamiltonian results, we now turn to developing a path integral approach in the double space.
The main motivation is that such a field-theoretic approach may be more readily extended beyond such examples with exactly known hydrodynamic modes. A possible approach for constructing such path-integrals was introduced in the works \cite{Tiutiakina_Field, Swann2025spacetime, nlsm_for_monit}, where they used generalized "spin-coherent states" for the $SO(2N)$ groups. Here we use a related, but slightly different approach that uses integration over the random states in the doubled space.

\subsection{Bosonic field theory of the double space}
We first remind readers a convenient approach to obtain a path integral for the usual spin-1/2 degree of freedom using Haar's measure.
Namely, taking a random spin-1/2 state parametrized by $\vec{z} = (z_1, z_2)^T \in \mathbb{C}^2$ with $|\vec{z}|^2 := |z_1|^2 + |z_2|^2 = 1$,
\begin{equation}
\ket{\vec{z}} := z_1 \ket{\uparrow} + z_2 \ket{\downarrow},
\label{eq:CP1}
\end{equation}
we have a resolution of identity
\begin{equation}
\mathbb{1} = \mathcal{N} \int d\bar{z}_1 dz_1 d\bar{z}_2 dz_2\; \delta(|z_1|^2 + |z_2|^2 - 1) \ket{\vec{z}}\!\bra{\vec{z}} ~.
\end{equation}
This then becomes foundation for developping the path integral in the standard way, and the result is also known as the CP$^1$ model and is also equivalent to the path integral using Schwinger boson representation of spin-1/2~\cite{auerbach}; we refer to App.~\ref{app:CPN} for details.

Here we take a generalization of this approach to develop path integral for a four-level system formed by $j,t$ and $j,b$ spins in the double space associate with site $j$.
Namely, we can construct a Haar's measure using a random quartit parametrized by $\vec{u} = (u_1, u_2, u_3, u_4)^T \in \mathbb{C}^4$, with $|\vec{u}|^2 := |u_1|^2 + |u_2|^2 + |u_3|^2 + |u_4|^2 = 1$,
\begin{equation}
\kett{\vec{u}} := u_1 \kett{\up_t \up_b} + u_2 \kett{\up_t \dn_b} + u_3 \kett{\dn_t \up_b} + u_4\kett{\dn_t \dn_b} ~,
\label{eq:spinorfordoubled}
\end{equation}
with resolution of identity
\begin{equation}
\mathbb{1} = \mathcal{N} \int \prod_{m=1}^4 d\bar{u}_m du_m \; \delta\big(\sum_{m=1}^4 \bar{u}_m u_m - 1 \big) \kett{\vec{u}} \braa{\vec{u}} ~.
\end{equation}
To evaluate expectation values of terms in the super-Hamiltonian in such a state, we rewrite each term such that factor acting on the rung $j$ has the form $\sigma^\alpha_{j,t} \sigma^\beta_{j,b}$ with $\alpha, \beta \in {0,1,2,3}$, and use tabulated expectation values for such single-rung operators. 
\begin{equation}
    \braa{\vec{u}} \sigma^\alpha_{j,t} \sigma^\beta_{j,b}\kett{\vec{u}}=\begin{pmatrix}
        u_1 & u_2 & u_3 & u_4
    \end{pmatrix} \sigma^\alpha_{j,t} \otimes\sigma^\beta_{j,b} \begin{pmatrix}
        u_1 \\ u_2 \\ u_3\\ u_4\\
    \end{pmatrix}
\end{equation}

We can now develop path integral for calculations with $e^{-\mathcal{P} t}$. A tedious but straightforward calculation of expectation values for \ref{eq:L_Z_j} and \ref{eq:LXXZjk} leads us to an action:
\begin{widetext}
\begin{equation}
        \begin{split}
            & S = \int_0^T dt \bigg\{ \sum_j \Big[\sum_m \bar{u}_{j,m} \partial_t u_{j,m}) + i \lambda_j \big(\sum_m |u_{j,m}|^2 - 1 \big) + 2 h (-n_{j;14} + n_{j;23}) \Big] + \\ 
            & + \sum_{\langle jk \rangle} \Big[ 4 J_{jk} (1-\Delta^2) (n_{j;14} n_{k;14} + n_{j;23} n_{k,23}) - 8 J_{jk} (1 -\Delta) (|F_{jk;14}|^2 + |F_{jk;23}|^2) - 8 J_{jk} \Delta |F_{jk;14} + F_{jk;23}|^2 \Big] \bigg\} ~.
        \end{split}
    \end{equation}
\end{widetext}

Here we have dropped unimportant constants and organized so as to write the cross term between $F_{jk;14}$ and $F_{jk;23}$ via $|F_{jk;\text{tot}}|^2$, with $F_{jk;\text{tot}} = F_{jk;14} + F_{jk;23}$, in anticipation of later Hubbard-Stratonovich decouplings.
We have also introducing a fluctuating field $\lambda_j(t)$ to enforce the constraint $\sum_m |u_m|^2 = 1$ at each space-time point.
[Note that one can also rewrite the action using terms $\mathcal{A}_{jk;ab} := u_{j,a} u_{k,b} - u_{j,b} u_{k,a}$, using relation $\bar{F}_{jk;ab} F_{jk;ab} +\bar{\mathcal{A}}_{jk;ab} \mathcal{A}_{jk;ab} = n_{j;ab} n_{k;ab}$.
However, since we have a local order parameter, it is more convenient to work with the on-site densities $n_{j;ab}$]

We see that despite the rather complicated form of $\mathcal{L}_{XXZ_{jk}}^2$ in Eq.~(\ref{eq:LXXZjk}), it gets neatly organized in this path integral.
First, we note that we immediately see the tendency for the $u_{2,3}$ fields to be gapped out by the on-site term $h$, particularly when we use the constraint to write it as $4 h n_{j;23}$.
The low-energy fields are then $u_{1,4}$, as anticipated.

Second, when $\Delta = 0$, we see that the sectors [14] and [23] are not coupled to each other except for the constraints.
The term $n_{j;ab} n_{k;ab} - 2 \bar{F}_{jk;ab} F_{jk;ab}$ in each sector, $[ab] = [14]$ or $[23]$, essentially describes a Heisenberg ferromagnet in that sector but without the restriction $n_{j;ab} = 1$; instead, we have the constraint $n_{j;14} + n_{j;23} = 1$.

Turning to general $\Delta$, we see that it directly couples the sectors [14] and [23].
For simplicity, we assume $|\Delta| < 1$.
[$\Delta = 1$ has additional structure associated with the SU(2) symmetry of the XXX generators also discussed in Ref.~\cite{Moudgalya2023Symm2GS}; we will be able to connect with this limit as well.]
Now, we want to study the behavior of the fields $u_m$ of this theory.
We expect there to be a ferromagnetic-like symmetry breaking.
In ferromagnets, symmetry breaking corresponds to a ``classical spin'' picking a direction on a sphere, which results in fixed uniform values for the spinor amplitudes in Eq.~(\ref{eq:CP1}).
We can treat the double space spinor in Eq.~(\ref{eq:spinorfordoubled}) as a parametrization of a direction on a higher-dimensional sphere.
As we will discuss, a Strong-to-Weak Spontaneous Symmetry Breaking (SW-SSB) will correspond to choosing a particular direction on a submanifold of that sphere.

It is convenient for the future calculations to decouple the various quartic interaction terms using corresponding Hubbard-Stratonovich transformations.
For the terms $|F_{jk}|^2$, where $F_{jk}$ can stand for $F_{jk;14}$, $F_{jk;23}$, or $F_{jk;\text{tot}} = F_{jk;14} + F_{jk;23}$, we can use standard decoupling as in the Schwinger boson theory for spin-1/2 ferromagnet:
\begin{equation}
e^{\kappa \bar{F}_{jk} F_{jk}} = \int d\bar{Q}_{jk} dQ_{jk}\, e^{-\frac{|Q_{jk}|^2}{\kappa} + \bar{Q}_{jk} F_{jk} + Q_{jk} \bar{F}_{jk}} ~,
\end{equation}
where $\kappa > 0$ stands for appropriate coefficient when performing such development in the path integral: $\kappa = 8 J_{jk} (1 - \Delta)$ for the $F_{jk;ab}$ cases and $\kappa = 8 J_{jk} \Delta$ for the $F_{jk;\text{tot}}$ case (for conciseness here and below, we are not showing $dt$ multiplying each term in the exponent).

On the other hand, the $n_j n_k$ terms, where $n_j$ can stand for $n_{j;14}$ or $n_{j;23}$, are not in the standard form for decoupling.
We will treat them systematically by first expressing
\begin{equation}
n_j n_k =\frac{1}{4}\left[(n_j + n_k)^2 - (n_j - n_k)^2 \right] ~,
\end{equation}
and then introducing Hubbard-Stratonovich fields via
\begin{align}
& e^{-\kappa (n_j + n_k)^2} = \int d\mu_{jk}\, e^{-\frac{\mu_{jk}^2}{\kappa} + 2 i \mu_{jk} (n_j + n_k)}, \\
& e^{\kappa (n_j - n_k)^2} = \int d\phi_{jk}\, e^{-\frac{\phi_{jk}^2}{\kappa} + 2 \phi_{jk} (n_j - n_k)},
\end{align}
with appropriate positive $\kappa = J_{jk} (1 - \Delta^2)$ in each case.

Putting everything together, in the path integral we have the original fields $u_{jm} \in \mathbb{C}$, $\lambda_j \in \mathbb{R}$, as well as new fields $Q_{jk;[ab]}, Q_{jk;\text{tot}} \in \mathbb{C}$ and $\mu_{jk;ab}, \phi_{jk;ab} \in \mathbb{R}$, with the action
\begin{widetext}
\begin{equation}
\begin{aligned}
& S = \int_0^T dt \bigg\{ \sum_j \Big[\sum_m \bar{u}_{j,m} \partial_t u_{j,m}) + i \lambda_j \big(\sum_m |u_{j,m}|^2 - 1 \big) + 2 h (-n_{j;14} + n_{j;23}) \Big] + \\ 
& + \sum_{\langle jk \rangle} \sum_{[ab]} \Big[ \frac{\mu_{jk;ab}^2}{J_{jk} (1-\Delta^2)} - 2 i \mu_{jk;ab} (n_{j;ab} + n_{k;ab}) + \frac{\phi_{jk}^2}{J_{jk} (1-\Delta^2)} - 2 \phi_{jk;ab} (n_{j;ab} - n_{k;ab}) \Big] + \\
& + \sum_{\langle jk \rangle} \bigg[ \sum_{[ab]} \Big(\frac{|Q_{jk;ab}|^2}{8 J_{jk} (1-\Delta)} - \bar{Q}_{jk;ab} F_{jk;ab} - Q_{jk;ab} \bar{F}_{jk;ab} \Big)
+ \frac{|Q_{jk;\text{tot}}|^2}{8 J_{jk} \Delta} - \bar{Q}_{jk;\text{tot}} F_{jk;\text{tot}} - Q_{jk;\text{tot}} \bar{F}_{jk;\text{tot}} \bigg] \bigg\} ~.
\end{aligned}
\label{eq:SCP3final}
\end{equation}
\end{widetext}
Here and below, sums over (or references to) $[ab]$ run over cases $[14]$ and $[23]$.
The fields $u_{jm}$ now enter quadratically, and we consider integrating them out and studying saddle points for the effective action for the remaining fields.
Saddle point conditions are:
\begin{align}
& \langle n_{j;14} \rangle_0 + \langle n_{j;23} \rangle_0 - 1 = 0 ~, \\
& \mu_{jk;ab}^{(0)} = i J_{jk} (1 - \Delta^2) (
\langle n_{j;ab} \rangle_0 + \langle n_{k;ab} \rangle_0) ~, \\
& \phi_{jk;ab}^{(0)} = J_{jk} (1 - \Delta^2) (\langle n_{j;ab} \rangle_0 - \langle n_{k;ab} \rangle_0) ~, \\
& Q_{jk;ab}^{(0)} = 8 J_{jk} (1 - \Delta) \langle F_{jk;ab} \rangle_0 ~, \\
& Q_{jk;\text{tot}}^{(0)} = 8 J_{jk} \Delta \langle F_{jk;\text{tot}} \rangle_0 ~,
\end{align}
where the superscript ``$(0)$'' on the fields denotes the saddle-point values, and $\langle \dots \rangle_0$ denotes expectation value in the quadratic theory for the $u_{jm}$ at this saddle point.
The first line is the constraint recovered by extremizing with respect to $\lambda_j$, while in other lines $[ab]$ can be either $[14]$ or $[23]$.

We now assume saddle point values that are uniform in time and space.
We can perform analysis on a regular lattice in any dimension, but for simplicity we consider 1d chain with nearest-neighbor couplings $J_{j,j+1} = J$.
Integrating out the fields $u_{jm}$ relative to this saddle point is equivalent to solving for the ground state of the following mean field Hamiltonian
\begin{equation}
\begin{split}
& H_{\text{MF}} = \sum_{[ab]} \bigg\{ -\sum_j \big[ (\bar{Q}_{ab}^{(0)} + \bar{Q}_{\text{tot}}^{(0)}) F_{j,j+1;ab} + \text{H.c.} \big] + \\&+\sum_j \big(i \lambda^{(0)} - 4 i \mu^{(0)}_{ab} \big) n_{j;ab} \bigg\} 
+ \sum_j 2 h (-n_{j;14} + n_{j;23})~.
\end{split}
\end{equation}
Here $F_{j,j+1;14} = b_{j,1}^\dagger b_{j+1,1} + b_{j,4}^\dagger b_{j+1,4}$, $n_{j;14} = b_{j,1}^\dagger b_{j,1} + b_{j,4}^\dagger b_{j,4}$, etc., now refer to operators in terms of bosonic creation and annihilation operators $b_{jm}^\dagger, b_{jm}$ that would give rise to fields $\bar{u}_{jm}, u_{jm}$ in the usual bosonic coherent state path integral.
Note that we have already set $\phi_{jk;ab}^{(0)} = 0$ anticipating (and self-consistent with) the translationally-invariant saddle point.

We note that $i \lambda^{(0)} - 4 i \mu^{(0)}_{ab}$ are assumed real-valued at the saddle point and can be viewed as appropriate additions to ``chemical potentials'' in the $[14]$ and $[23]$ sectors respectively.
While $i\mu^{(0)}_{ab}$ are determined self-consistently (see below), $i\lambda^{(0)}$ is the parameter we can tune to satisfy the average density requirement.
The way we achieve this is to tune the chemical potential in the [14] sector to the bottom of the band and condense the bosons in this sector to give precisely one particle per site,
$\langle b_1^\dagger b_1 \rangle_0 + \langle b_4^\dagger b_4 \rangle_0 = 1$.
On the other hand, the [23] sector has a finite gap stabilizied by $h > 0$, and is empty (vacuum of $b_2$, $b_3$ bosons) in the ground state. 
We now specify saddle point solution that indeed produces the above:
\begin{align}
 & -2 \big[ Q_{14}^{(0)} + Q_{\text{tot}}^{(0)} \big] + i \lambda^{(0)} - 4 i \mu_{14}^{(0)} - 2 h = 0 ~, \label{eq:bottom14} \\
& -2 \big[ Q_{23}^{(0)} + Q_{\text{tot}}^{(0)} \big] + i \lambda^{(0)} - 4 i \mu_{23}^{(0)} + 2 h> 0 ~. \label{eq:bottom23}
\end{align}
which gives us:
\begin{equation}
    \begin{split}
 &\mu_{14}^{(0)} = i 2 J (1 - \Delta^2), \quad Q_{14}^{(0)} = 8 J (1 - \Delta), \\
&\mu_{23}^{(0)} = 0 ~,\quad Q_{23}^{(0)} = 0~, \\
& Q_{\text{tot}}^{(0)} = 8 J \Delta ~. 
\label{eq:bottom_total} 
    \end{split}
\end{equation}
With self-consistency check
\begin{equation}
\begin{split}
    -2 \big[ Q_{23}^{(0)} &+ Q_{\text{tot}}^{(0)} \big] + i \lambda^{(0)} - 4 i \mu_{23}^{(0)} + 2 h = \\ &= 4 h + 8 J (1 - \Delta)^2 >0
\end{split}
\label{eq:self-consistent}
\end{equation}
The line \ref{eq:bottom14} tunes $\lambda^{(0)}$ to put the chemical potential precisely at bottom of the band in the [14] sector, enabling the desired BEC in this sector producing the full boson density per site there and leaving the [23] sector empty.
The line \ref{eq:bottom23} follows from the described BEC state, where for any $j,k$, $\langle b_{j,m}^\dagger b_{k,m} \rangle_0 = \langle b_{j,m}^\dagger b_{j,m} \rangle_0$ and $\langle b_1^\dagger b_1 \rangle_0 + \langle b_4^\dagger b_4 \rangle_0 = 1$.
The last line \ref{eq:self-consistent} calculates the lowest excitation energy in the [23] sector and verifies that it is indeed positive for positive $h$.
This then concludes the mean field Hamiltonian description of the saddle point.
Note that there is still freedom of how to precisely put one boson per site in the [14] sector.
This is familiar in the Schwinger boson mean field theory for the spin-1/2 ferromagnet~\cite{auerbach} and here corresponds to the degenerate ferromagnetic manifold in the composite spins $\kett{\up_t,\up_b}, \kett{\dn_t,\dn_b}$.

As another way of deriving Eq.~(\ref{eq:bottom14}), we can formally go back to the action Eq.~(\ref{eq:SCP3final}) before integrating out the $u_m$ fields and view this equation as a minimization condition with respect to fields $u_1$ or $u_4$, where at least one of them is nonzero (and all $u_m$ are assumed uniform in time and space).
In such a formal treatment, minimizing with respect to $u_2$ or $u_3$ would give Eq.~(\ref{eq:bottom23}) multiplied by $u_2$ or $u_3$, and this minimization would be only satisfied by setting $u_2 = u_3 = 0$.
We thus obtain as a saddle point any configuration of $\{u_m\}$ such that
\begin{equation}
\vec{u}^T = 
\begin{pmatrix}
u_1, 0, 0, u_4
\end{pmatrix}, \qquad
|u_1|^2 + |u_4|^2 = 1 ~.
\label{mean-field solution}
\end{equation}
This formal saddle point including also fields $u_m$ (together with the other fields), agrees with the preceding treatment where they were assumed integrated out---this is because of the standard relation between Gaussian integrals and their formal saddle points.

Let us study how this saddle point configuration transforms under the formal U(1)$_t\times$U(1)$_b$ symmetry of the super-Hamiltonian in the double space.
The super-Hamiltonian system is invariant under a global $\exp(i \alpha_t \sum_j \hat{Z}_{j,t} - i \alpha_b \sum_j \hat{Z}_{j,b})$ transformation.
Under this transformation, the fields $u_m$ in the action transform as
\begin{equation}
\begin{pmatrix}
u_1 \\ u_2 \\ u_3\\ u_4
\end{pmatrix}
\rightarrow
\begin{pmatrix}
u_1 e^{i (\alpha_t - \alpha_b)} \\
u_2 e^{i (\alpha_t + \alpha_b)} \\
u_3 e^{-i (\alpha_t + \alpha_b)} \\
u_4 e^{-i (\alpha_t - \alpha_b)}
\end{pmatrix} .
\end{equation}
It is clear, that the state Eq.~(\ref{mean-field solution}) is not invariant under such transformation, unless $\alpha_t = \alpha_b$.
That means that the system shows a \textbf{Strong-to-Weak Symmetry Breaking}.
In particular, it is interesting to note that the infinite temperature state 
$\frac{1}{\sqrt{2}} \begin{pmatrix}
1, 0, 0, 1
\end{pmatrix}$,
which should always minimize the action of a system, always has strong-to-weak symmetry breaking.

\subsection{Operator correlators near infinite temperature and beyond}
We can use saddle-point expansion to calculate two-point dynamical correlators (always understood averaged over Brownian circuits) near an infinitely thermal state as ``quenches'' in the doubled space,
\begin{equation}
\overline{\frac{\text{Tr}[A^\dagger(t) B(0) \mathbb{1}]}{\text{Tr}[\mathbb{1}]}} = 
\frac{\braa{A} e^{-\mathcal{P} t} \kett{B}}{\braa{\mathbb{1}} \mathbb{1}\rangle\!\rangle} ~.
\end{equation}
Since the effective action is quadratic with complex variables, it is convenient to replace it with the mean field Hamiltonian as described above.
Near the infinite temperature we can use saddle point value for the mean-field parameters, Eq. \ref{eq:bottom_total}, and our effective Hamiltonian takes a form in the momentum space
\begin{widetext}
\begin{equation}
H_{\text{MF}} = \sum_k \bigg\{
16 J (1 - \cos k) \big(b_{k,1}^\dagger b_{k,1} + b_{k,4}^\dagger b_{k,4} \big) 
+ \big[4 h + 8 J (1 - \Delta)^2 + 16 J \Delta (1 - \cos k) \big] \big(b_{k,2}^\dagger b_{k,2} + b_{k,3}^\dagger b_{k,3} \big) \bigg\} ~.
\label{eq:mean-field Hamiltonian}
\end{equation}
\end{widetext}
[Here and below, we abuse notation somewhat using the same letter $b$ for both the real-space operators (indexed by lattice site $j$) and their Fourier modes (indexed by wavevector $k$).]
We see gapless excitations with dispersion
$\epsilon^{[14]}_k = 16 J (1 - \cos k) \approx 8 J k^2$
in the [14] sector and gapped excitations
$\epsilon^{[23]}_k = 4 h + 8 J (1 - \Delta)^2 + 16 J \Delta (1 - \cos k)$ in the [23] sector. 
[The gap to the latter excitations closes when $h = 0$ and $\Delta = 1$ corresponding to the physical SU(2) symmetry at such parameters; thus, and as we discuss more below, our approach appears to work all the way to this limit as well.]

We are interested in the excitations on top of the infinite temperature state $\kett{\mathbb{1}}$.
We know that this state is a ground state and $\braa{\mathbb{1}} e^{-\mathcal{P} t} \kett{\mathbb{1}} = \braa{\mathbb{1}} \mathbb{1}\rangle\!\rangle$ for all times $t$.
We can represent an on-site identity as $\kett{\mathbb{1}_j} = \kett{\up_{j,t} \up_{j,b}} + \kett{\dn_{j,t} \dn_{j,b}} = (b_{j,1}^\dagger + b_{j,4}^\dagger) \kett{0_j}$, where $\kett{0_j}$ is the vacuum of bosons on the rung $j$ of the bilayer.
Similarly, an on-site $Z$ operator becomes $\kett{Z_j} = \kett{\up_{j,t} \up_{j,b}} - \kett{\dn_{j,t} \dn_{j,b}} = (b_{j,1}^\dagger - b_{j,4}^\dagger) \kett{0_j}$.

For convenience, let us do a rotation 
$\tilde{b}_{j,1}^\dagger := \frac{1}{\sqrt{2}} (b_{j,1}^\dagger + b_{j,4}^\dagger)$,
$\tilde{b}_{j,4}^\dagger := \frac{1}{\sqrt{2}} (b_{j,1}^\dagger - b_{j,4}^\dagger)$.
One can check that both the Hamiltonian and the constraints are invariant under such a rotation (in fact, under any SU(2) rotation in the [14] sector).
Now, we can express the global identity as
$\kett{\mathbb{1}} \sim \prod_j \tilde{b}_{j,1}^\dagger \kett{0}$.
To simplify the calculations, we can use the following trick:
Since the original action restricts the Fock space to the sector $\sum_m \bar{u}_{j,m} u_{j,m} = 1$, we can claim that $\kett{\mathbb{1}} \sim (\sum_j \tilde{b}_{j,1}^\dagger)^L \kett{0}$, where $L$ is the total number of sites, and the restriction of the action will take care of the terms that do not satisfy the constraints.
We can see that
\begin{equation}
\sum_j \tilde{b}_{j,1}^\dagger \sim \tilde{b}_{k=0;1}^\dagger ~\implies~
\kett{\mathbb{1}} \sim (\tilde{b}_{k=0;1}^\dagger)^L \kett{0} ~,
\end{equation}
where $\tilde{b}_{k=0;1}$ refers to the zero momentum Fourier mode.
Hence, we can view $\kett{1}$ as a Bose-Einstein Condensate (BEC) of $L$ of $\tilde{b}_1$ bosons into their $k = 0$ state.
We have
\begin{equation}
\begin{aligned}
& \frac{\braa{\mathbb{1}} e^{-\mathcal{P} t} \kett{\mathbb{1}}}{\braa{\mathbb{1}} \mathbb{1}\rangle\!\rangle}
= \frac{\braa{0} \tilde{b}_{k=0;1}^L \, e^{-H_{\text{MF}} t} \, (\tilde{b}_{k=0;1}^\dagger)^L \kett{0}}{\braa{0} \tilde{b}_{k=0;1}^L (\tilde{b}_{k=0;1}^\dagger)^L \kett{0}} = \\
& = e^{-L \epsilon^{[14]}_{k=0} t} = 1 ~.
\end{aligned}
\end{equation}
The result is exactly what we would expect.

Now, let us calculate the physical autocorrelator averaged over the Brownian circuits and the infinite-temperature ensemble of the physical initial states, $\overline{\langle Z(t) Z(0)\rangle}_{T=\infty}$.
First, it is easy to see that
$\kett{Z_j} = \tilde{b}_{j,4}^\dagger \tilde{b}_{j,1} \kett{\mathbb{1}_j}$.
Then the autocorrelator is given by
\begin{widetext}
\begin{equation}
\frac{\braa{Z_{j'}} e^{-\mathcal{P} t} \kett{Z_j}}{\braa{\mathbb{1}} \kett{\mathbb{1}}}
= \frac{\braa{0} \tilde{b}_{k=0;1}^L \tilde{b}_{j',1}^\dagger \tilde{b}_{j',4} \, e^{-H_{\text{MF}} t} \, \tilde{b}_{j,4}^\dagger \tilde{b}_{j,1}(\tilde{b}_{k=0;1}^\dagger)^L \kett{0}}{\braa{0} \tilde{b}_{k=0;1}^L (\tilde{b}_{k=0;1}^\dagger)^L \kett{0}}
= \int_{-\pi}^\pi \frac{dk}{2\pi}\, e^{i k (j-j') - 16 J (1 - \cos k) t} \stackrel{Jt \gg 1}{\approx} \frac{e^{-\frac{(j-j')^2}{32 J t}}}{\sqrt{32 \pi J t}} ~.
\end{equation}
\end{widetext}
Here we have used that the $\tilde{b}_1$ and $\tilde{b}_2$ bosons are decoupled in the meanfield and that the expectation value of $\tilde{b}_{j',1}^\dagger e^{-H_{\text{MF}} t} \, \tilde{b}_{j,1}$ in the BEC state of $\tilde{b}_1$ bosons is equal to the density of bosons and is independent of $j$, $j'$, and $t$.
The final answer is independent of $\Delta$ and agrees with the result obtained by a spin-wave construction in Ref.~\cite{Moudgalya2023Symm2GS}.

We can use our saddle point expansion to calculate correlators slightly beyond the lowest-energy sector. 
For example, we can see that the autocorrelation $\overline{\langle X(t) X(0) \rangle}_{T=\infty}$ is described through a gapped diffusion.
Indeed, first we can write 
$\kett{X_j} = \kett{\up_{j,t} \dn_{j,t}} + \kett{\dn_{j,t} \up_{j,t}} = (b_{j,2}^\dagger + b_{j,3}^\dagger) \kett{0_j} = \tilde{b}_{j,2}^\dagger \tilde{b}_{j,1} \kett{\mathbb{1}_j}$,
where it was convenient to use rotated bosons 
$\tilde{b}_{j,2}^\dagger := \frac{1}{\sqrt{2}} (b^\dagger_{j,2} + b^\dagger_{j,3})$, 
$\tilde{b}_{j,3}^\dagger := \frac{1}{\sqrt{2}} (b_{j,2}^\dagger - b_{j,3}^\dagger)$ that have the same dispersion as $b_{j,2}, b_{j,3}$, and the rotated boson $\tilde{b}_{j,1}$ was defined earlier.
Then, the autocorrelator is given by
\begin{equation}
\frac{\braa{X_{j'}} e^{-\mathcal{P} t} \kett{X_j}}{\braa{\mathbb{1}} \kett{\mathbb{1}}} \stackrel{Jt \gg 1}{\propto} e^{-[4 h + 8 J (1 - \Delta)^2] t} \frac{e^{-\frac{(j-j')^2}{32 J \Delta t}}}{\sqrt{32 \pi J \Delta t}} ~.
\end{equation}
From this result and directly from Eq.~(\ref{eq:mean-field Hamiltonian}) we can see that the anisotropy term $\Delta$ in the XXZ generator enables (gapped) diffusion of the transverse magnetization.
The diffusion increases as $\Delta$ increases, and at $\Delta = 1$ and in the absence of the field $h$, it matches the diffusion of the longitudional magnetization, as is indeed expected since this limit has SU(2) physical spin symmetry.

Let us consider further applications of the effective Hamiltonian in the double space.
Since there is no energy conservation in the physical system under the Brownian circuit dynamics, we cannot study properties at finite physical temperature.
On the other hand, the physical spin is conserved in the physical system, and we can introduce a different initial state ensemble defined by the average magnetization, achieved by introducing an on-cite ``chemical potential:''
\begin{align}
& \rho_\mu = \bigotimes_j \frac{e^{\mu Z_j}}{2 \cosh \mu} ~\to \\
& \to \bigotimes_j \left(\frac{e^{\mu}}{2 \cosh \mu} \kett{\up_{j,t}, \up_{j,b}} + \frac{e^{-\mu}}{2 \cosh \mu} \kett{\dn_{j,t}, \dn_{j,b}} \right) ~, \nonumber \\
& \overline{\frac{\text{Tr}[A^\dagger(t) B(0) \rho]}{\text{Tr}[\rho]}} = 
\frac{\braa{A} e^{-\mathcal{P} t} \kett{B \rho}}{\braa{\mathbb{1}} \rho\rangle\!\rangle} ~.
\end{align}
The state $\kett{\rho}$ corresponds to ``rotating'' a ferromagnetic ground-state to an angle.
When calculating correlators $\braa{Z_{j'}} e^{-\mathcal{P} t} \kett{Z_j \rho_\mu}$, we note that the final state $\braa{Z_{j'}}$ is still a one-magnon excitation on top of the $\braa{\mathbb{1}}$, and the super-Hamiltonian $\mathcal{P}$ preserves the number of magnons on top of any of the ground states.
Given that the above density matrix $\rho$ is already normalized, ${\braa{\mathbb{1}} \rho\rangle\!\rangle} = 1$.
This allows us to focus only on one-magnon locations of the state $e^{-\mathcal{P} t} \kett{Z_j \rho_\mu}$.
A straightforward calculation then gives us:
\begin{equation}
\braa{Z_{j'}} e^{-\mathcal{P}t} \kett{Z_j \rho_\mu} = \tanh^2 \mu + \frac{1}{\cosh^2 \mu} \; \frac{e^{-\frac{(j-j')^2}{32 J t}}}{\sqrt{32 \pi J t}} ~.
\end{equation}

\subsection{Understanding of the hydrodynamic mode dispersion from the direct physical operator dynamics}
\label{subsec:spin12_direct_operator_dynamics}
As a strong test of the above field theory approach, we can re-derive the discussed $Z$-$Z$ and $X$-$X$ autocorrelations by working out the dynamics of the $Z$ and $X$ operators under the super-Hamiltonian $\mathcal{P}$, using directly definition of Liouvillian super-operators in Eq.~(\ref{eq:Lg_def}).

We start with the dynamics of the $\hat{Z}$ operators.
A direct calculation gives for the action of $\mathcal{L}_{XXZ_{jk}}^2$ on $\hat{Z}_j$
\begin{equation}
\mathcal{L}_{XXZ_{jk}}^2(\hat{Z}_j) = 8 (\hat{Z}_j - \hat{Z}_k) ~, 
\end{equation}
and similar action on $\hat{Z}_k$, while action on any other $Z_{\ell \neq j,k}$ is zero.
We then have
\begin{equation}
\mathcal{P}(\hat{Z}_j) = \sum_{k \in j} 8 J_{jk} (\hat{Z}_j - \hat{Z}_k) ~,
\label{eq:PZj}
\end{equation}
where $k \in j$ sums over all sites $k$ connected to $j$ via some $J_{jk}$ (with convention $J_{kj} = J_{jk}$).

Taking for simplicity the 1d chain with nearest-neighbor couplings considered earlier, we have
\begin{equation}
\mathcal{P}(\hat{Z}_j) = 8 J\, (2 \hat{Z}_j - \hat{Z}_{j-1} - \hat{Z}_{j+1}) ~.
\label{eq:PZj1d}
\end{equation}
This is easily diagonalized by going to momentum space, with eigenmode dispersion $\epsilon^Z_q = 16 J (1 - \cos q)$.
Returning to real space, we obtain the time evolution of the (Brownian-circuit-averaged) operator
\begin{equation}
e^{-\mathcal{P} t}(\hat{Z}_j) = \sum_{j'} \left( \int_{-\pi}^\pi \frac{dq}{2\pi} e^{i q (j-j')} e^{-\epsilon_q^Z t} \right) \hat{Z}_{j'} ~,
\end{equation}
where we recognize precisely the 1d diffusion Green's function encountered earlier.
We can expect this already from Eq.~(\ref{eq:PZj1d}) that has the form of the 1d lattice diffusion equation for the density of $Z$ [while Eq.~(\ref{eq:PZj1d}) is generalization to any lattice in any dimension, including with random couplings~\footnote{
For random couplings $J_{jk}$ in Eq.~(\ref{eq:PZj}), we still expect regular diffusion at long times because the $q = 0$ state is manifestly an exact eigenstate (by the very structure of the problem), and hence $q \to 0$ waves, while not exact, become asymptotically accurate.
We then expect such randomness (which can arise from time-independent randomness in the Brownian circuits) to be unimportant in the long-wavelength limit.
This is also supported by detailed studies of phenomenological diffusion equations like Eq.~(\ref{eq:PZj}) in Ref.~\cite{Subdiffusion_in_disordered_Heisenberg}}].
We see that for the specific $XXZ$ generators, the resulting $Z$ diffusion under such Brownian noise is independent of the anisotropy parameter $\Delta$.
Furthermore, since the above is purely evolution of the operator independent of any initial state, we expect the same long time tails (as far as the diffusion constant is concerned) in the $Z$-$Z$ autocorrelations for any generic initial ensemble, as we have seen earlier when considering also ensembles with fixed average magnetization.

Turning to the dynamics of the $\hat{X}$ operators, we obtain
\begin{equation}
\begin{aligned}
\mathcal{P}(\hat{X}_j) &= 4 h_j \hat{X}_j + \\
&+ \sum_{k \in j} J_{jk} \big[4 (1 - \Delta)^2 \hat{X}_j + 8 \Delta (\hat{X}_j - \hat{X}_k) \big] ~.
\end{aligned}
\end{equation}
We immediately recognize this as a gapped diffusion for the $X$ operators.
Specializing to the 1d chain, we obtain dispersion $\epsilon^X_q = 4 h + 8 J (1 - \Delta)^2 + 16 J \Delta (1 - \cos q)$, in agreement with our earlier field theory derivation.
As also discussed earlier, the gap vanishes when $h = 0$ and $\Delta = 1$, which corresponds to the SU(2) physical symmetry in this case.

We thus see that the field theory approach is able to capture the exact hydrodynamic modes in the XXZ case, including all the way to $\Delta = 1$.
Note that the systematic treatment of the $n_{j;ab} n_{k;ab}$ terms was crucial for achieving this level of accuracy.
The appeal of the field theory approach is that it should be able to go beyond such cases with exact hydrodynamic modes; we hope to pursue this in future work.

\section{Outlook}
\label{sec:outlook}
We conclude with some outlook on possible future directions.
Systematic field theory derivation techniques developed in this work can be useful more broadly, both in the context of random unitary circuit dynamics and dynamics in open quantum systems.
Continuing with the main theme from our study of fermionic systems, it would be interesting to study fate under generic perturbations of exact hydrodynamic modes in other systems.

As discussed in App.~\ref{app:exacthydro4freeferm}, the hydrodynamic modes can be also viewed as ``asymptotic scars''~\cite{Gotta2023asymptotic} for QMBS where the exact symmetries are exact QMBS~\cite{Moudgalya2023Symm2GS}.
Hence extensions of the present study can possibly teach us about effects of generic QMBS-preserving perturbations on the asymptotic scars. A somewhat similar idea was explored recently in Ref.~\cite{Kunimi_Correspondence}, where approximate rainbow quantum many-body scar (RQMBS) states were constructed using the Goldstone modes of SW-SSB.

As another application, our field theory can be applied to studying the Renyi entropy, OTOC dynamics, or non-hydrodynamic correlators in fermionic Brownian circuits with interactions.
For example, it is known that in fermion systems without symmetries the character of the growth of the Renyi entropy changes when one adds fermion interactions~\cite{Swann2025spacetime, Swann2026continuumm}, while in systems with symmetries one expects more subtle changes, related to the change in the manifold of ground states of appropriate two-copy double space super-Hamiltonians~\cite{Lastres2026geometry}, and it would be interesting to track this as we increase interactions from zero.
In addition, our work has shown that coherent interactions can lead to qualitatively different effects for transport properties, when compared to the same purely Brownian interactions. Comparing the effect of coherent interactions with the effect of Brownian ones on entanglement dynamics is another interesting line of work.

In the present paper, we primarily studied strong noise limit, while it would be interesting to study the effects of a weak noise in an otherwise closed quantum chaotic system. There is a growing body of works ~\cite{Takashi_Liuv_gap, Rakovszky_Dissipation, mcculloch2026longlivedlocalquantumcoherences} dedicated to studying how the response to small external noise can help us extract information about the system. So-called "zero-noise extrapolation" proved to be quite successful to study various properties of closed dynamics: from transport coefficients to the (absence) of RP-resonances. Our work provides a natural pathway for such studies as, on one hand, the EFT for strong to-weak symmetry breaking is expected to describe the unitary dynamics of chaotic quantum systems pretty well, while in our work the presence of the noise was necessary to create the ``Cooper pairs.''. A possible intuition (that is partially drawn from the Ref. \cite{Zhou_Membrane}) that in chaotic systems the ``trajectories'' are sufficiently close, so that even infinitesimal noise is enough to create a pairing between two copies of the Hilbert space. 

\begin{acknowledgements}
We thank Benoît Ferté, Marco Lastres, Alessio Lerose, Andreas Ludwig, Nandagopal Manoj, Rohan Mittal, Sanjay Moudgalya, Pablo Sala, and Zack Weinstein for useful discussions.
D.A.\ is particularly grateful to Alessio Lerose for various discussions on dynamics of open quantum systems and for the research freedom and flexibility, to Nandu Manoj for the various discussions on field-theories, symmetry breaking and type-B Goldstone modes, to Rohan Mittal for the discussion on Strong-to-Weak Symmetry Breaking and to Benoît Ferté for teaching them how to use Inkscape software.
O.I.M.\ is particularly grateful to Sanjay Moudgalya for all the collaborations on commutant algebra and super-Hamiltonian approaches.
D.A.\ acknowledges support by FWO Ph.D. Fellowship 11B5V27N and past support by (IF) C1-project C14/21/086; KUL (IF) STG/24/021 and FWO EOS Research Project G0H1122N (EOS ID: 40007526). They also acknowledge previous support by the Caltech Institute Fellowship.
O.I.M.\ acknowledges past support by the National Science Foundation through grant DMR-2001186.
\end{acknowledgements}

\bibliography{bib4hydroEFT}
\newpage

\onecolumngrid

\appendix
\section{Some details about the double-space for fermion Brownian circuits with U(1) symmetry} \label{app:fermionic_double_space}

We consider fermion Brownian circuit with on-site potential terms $\sqrt{\frac{\gamma_r}{2}} n_r$ treated as noise and inter-site hopping and interaction terms treated as coherent terms.
Then the super-operator describing evolution of Brownian-averaged physical operators takes the form
[using definition of a Liouvillian map, Eq.~(\ref{eq:Lg_def}), and hermiticity of $\mathcal{L}_g$ for Hermitian $g$]:
\begin{equation}
\mathcal{P} = -i \mathcal{L}_{H_\text{coh}} + \sum_r \mathcal{L}_{\sqrt{\frac{\gamma_r}{2}} n_r}^2 ~,
\end{equation}
with
\begin{align}
& H_\text{coh} = H_\text{kin} + H_\text{int} ~, \\
& H_\text{kin} = \sum_{rr'} h_{rr'} c_r^\dagger c_{r'} 
= \sum_k \xi_k c_k^\dagger c_k ~, \qquad 
h_{rr'} = \frac{1}{\Vol} \sum_k \xi_k e^{i \vec{k} \cdot (\vec{r} - \vec{r}^{\,\prime})} ~,
\label{eq:Hkin} \\
& H_\text{int} = \frac{1}{2} \sum_{rr'} u_{rr'} n_r n_{r'} 
= \frac{1}{2} \frac{1}{\Vol} \sum_{q, k, k'} u_q c_{k+q}^\dagger c_k c_{k'-q}^\dagger c_{k'} ~, \qquad
u_{rr'} = \frac{1}{\Vol} \sum_q u_q e^{i \vec{q} \cdot (\vec{r} - \vec{r}^{\,\prime})} ~. \label{eq:Hint}
\end{align}
Hermiticity requires $h_{r'r} = h_{rr'}^*$ (hence $\xi_k \in \mathbb{R}$), and we also use convention $u_{r'r} = u_{rr'} \in \mathbb{R}$ (hence $u_q = u_{-q} \in \mathbb{R}$).
Furthermore, for spinless fermions we have $u_{rr} n_r^2 = u_{rr} n_r$, and we can absorb this into the on-site potential term $h_{rr} n_r$; henceforth, we will set $u_{rr} = 0$.
For later convenience, we have also indicated the forms of the hopping and interaction terms in the momentum space assuming for simplicity a translationally invariance system on a Bravais lattice.
However, most of the initial developments in this section are valid for general $h_{rr'}$ and $u_{rr'}$ [in fact, for a general U(1)-symmetric fermion system].

We can perform the operator-to-state mapping as follows.
First, in the physical fermion Hilbert space, we use the occupation number basis, defined with respect to a fixed ordering of sites,
\begin{equation}
\ket{m_1, m_2, \dots, m_\Vol} = (c_1^\dagger)^{m_1} (c_2^\dagger)^{m_2} \dots (c_\Vol^\dagger)^{m_\Vol} \ket{\text{vac}_c} ~,
\end{equation}
where $m_r \in \{0,1\}$ and $\ket{\text{vac}_c}$ is the vacuum state of the physical fermions.
We use this as our computational basis and express all operators as matrices in this basis.
We then perform the usual Choi-Jamiolkowski mapping, followed by a one-to-one mapping to states of ``auxiliary fermions'' defined on the bilayer system, with labels ``$t$'' and ``$b$'' for the two layers as everywhere in this paper:
\begin{align}
& \hat{O} = \sum_{\{m_r\}, \{\tm_r\}} O_{\{m_r\}, \{\tm_r\}} \ket{\{m_r\}} \! \bra{\{\tm_r\}} \quad \longleftrightarrow
\sum_{\{m_r\}, \{\tm_r\}} O_{\{m_r\}, \{\tm_r\}} \ket{\{m_r\}}_t \otimes \ket{\{\tm_r\}}_b \quad \longleftrightarrow \\
& \longleftrightarrow 
\sum_{\{m_r\}, \{\tm_r\}} O_{\{m_r\}, \{\tm_r\}}
(c_{1,t}^\dagger)^{m_1} (c_{2,t}^\dagger)^{m_2} \dots (c_{\Vol,t}^\dagger)^{m_\Vol} ~
(c_{1,b}^\dagger)^{\tm_1} (c_{2,b}^\dagger)^{\tm_2} \dots (c_{\Vol,b}^\dagger)^{\tm_\Vol} 
\ket{\text{vac}_{c_t, c_b}} ~,
\label{eq:O2state_ferms}
\end{align}
where $\ket{\text{vac}_{c_t, c_b}}$ is the vacuum of the bilayer fermions.
Note that by our declaration the $\{c_{r,t}\}$ and $\{c_{r,b}\}$ sets are internal (i.e., within each layer) and mutual (i.e., also across the layers) fermions, e.g., satisfy the anticommutation $\{c_{r_1,\alpha},\, c_{r_2,\beta}\} = 0$, for any $r_1, r_2$ and any $\alpha,\beta \in \{t,b\}$, etc.
Furthermore, note our choice of fermionic ordering in the second line when identifying the fermion bilayer Fock states with the formal double-space states in the first line.
This choice will make actions of super-operators particularly simple in the fermion bilayer representation, which from now on we will simply call the fermion double-space.

Indeed, it is easy to check that, thanks to the chosen fermion ordering and the usual double-space form of Liouvillian super-operators, $\mathcal{L}_g = g_t \otimes 1_b - 1_t \otimes g^T_b$, the super-operator $\mathcal{P}$ takes the form
\begin{equation}
{\mathcal P} = -i \left(
\sum_{rr'} h_{rr'} c_{r,t}^\dagger c_{r',t} - \sum_{rr'} (h^T)_{rr'} c_{r,b}^\dagger c_{r',b} 
+ \frac{1}{2} \sum_{rr'} u_{rr'} n_{r,t} n_{r',t} - \frac{1}{2} \sum_{rr'} u_{rr'} n_{r,b} n_{r',b} \right)
+ \sum_r \frac{\gamma_r}{2} (n_{r,t} - n_{r,b})^2 ~.
\label{eq:superH4ferm}
\end{equation}
This is the super-Hamiltonian in the fermion double-space that we use in the main text and throughout.
For reference, we also list expressions using Fourier-transformed fermions for a translationally invariant system on a Bravais lattice with $H_{\text{kin}}$, $H_{\text{int}}$ as in Eqs.~(\ref{eq:Hkin})-(\ref{eq:Hint}), and $\gamma_r = \gamma$, $\forall r$:
\begin{align}
& \mathcal{P}_{\text{kin}} = -i \sum_k \big(\xi_k c_{k,t}^\dagger c_{k,t} - \xi_{-k} c_{k,b}^\dagger c_{k,b} \big) ~,
\label{eq:Pkin_kspace} \\
& \mathcal{P}_{\text{int}} = -i \frac{1}{\Vol} \sum_{q,k,k'} u_q (c_{k+q,t}^\dagger c_{k,t} c_{k'-q,t}^\dagger c_{k',t} - c_{k+q,b}^\dagger c_{k,b} c_{k'-q,b}^\dagger c_{k',b}) ~,
\label{eq:Pint_kspace} \\
& \mathcal{P}_{\text{dis}} = \frac{\gamma}{2} \sum_k (c_{k,t}^\dagger c_{k,t} + c_{k,b}^\dagger c_{k,b}) - \gamma \frac{1}{\Vol} \sum_{k,k',k''} c_{k,t}^\dagger c_{k',b}^\dagger c_{k'',b} c_{-k-k'-k'',t} ~.
\label{eq:Pdis_kspace}
\end{align}

Returning to the general discussion of the fermion double-space, on the other hand, expressions for simple operators in the commutant of the physical fermion bond algebra---like the identity $\mathbb{1}$ or the fermion number $N_{\text{tot}}$---require some care in our fermion double-space.
(Recall that the commutant consists of all physical operators that are annihilated by the super-operator $\mathcal{P}$, assuming that the generators included in $\mathcal{P}$ are general enough.)
First, consider a projector to the sector with fixed number $M$ of the physical fermions, i.e., all states that satisfy $N_{\text{tot}} := \sum_r c_r^\dagger c_r = M$:
\begin{align}
& \delta_{N_\text{tot} = M} ~~~ \longleftrightarrow \sum_{\{m_r\}, \sum_r m_r = M} \ket{\{m_r\}} \! \bra{\{m_r\}} 
~~~ \longleftrightarrow
\sum_{r_1 < r_2 < \dots < r_M} 
c_{r_1,t}^\dagger c_{r_2,t}^\dagger \dots c_{r_M,t}^\dagger ~
c_{r_1,b}^\dagger c_{r_2,b}^\dagger \dots c_{r_M,b}^\dagger \ket{\text{vac}_{c_t, c_b}} = 
\label{eq:ProjM2state_ferms}
\\  
& = (-1)^{M(M-1)/2} \sum_{r_1 < r_2 < \dots < r_M} 
\eta_{r_1}^\dagger \eta_{r_2}^\dagger \dots \eta_{r_\Vol}^\dagger \ket{\text{vac}_{c_t, c_b}} = (-1)^{M(M-1)/2} \frac{1}{M!} (\eta^\dagger)^M \ket{\text{vac}_{c_t,c_b}} ~,
\end{align}
where
\begin{equation}
\eta_r^\dagger := c_{r,t}^\dagger c_{r,b}^\dagger ~, \qquad
\eta^\dagger := \sum_r \eta_r^\dagger
\end{equation}
are the on-site Cooper pair and the gloabl ``eta-pairing'' creation operators respectively.
One recognizes the above fermion double-space state (up to sign and normalization) as an $\eta$-pairing-like~\cite{Yang1989eta} state with $M$ pairs in the fermion bilayer system.

It is also relatively easy to see directly that such states are eigenstates of the above $\mathcal{P}$ in the fermion double-space:
$n_{rt} n_{r't} - n_{rb} n_{r'b}$ and $n_{rt} - n_{rb}$ trivially annihilate each $\ket{\Psi_M} \sim (\eta^\dagger)^M \ket{\text{vac}}_{c_t,c_b}$, and the only less trivial calculation is that $(c_{rt}^\dagger c_{r't} - c_{r'b}^\dagger c_{rb}) \ket{\Psi_M} = 0$.
This is in fact similar to studies constructing models with eta-pairing states as quantum many-body scars (QMBS)~\cite{Mark2020eta, Moudgalya2020eta, ODea2020from, Pakrouski2020many, Pakrouski2021group}; and, in a sharp sense, our super-Hamiltonians are instances of such QMBS models because they must have the original physical conserved quantities as the null vectors (see App.~C in Ref.~\cite{Moudgalya2023Symm2GS} for more discussion of such a QMBS feature of the super-Hamiltonians describing Brownian circuit dynamics).

The identity operator in the physical Hilbert space is represented as
\begin{align}
\mathbb{1} = \sum_{M=0}^\Vol \delta_{N_\text{tot} = M} \quad \longleftrightarrow \quad & \sum_{M=0}^\Vol (-1)^{M(M-1)/2} \frac{1}{M!} (\eta^\dagger)^M \ket{\text{vac}_{c_t,c_b}} 
= (-1)^{N_{\text{tot},t} (N_{\text{tot},t} - 1)/2} \exp(\eta^\dagger) \ket{\text{vac}_{c_t,c_b}} \\
& = (-1)^{N_{\text{tot},t} (N_{\text{tot},t} - 1)/2} \prod_r (1 + \eta_r^\dagger) \ket{\text{vac}_{c_t,c_b}} =: |\mathbb{1} \rangle\!\rangle ~.
\label{eq:One2state_ferms}
\end{align}
We see that the physical identity operator maps to the state $|\mathbb{1} \rangle\!\rangle$ where the bilayer fermions are in a paired state, which is essentially a very specific BCS-like wavefunction, except for the additional particular relative signs for parts with different numbers of Cooper pairs [which we encoded via the action of $(-1)^{N_{\text{tot},t} (N_{\text{tot},t} - 1)/2}$], and where the fermions are at average density $1/2$.
Similarly, representation of the physical fermion number operator can be extracted from the following expression,
\begin{align}
\exp(a N_{\text{tot}}) = \sum_{M=0}^\Vol e^{aM} \delta_{N_\text{tot} = M} \quad \longleftrightarrow \quad &
(-1)^{N_{\text{tot},t} (N_{\text{tot},t} - 1)/2} \exp(e^a \eta^\dagger) \ket{\text{vac}_{c_t,c_b}} \\
& = (-1)^{N_{\text{tot},t} (N_{\text{tot},t} - 1)/2} \prod_r (1 + e^a \eta_r^\dagger) \ket{\text{vac}_{c_t,c_b}} ~,
\end{align}
which realizes a BCS-like paired state at varying average density set by $a$.
From the preceding discussion of the eta-pairing states as QMBS, the null space of the super-Hamiltonian also contains all wavefunctions
\begin{equation}
\exp(e^a \eta^\dagger) \ket{\text{vac}_{c_t,c_b}} = \exp(e^a \sum_k c_{k,t}^\dagger c_{-k,t}^\dagger) \ket{\text{vac}_{c_t,c_b}} ~,
\label{eq:BCS4etapairing}
\end{equation}
which are specific pure BCS wavefunctions with momentum-independent pair-function, since the pairs have strictly on-site character.

For reference, we also show the operator-to-state mapping for single fermion and general bilinear fermion operators:
\begin{align}
& c_r^\dagger = c_r^\dagger \mathbb{1} ~~~ \longleftrightarrow ~~~ c_{r,t}^\dagger |\mathbb{1} \rangle\!\rangle ~, \\
& c_{r'} = c_{r'} \mathbb{1} ~~~ \longleftrightarrow ~~~ c_{r',t} |\mathbb{1} \rangle\!\rangle = c_{r',b}^\dagger (-1)^{N_{\text{tot},t} - 1} |\mathbb{1} \rangle\!\rangle ~, \\
& c_r^\dagger c_{r'} ~~~ \longleftrightarrow ~~~ c_{r,t}^\dagger c_{r',b}^\dagger (-1)^{N_{\text{tot},t} - 1} |\mathbb{1} \rangle\!\rangle ~.
\end{align}
Here, the last line is essentially an application of the first two lines.
The first line follows from the usual (i.e., operators as matrices) double-space relation, $\hat{A} \hat{B} \leftrightarrow |\hat{A} \hat{B} \rangle\!\rangle = \hat{A}_t \otimes 1_b |\hat{B} \rangle\!\rangle$, and the chosen fermion ordering for the bilayer fermions when defining the corresponding Fock basis states in Eq.~(\ref{eq:O2state_ferms}).
The last expression in the second line can be obtained by carefully examining the action of $c_{r',t}$ on $|\mathbb{1} \rangle\!\rangle$ from Eq.~(\ref{eq:One2state_ferms}).
However, an easier derivation is to go back to the representation of the projector $\delta_{N_{\text{tot}} = M}$ in Eq.~(\ref{eq:ProjM2state_ferms}) and note that
\begin{align}
& c_{r',t} \sum_{r_1 < r_2 < \dots < r_M} 
c_{r_1,t}^\dagger c_{r_2,t}^\dagger \dots c_{r_M,t}^\dagger ~
c_{r_1,b}^\dagger c_{r_2,b}^\dagger \dots c_{r_M,b}^\dagger \ket{\text{vac}_{c_t, c_b}} = \\
& = c_{r',b}^\dagger \, (-1)^{M-1} \sum_{\tilde{r}_1 < \tilde{r}_2 < \dots < \tilde{r}_{M-1}} 
c_{\tilde{r}_1,t}^\dagger c_{\tilde{r}_2,t}^\dagger \dots c_{\tilde{r}_{M-1},t}^\dagger ~
c_{\tilde{r}_1,b}^\dagger c_{\tilde{r}_2,b}^\dagger \dots c_{\tilde{r}_{M-1},b}^\dagger \ket{\text{vac}_{c_t, c_b}} ~.
\label{eq:CdagC2state_ferms}
\end{align}

We note that other definitions of the fermion double-space are available in the literature~\cite{Prosen2008third, McDonald2023third, Penc2026linear, Swann2025spacetime, Lastres2026geometry, Guo_Field, Dissipative_flow_equations}, while our specification connecting to familiar double-space treatments of interacting many-body systems is already sufficient for our purposes of giving precise meaning to the fermion super-Hamiltonian study.

\section{Instability of the ``naive piaring'' saddle point} \label{app:instability_of_the_saddle_point}
In this appendix, we show how the choice of the Hubbard-Stratonovich decoupling affects the ``ground state''  (i.e., ``saddle point''), and justify the choice we made in the main text.
We start with decoupling the quartic term $-\gamma \bar{\psi}_t \bar{\psi}_b \psi_b \psi_t$ only in the ``Cooper'' and ``density-density'' channels
\begin{equation}
\begin{split}
& -\gamma \bar{\psi}_t \bar{\psi}_b \psi_b \psi_t = -\gamma \left[(1 - \alpha) (\bar{\psi}_t \bar{\psi}_b) (\psi_b \psi_t) + \frac{\alpha}{2} (\bar{\psi}_t \psi_t + \bar{\psi}_b \psi_b)^2 \right] ~, \\
& e^{\gamma (1 - \alpha) (\bar{\psi}_t \bar{\psi}_b) (\psi_b \psi_t)} = \int \mathcal{D}[\bar{\Delta},\Delta] \, e^{-\frac{|\Delta|^2}{\gamma (1 - \alpha)} - \Delta \bar{\psi}_t \bar{\psi}_b - \bar{\Delta} \psi_b \psi_t} ~, \\
& e^{\gamma \frac{\alpha}{2} (\bar{\psi}_t \psi_t + \bar{\psi}_b \psi_b)^2} = \int \mathcal{D}[\rho] \, e^{-\frac{\rho^2}{2\gamma \alpha} - \rho (\bar{\psi}_t \psi_t + \bar{\psi}_b \psi_b)} ~,
\end{split}
\end{equation}
with $\Delta \in \mathbb{C}$ and $\rho \in \mathbb{R}$.
For simplicity, assume that 
$\alpha \geq 0$. This does not cover all possible decouplings, but is enough for our illustration.
As here we are only interested in the saddle point, we will ignore the non-uniform fluctuations of $\Delta$ and $\rho$.
The action would become:
\begin{equation}
S = \int dt \sum_j \left[ \frac{|\Delta|^2}{\gamma (1 - \alpha)} + \frac{\rho^2}{2 \gamma \alpha} \right] 
+ \sum_K 
\begin{pmatrix}
\bar{\psi}_{t,K} & \psi_{b,-K}
\end{pmatrix}
\begin{pmatrix}
-i(\omega - \varepsilon_k) + \frac{\gamma}{2} + \rho & \Delta \\
\bar{\Delta} & -i(\omega - \varepsilon_k) -\frac{\gamma}{2} - \rho
\end{pmatrix}
\begin{pmatrix}
\psi_{t,K} \\
\bar{\psi}_{b,-K} ~.
\end{pmatrix}
\label{Appendix_sort_of_action}
\end{equation}
Proceeding in the same way as in Sec.~\ref{sec:saddle_points}, we can write the saddle-point equations as
\begin{equation}
\begin{split}
& \frac{\Delta}{\gamma (1 - \alpha)} = -\frac{a}{L} \sum_K \langle \psi_{b,-K} \psi_{t,K} \rangle
= \frac{\Delta}{2\sqrt{|\Delta|^2 + (\frac{\gamma}{2} + \rho)^2}} ~, \\
& \frac{\bar{\Delta}}{\gamma (1 - \alpha)} = -\frac{a}{L} \sum_K \langle \bar{\psi}_{t,K} \bar{\psi}_{b,-K} \rangle
= \frac{\bar{\Delta}}{2\sqrt{|\Delta|^2 + (\frac{\gamma}{2} + \rho)^2}} ~, \\
& \frac{\rho}{\gamma \alpha} = -\frac{a}{L} \sum_K \left(\langle \bar{\psi}_{t,K} \psi_{t,K} \rangle - \langle \psi_{b,-K} \bar{\psi}_{b,-K} \rangle \right)
= \frac{\frac{\gamma}{2} + \rho}{\sqrt{|\Delta|^2 + (\frac{\gamma}{2} + \rho)^2}} - 1 ~.
\end{split}
\end{equation}

For a fixed $\alpha$, the solution to the saddle-point equations is unique (up to the phase of $\Delta$) and is given by
\begin{equation}
\rho = \frac{\gamma \alpha^2}{1 - 3\alpha} ~, \quad
|\Delta| = \frac{\gamma (1 - \alpha) \sqrt{\alpha (5\alpha - 2)}}{|1 - 3\alpha|} ~, \quad \implies
\langle \bar{\psi}_{t,j} \psi_{t,j} \rangle = \langle \bar{\psi}_{b,j} \psi_{b,j} \rangle = \frac{\alpha}{2 (3\alpha - 1)} ~.
\label{eq:appendix_saddle_point}
\end{equation}
Solution with proper $|\Delta| \geq 0$ exists for $\alpha > 2/5$; e.g., $\alpha = 1/2$ would give a half-filled state.

We can see that smoothly varying the decoupling proportion value $\alpha$ is going to lead to different saddle-point values.
It will also lead us to different effective ``stationary states'' in the Lindbladian language.
We can show this by ``quantizing'' the fermionic part of Eq.~(\ref{Appendix_sort_of_action}) with saddle-point values of $\rho, \bar{\Delta}, \Delta$ and interpreting it as a mean field Lindbladian/super-Hamiltonian:
\begin{equation}
\mathcal{H}_{\text{MF}} = \sum_k 
\begin{pmatrix}
\psi^\dagger_{t,k} & \psi_{b,-k}
\end{pmatrix}
\begin{pmatrix}
i \varepsilon_k + \frac{\gamma}{2} + \rho_0 & \Delta_0 \\
\bar{\Delta}_0 & i \varepsilon_k - \frac{\gamma}{2} - \rho_0
\end{pmatrix}
\begin{pmatrix}
\psi_{t,k} \\ \psi^\dagger_{b,-k}
\end{pmatrix} + \text{const.},
\end{equation}
where $\bar{\Delta}_0$, $\Delta_0$, and $\rho_0$ are the saddle-point values given by Eq.~(\ref{eq:appendix_saddle_point}).
The ground states of such a super-operator are standard BCS ground states and are given as [see also Eq.~(\ref{appendix:mean_field_groundstate})]
\begin{equation}
    \kett{G.S}=\mathcal{N}\bigotimes_k \left(1 - \frac{\Delta_0}{\big(\frac{\gamma}{2}+\rho_0\big) + \sqrt{\big(\frac{\gamma}{2}+\rho_0\big)^2 + |\Delta_0|^2}} \psi^\dagger_{k, t}\psi^\dagger_{-k,b}\right) \kett{0} ~.
\end{equation}
We see that for any chosen parameter $\alpha$ the ground state is unique, but any small variation of the parameter $\alpha$ leads us to a different ground state.
This constitutes the ``instability.''
The true ground state manifold is ferromagnet-like, but the naive Cooper-channel decoupling is missing it.
However, the signature is still present, and any small variation of the decoupling proportion parameter $\alpha$ pins us into a different ground state on the manifold.
When working at fixed $\alpha$, a systematic study of fluctuations on top of the corresponding saddle point would be problematic and would not capture properly the diffusion mode.
Therefore, in the main text we choose instead a decoupling that is able to capture all possible ground states in its saddle-point manifold.
We note that this structure resembles Ref.~\cite{Guo_Field} where a particular choice of decoupling was needed to obtain a diffusion mode. However, in that reference the ``instability'' argument was not explored.

\section{Connection between saddle-points, stationary states of Lindblandian dynamics, and R\'enyi-2 correlators } \label{appendix:states_and_saddle-points}

In this appendix, we explore the connection between solutions of the saddle-point equations in Sec.~\ref{sec:saddle_points}, ``stationary states'' of Lindblandian dynamics, and R\'enyi-2 correlators for the dynamics near those stationary states.

We can define a ``mean field'' super-Hamiltonian/Lindblandian by quantizing the saddle-point fermion action in Eq.~(\ref{eq:saddle_point_fermion_action}).
Following the main text, this will give us
\begin{equation}
\mathcal{H}_{\text{MF}} = \sum_k 
\begin{pmatrix}
\psi_{t,k}^\dagger & \psi_{b,-k}
\end{pmatrix}
\begin{pmatrix}
i \epsilon_k + \frac{\gamma}{2} N_3 & \frac{\gamma}{2} (N_1 - i N_2) \\
\frac{\gamma}{2} (N_1 + i N_2) & i \epsilon_k - \frac{\gamma}{2} N_3
\end{pmatrix}
\begin{pmatrix}
\psi_{t,k} \\ \psi^\dagger_{b,-k}
\end{pmatrix}
+ \text{const.} ~,
\label{app:m-f_superhamiltonian}
\end{equation}
with $\{N_\alpha\}$ satisfying the saddle-point equation
\begin{equation}
N_1^2 + N_2^2 + N_3^2 = 1 ~.
\label{app:saddle-point_equation}
\end{equation}
As we mentioned in the main text, the saddle-point equation does not constrain the choice of $\{N_\alpha\}$ any further, and we need to assume that we are near some stationary state.
We can choose the solution in such a way that the ground state $\kett{\tilde{0}}$ of the super-Hamiltonian in Eq.~(\ref{app:m-f_superhamiltonian}) would correspond to the desired ``stationary state.''
The motivation for this is the following:
The ``empty'' (e.g., without any operators inserted inside) path integral, the way we constructed it, describes a scalar product in the doubled Hilbert space of the form
\begin{equation}
\int \mathcal{D}[\bar{\psi}_{t/b}, \psi_{t/b}, n_\alpha \dots] e^{-S[\bar{\psi}_{t/b}, \psi_{t/b}, n_\alpha \dots]}
= \lim_{t \to \infty} \braa{\rho_f} e^{-t \mathcal{H}} \kett{\rho_i}
\approx \lim_{t \to \infty} \bigg[\braa{\rho_f} e^{-t \mathcal{H}_{\text{MF}}} \kett{\rho_i} + \text{fluct.} \bigg] ~.
\end{equation}

Note that $t$ is the time that separates $\kett{\rho_f}$ and $\kett{\rho_i}$ and is always implicitly taken to the limit $t \to \infty$.
The self-consistency of the saddle-point approximation requires the overlap $\braa{\rho_f} e^{-t \mathcal{H}_{\text{MF}}} \kett{\rho_i}$ to be the dominant contribution.
However, we see that if the Lindblandian gap is non-zero, this overlap is exponentially decaying unless $\kett{\rho_f}$ and $\kett{\rho_i}$ are, correspondingly, the left and right ``ground states'' of $\mathcal{H}_{\text{MF}}$.
Therefore, it is natural to require the parameters in $\mathcal{H}_{\text{MF}}$ to be fine-tuned in such a way that the ``states'' $\kett{\rho_f}$ and $\kett{\rho_i}$ are, indeed, such ground states.
In practical terms, one can view this problem as finding the saddle-point values from the given stationary states by ``maximizing the overlap,'' which leads to requiring
\begin{equation}
\frac{\delta}{\delta N_\alpha} \braa{\rho_f} e^{-t \mathcal{H}_{\text{MF}}} \kett{\rho_i}|_{t \to \infty} = 0 ~, \quad \forall \alpha ~.
\label{eq:maximizing_the_overlap}
\end{equation}
This essentially reproduces the mean field equations in Eq.~(\ref{eq:saddle-pont_expectations}) but with the specified initial and final states.

In the main text we chose the solution $N_1 = 1, N_2 = 0, N_3 = 0$, which gave us
\begin{equation}
\mathcal{H}_{\text{MF}} = \sum_k 
\begin{pmatrix}
\psi^\dagger_{t,k} & \psi_{b,-k}
\end{pmatrix}
\begin{pmatrix}
i\epsilon_k  & \frac{\gamma}{2} \\
\frac{\gamma}{2} & i\epsilon_k
\end{pmatrix}
\begin{pmatrix}
\psi_{t,k} \\ \psi^\dagger_{b,-k}
\end{pmatrix}
+ \text{const.} ~,
\end{equation}
for which the ``ground state'' (the same for both ``right'' and ``left'') is equal to
\begin{equation}
\kett{\tilde{0}} = \frac{1}{\mathcal{N}} \prod_k e^{\psi^\dagger_{t,k} \psi^\dagger_{b,-k}} \kett{0} ~.
\end{equation}

There is, however, a caveat:
It is easy to see that if one is looking for solutions with real $\{N_\alpha \}$, the super-Hamiltonian in Eq.~(\ref{app:m-f_superhamiltonian}) is always Hermitian, meaning its ``right'' and ``left'' eigenvectors are always the same.
On the other hand, for the Lindblandian dynamics the ``left ground state'' is always equal to $\kett{\mathbb{1}}$, while the ``right ground state'' can be arbitrary.
To reconcile these two facts, we need to allow $N_\alpha \in \mathbb{C}$, i.e., complex-valued saddle points. 
This would, in general, make our super-Hamiltonian non-Hermitian and would allow for the ``left'' and ``right'' ground states to be different.

Let us consider a Lindblandian dynamics near a stationary state $\kett{\rho_0}$.
For concretness, let us choose $\kett{\rho_0}$ to be:
\begin{equation}
\kett{\rho_0} = \bigotimes_j \bigg[\bar{n} \kett{\bullet\bullet}_j + (1 - \bar{n}) \kett{\circ\circ}_j \bigg] ~,
\end{equation}
where $\bar{n}$ is the on-site density, and $\kett{\rho_0}$ is normalized such that $\langle\!\langle \mathbb{1} \kett{\rho_0} = \text{Tr}[\hat{\rho}_0] = 1$.
We can write a generic Lindblandian dynamics as:
\begin{equation}
\braa{\mathbb{1}} \dots e^{-t \hat{\mathcal{L}}} \dots \kett{\rho_0} 
\approx \braa{\mathbb{1}} \dots e^{-t \hat{\mathcal{H}}_{\text{MF}}} \dots \kett{\rho_0} + \text{fluctuations} ~.
\end{equation}
Using our ``maximizing the overlap'' condition Eq.~(\ref{eq:maximizing_the_overlap}) [or, equivalently, saddle-point equations of the form Eq.~(\ref{eq:saddle-pont_expectations})], we get:
\begin{equation}
    \begin{split}
        &N_1=\frac{1}{2} \bigg(\braa{\mathbb{1}} \psi^\dagger_{t} \psi^\dagger_{b}\kett{\rho_0} + \braa{\mathbb{1}} \psi_{b} \psi_{t}\kett{\rho_0}\bigg) ~, \\
        &N_2=\frac{-i}{2} \bigg(\braa{\mathbb{1}} \psi^\dagger_{t} \psi^\dagger_{b}\kett{\rho_0} -\braa{\mathbb{1}} \psi_{b} \psi_{t}\kett{\rho_0}\bigg) ~, \\
        &N_3= \frac{1}{2}\bigg(\braa{\mathbb{1}}\psi^\dagger_t\psi_t\kett{\rho_0}+\braa{\mathbb{1}}\psi^\dagger_b\psi_b\kett{\rho_0}-1\bigg) ~,
    \end{split}
\end{equation}
where all the values are taken on-site (e.g., $N_\alpha = N_{\alpha,j}, \psi = \psi_j$).
Evaluating the expectation values and normalizing them appropriately, we can straightforwardly obtain:
\begin{equation}
N_1 = 1 ~, \quad
N_2 = -i (1 - 2 \bar{n}) ~, \quad 
N_3 = 2 \bar{n} - 1 ~, \qquad
N_1^2 + N_2^2 + N_3^2 = 1 ~.
\end{equation}
We see that allowing $\{N_\alpha \}$ to be complex allows one to capture the Lindblandian dynamics, while still satisfying the saddle-point equations.
Staying within the real-valued solutions $N_\alpha \in \mathbb{R}$, on the other hand, would correspond to the correlators of the form
\begin{equation}
\braa{\rho_0} \dots e^{-t \hat{\mathcal{L}}} \dots \kett{\rho_0} ~,
\end{equation}
which can be formally viewed as a R\`enyi-2 correlator on top of the stationary state $\kett{\rho_0}$:
\begin{equation}
C_{ij}(t) = \frac{\braa{\rho_0} A_i(t) B_j(0) \kett{\rho_0}}{\langle\!\langle \rho_0 | \rho_0\rangle\!\rangle} ~,
\end{equation}
which are commonly used to diagnose Strong-to-Weak Spontaneous Symmetry Breaking \cite{Discrete_particle_swssb, SWSSB_review, Lee_Quantum_Renyi-2, Lessa2025strong}

\section{Mean field treatment of the fermion double-space super-Hamiltonian and comparison with the saddle-point treatment in the field theory approach}
In this appendix we develop
In order to better appreciate the field-theoretic treatment in the main text and the status of the saddle point manifold there, let us attempt a mean field treatment of $\mathcal{P} = \mathcal{P}_{\text{kin}} + \mathcal{P}_{\text{int}} + \mathcal{P}_{\text{dis}}$ in the Hamiltonian language.
We use variational perspective as a systematic way to formulate the mean field, and we use the trial Hamiltonian method to generate a variational wavefunction in the fermion double-space.
Motivated by the structure of the super-Hamiltonian, Eq.~(\ref{eq:superH4ferm}), and expectation of fermion pairing, similar to the field-theoretic decoupling scheme in the main text, we take the following quadratic trial Hamiltonian
\begin{equation}
\mathcal{P}_{\text{trial}} = \sum_k \big[(-i \zeta_k + \upsilon_0) c_{k,t}^\dagger c_{k,t} + (i \zeta_{-k} + \upsilon_0) c_{k,b}^\dagger c_{k,b} \big] +
\sum_k \big(\Delta_0 c_{k,t}^\dagger c_{-k,b}^\dagger + \Delta_0^* c_{-k,b} c_{k,t} \big) ~,
\end{equation}
where $\{\zeta_k \in \mathbb{R}, k \in \text{B.Z.}\}$, $\upsilon_0 \in \mathbb{R}$, and $\Delta_0 \in \mathbb{C}$ are variational parameters. Note that this corresponds to the real valued solutions for saddle-points, which, as explained in the appendix \ref{appendix:states_and_saddle-points}, is appropriate for studying autocorrelations on top of the "infinite temperature" or R\'enyi-2 correlators more generally.

The trial Hamiltonian is easy to solve.
It separates into subproblems labeled by $k$ treating $c_{k,t}$ and $c_{-k,b}$ fermions.
A simple calculation gives the corresponding (many-body---here, two fermions) four eigenvalues as $\upsilon_0 \pm i \zeta_k$ and $\upsilon_0 \pm \sqrt{\upsilon_0^2 + |\Delta_0|^2}$.
Among these, we are interested in the eigenvalue with the lowest real part, which is $\upsilon_0 - \sqrt{\upsilon_0^2 + |\Delta_0|^2}$, and the corresponding wavefunction is
\begin{equation}
\ket{\psi_{\text{trial}}[k,t; -k,b]} = \mathcal{N} \bigg(1 - \frac{\Delta_0}{\upsilon_0 + \sqrt{\upsilon_0^2 + |\Delta_0|^2}} c_{k,t}^\dagger c_{-k,b}^\dagger \bigg) |\text{vac}_{c_{k,t}, c_{-k,b}} \rangle ~, \qquad \ket{\Psi_{\text{trial}}} = \bigotimes_k \ket{\psi_{\text{trial}}[k,t; -k,b]} ~,
\label{appendix:mean_field_groundstate}
\end{equation}
where $\mathcal{N}$ is normalization constant, and we have also indicated the resulting trial state $\ket{\Psi_{\text{trial}}}$ in the full Hilbert space.
Basic fermion bilinear expectation values in this wavefunction are
\begin{align}
& \langle c_{k,t}^\dagger c_{k,t} \rangle_{\text{trial}} = \langle c_{-k,b}^\dagger c_{-k,b} \rangle_{\text{trial}} = \frac{\sqrt{\upsilon_0^2 + |\Delta_0|^2} - \upsilon_0}{2 \sqrt{\upsilon_0^2 + |\Delta_0|^2}} ~, \label{eq:CdagCexpval} \\
& \langle c_{k,t}^\dagger c_{-k,b}^\dagger \rangle_{\text{trial}} = -\, \frac{\Delta_0^*}{2 \sqrt{\upsilon_0^2 + |\Delta_0|^2}} ~, \qquad
\langle c_{-k,b} c_{k,t} \rangle_{\text{trial}} = -\, \frac{\Delta_0}{2 \sqrt{\upsilon_0^2 + |\Delta_0|^2}} ~, \label{eq:CdagCdagexpval}
\end{align}
and all other fermion bilinear expectation values are zero.
Note that the Cooper pair amplitude in the above trial wavefunction is independent of $k$, and hence the above expectation values are independent of $k$; thus, the coherent hopping dispersion $\zeta_k$ does not enter anywhere in such trial state calculations.

It is straightforward to use these basic expectation values to calculate the trial expectation value for our super-Hamiltonian of interest consisting of parts in Eqs.~(\ref{eq:Pkin_kspace})-(\ref{eq:Pdis_kspace}), and we obtain
\begin{equation}
\langle \mathcal{P}_{\text{kin}} \rangle_{\text{trial}} = \langle \mathcal{P}_{\text{int}} \rangle_{\text{trial}} = \langle \mathcal{P}_{\text{dis}} \rangle_{\text{trial}} = 0 ~, ~~~ \forall\, \{\zeta_k \}, \upsilon_0, \Delta_0 ~.
\end{equation}
Note that for the four-fermion term in $\mathcal{P}_{\text{dis}}$, we need to include both the Cooper pair and particle-hole channel Wick contractions.
We thus see that the trial energy (in fact, each of the above individual pieces) is completely independent of the variational parameters $\{\zeta_k \}$, $\upsilon_0$, and $\Delta_0$.
This is unusual compared to typical treatments of interacting fermions using the BCS mean field theory, but this is in fact required in the present setting where the very origin of the problem enforces the large null space of $\mathcal{P}$ as discussed in App.~\ref{app:fermionic_double_space}.
In some sense, the many-body problem $\mathcal{P}$ does not have a preferred fermion density for its ``ground state,'' unlike usual problems.
Indeed, the above trial states happen to have exactly the same form as in Eq.~(\ref{eq:BCS4etapairing}) and are exact zero-energy eigenstates of $\mathcal{P}$ (in fact, of each of the above individual terms) for any value of the parameters controlling this wavefunction.
We can view these wavefunctions as BCS-like states for the eta-pairing, with variable average density of the fermions given by
\begin{equation}
\langle c_{r,t}^\dagger c_{r,t} \rangle_{\text{trial}} = \langle c_{r,b}^\dagger c_{r,b} \rangle_{\text{trial}} = \frac{\sqrt{\upsilon_0^2 + |\Delta_0|^2} - \upsilon_0}{2 \sqrt{\upsilon_0^2 + |\Delta_0|^2}} ~,
\end{equation}
and all such trial states are variationally equivalent.

From this discussion, we see that this approach where we calculate the total variational energy from the outset is not informative about the structure of self-consistency (saddle point) equations encountered in the field-theoretic treatment in the main text, since there is nothing left to minimize in this approach.
We can formally obtain self-consistency (variational minimization) conditions by pretending that we do not know the expectation values $\langle c_{k,t}^\dagger c_{k,t} \rangle_{\text{trial}}$, $\langle c_{k,t}^\dagger c_{-k,b}^\dagger \rangle_{\text{trial}}$, etc., but imagine that they can vary independently by $\delta \langle c_{k,t}^\dagger c_{k,t} \rangle_{\text{trial}}$, $\delta \langle c_{k,t}^\dagger c_{-k,b}^\dagger \rangle_{\text{trial}}$, etc., as we vary the wavefunction parameters by $\{\delta \zeta_k \}$, $\delta \upsilon_0$, $\delta \Delta_0$, and using that such variations of the expectation values are constrained by
\begin{align}
0 &= \delta \big(\langle \mathcal{P}_{\text{trial}} \rangle_{\text{trial}} \big) - \langle \delta \mathcal{P}_{\text{trial}} \rangle_{\text{trial}} = \\
&= \sum_k \big[(-i \zeta_k + \upsilon_0) \, \delta \langle c_{k,t}^\dagger c_{k,t} \rangle + (i \zeta_{-k} + \upsilon_0) \, \delta \langle c_{k,b}^\dagger c_{k,b} \rangle \big] +
\sum_k \big(\Delta_0 \, \delta \langle c_{k,t}^\dagger c_{-k,b}^\dagger \rangle + \Delta_0^* \, \delta \langle c_{-k,b} c_{k,t} \rangle \big) ~,
\end{align}
where for brevity we dropped the subscript ``trial'' on all $\langle \dots \rangle$ in the second line.
Calculating variation $\delta \big(\langle \mathcal{P} \rangle_{\text{trial}} \big)$ in terms of $\delta \langle c_{k,t}^\dagger c_{k,t} \rangle_{\text{trial}}$, $\delta \langle c_{k,t}^\dagger c_{-k,b}^\dagger \rangle_{\text{trial}}$, etc., and matching amplitude of each $\delta \langle \dots \rangle$ with that in the above equations (which is a convenient way of deriving variational minimization equations in usual settings), we obtain
\begin{align}
& \zeta_k = \xi_k + \frac{1}{\Vol} \sum_{k'} (u_{q=0} - u_{k-k'}) \langle c_{k',t}^\dagger c_{k',t} \rangle ~, \\
& \upsilon_0 = \frac{\gamma}{2} - \gamma \frac{1}{\Vol} \sum_{k'} \langle c_{k',t}^\dagger c_{k',t} \rangle ~, \\
& \Delta_0 = -\gamma \frac{1}{\Vol} \sum_{k'} \langle c_{-k',b} c_{k',t} \rangle ~,
\end{align}
where we have used the structure of the trial ansatz to write only independent equations.
In the first equation, we have also used $\sum_q u_q = 0$, which corresponds to $u_{rr} = 0$ assumed from the outset, and also $u_{-q} = u_q \in \mathbb{R}$.
The spirit of the above ``derivation'' is closer to saddle-point analysis in Hubbard–Stratonovich field-theoretic approaches.
We can interpret the first equation as a renormalization of the fermion dispersion due to the interactions.
However, since $\{\zeta_k \}$ do not actually enter into the above trial state of interest, this does not matter when considering the second and third equations.
We also note that in the present problem, expectation values $\langle c_{k',t}^\dagger c_{k',t} \rangle =: \rho$ are independent of $k'$, and hence $\zeta_k = \xi_k + u_{q=0} \rho$, i.e., a constant shift; this is similar to the saddle point in the plasma fields in the main text, Eq.~(\ref{eq:phicl0}), at $\rho = 1/2$. 

We now focus on the equations for $\upsilon_0$ and $\Delta_0$.
Usually, such equations would be independent of each other and would essentially completely determine the optimal trial state.
However, simply using the known expectation values, Eqs.~(\ref{eq:CdagCexpval})-(\ref{eq:CdagCdagexpval}), shows that in the present case both of these equations are equivalent to a single equation:
\begin{equation}
\upsilon_0 = \gamma\, \frac{\upsilon_0}{2 \sqrt{\upsilon_0^2 + |\Delta_0|^2}} ~, \qquad
\Delta_0 = \gamma\, \frac{\Delta_0}{2 \sqrt{\upsilon_0^2 + |\Delta_0|^2}} ~.
\end{equation}
This only fixes $\sqrt{\upsilon_0^2 + |\Delta_0|^2} = \frac{\gamma}{2}$ but not the ratio $|\Delta_0|/\upsilon_0$ that controls, e.g., the fermion density (assuming $|\Delta_0| \neq 0$, though $\Delta_0 = 0$ is also a valid solution corresponding to either fermion vacuum or anti-vacuum depending on the sign of $\upsilon_0$).
This is consistent with the preceding observation that there is a continuous manifold of variationally equivalent trial states that can be parametrized by the average fermion density, in addition to the phase of the pairing field $\Delta_0$.
Thus, this ``mean field'' approach captures the degenerate manifold of the ground states of the super-Hamiltonian, which is all-important property of the super-Hamiltonian in our problem.

We now discuss how this relates to the field theory treatment in the main text, where we work with fermionic path integral for the super-Hamiltonian $\mathcal{P}$ and consider different decoupling schemes of the quartic term $-\gamma \bar{\psi}_t \bar{\psi}_b \psi_b \psi_t$.
The attractive character of this term suggests some pairing between the fermions in the two layers and initially motivates decoupling in the Cooper channel, and we also consider more general decoupling including the density-density channel.
However, as mentioned in the main text and detailed in App.~\ref{app:instability_of_the_saddle_point}, our simple-minded such attempts do not give the correct continuous family of energetically equivalent saddle points within a fixed scheme.
Instead, in each scheme we find a unique saddle point (up to varying the phase of $\Delta$).
Studying fluctuations around such a saddle point would then fail to fully describe the diffusion mode.
While we do not have a formal resolution of this issue in the specific decoupling schemes, which are formally exact before one starts pursuing saddle point/fluctuations treatments, we suspect that the reason is that in our case such saddle point approximations are ``$O(1)$'' approximations where we do not have some systematic control like a large number of flavors.

On the other hand, we have the precise treatment in terms of the ground states of the super-Hamiltonian, and this appears to be also captured in the variational mean field approach in the Hamiltonian/wavefunction language described above.
Here we note that the saddle point equations in App.~\ref{app:instability_of_the_saddle_point} are similar to the above variational mean field equations, with identifications $\Delta \sim \Delta_0$, $\rho \sim \upsilon_0$, but with $O(1)$ differences in numerical factors that then remove degeneracy of those saddle points.
Even the scheme with $\alpha = 2/3$ that naively appears to unify the $\Delta$, $\rho$ into an O(3)-like vector $(n_1, n_2, n_3) = (\text{Re}\Delta, -\text{Im}\Delta, \rho)$ still gives a unique saddle point in the App.~\ref{app:instability_of_the_saddle_point} treatment.
On the other hand, the decoupling that we finally adopt in the main text where we introduce an additional field $n_0$ (which ends up being gapped but with a finite gap), achieves the desired manifold of saddle points for us!
Our feel for why this works better is that including $n_0$ somehow manages to capture, using continuous fields, the pseudospin/spin structure that is present in the four-dimensional Hilbert space associated with each rung and that is maintained by the variational mean field in this appendix.
Importantly for us, at the level of saddle points and Gaussian fluctuations, this reproduces the expected structure of the hydrodynamic modes, which is then our lattice-scale field theory of choice throughout the paper.

\section{Action in the ``phase variables'' in the fermion model} \label{appendix:Action_in_phase_variables}

As mentioned in the main text, the effective magnon fields defined in Eq.~(\ref{eq:perturbations with magnons}) can, in general, have non-linear higher order terms and are poorly suited to work with beyond the lowest-order bilinear correlators.
In this appendix, we derive the effective action through the ``phase variables'' that parameterize the manifold of saddle points. 

As the manifold of saddle points, Eq.~(\ref{eq:saddle_point}), is a sphere, it is convenient to introduce a parametrization
\begin{equation}
\begin{pmatrix}
n_1 \\
n_2 \\
n_3
\end{pmatrix} = |n|
\begin{pmatrix}
\sin\theta \cos\phi \\
\sin\theta \sin\phi \\
\cos\theta
\end{pmatrix} = \mu^{1/3}
\begin{pmatrix}
\sqrt{1 - \rho^2} \cos\phi \\
\sqrt{1 - \rho^2} \sin\phi \\
\rho
\end{pmatrix},
\end{equation}
where $\mu = |n|^3$ and $\rho = \cos\theta$.
For simplicity, in the main presentation we are going to ignore the fluctuations in $n_0$ and $|n|$ and replace them with their saddle-point values $n_0 = 0$ and $|n| = 1$.
For the saddle point corresponding to the half-filling, Eq.~(\ref{eq:saddleN1.eq.1}), the other two new coordinates are $\rho = 0$ and $\phi = 0$, and small fluctuations of these variables away from the saddle point are the gapless modes of interest.
The appropriate change of the path-integral measure is
\begin{equation}
dn_1\, dn_2 \,dn_3 = |n|^2 d|n|\, \sin\theta\, d\theta\, d\phi = \frac{1}{3} d\mu\, d\rho\, d\phi ~.
\label{eq:measure_change}
\end{equation}

In the described setup, we can rewrite the total action Eq.~(\ref{eq:Total_Action_Before_integrating_out_fermions}) as 
\begin{equation}
\begin{aligned}
S = \int dt\, \sum_j \Bigg\{& \bar{\Psi}_j \frac{\partial \Psi_j}{\partial t} + i \frac{J}{2} \left(\bar{\Psi}_j \Psi_{j+1} +  
\bar{\Psi}_{j+1} \Psi_j \right) - \frac{\gamma}{2} \rho_j \\
& + \frac{\gamma}{2} \bar{\Psi}_j \left[\rho_j \hat{\sigma}_3 + \sqrt{1 - \rho_j^2} (\cos\phi_j  \hat{\sigma}_1 + \sin\phi_j \hat{\sigma}_2) \right] \Psi_j \Bigg\},
\end{aligned}
\label{eq:re-parametrised_action}
\end{equation}
where $\Psi = \begin{pmatrix} \psi_t \\ \bar{\psi}_b \end{pmatrix}$.
A possible procedure would be to introduce a chiral rotation $\Psi' = \hat{U} \Psi$, $\hat{U} = e^{i \frac{\phi}{2} \hat{\sigma}_3} e^{i \frac{\theta}{2} \hat{\sigma}_2}$, 
to turn ${\bm n} \cdot \hat{\bm \sigma} \to \hat{\sigma}_3$.
However, because the rotation $e^{i \frac{\theta}{2} \hat{\sigma}_2}$ mixes up differently time-ordered variables $\psi_t$, $\bar{\psi}_b$, it would lead to additional complications that are hard to treat (and would be also less convenient when adding physical fermion interactions).
Instead, we will only do the rotation $e^{i \frac{\phi}{2} \hat{\sigma}_3}$.
We note that $\phi$ here is essentially the ``phase variable'' of the ``Cooper pair field'' $\Delta \sim n_1 - i n_2$ signifying the broken strong symmetry, and therefore we can expand the transformation assuming small $\phi$.

The rotation $\Psi' = e^{i \frac{\phi}{2} \hat{\sigma}_3} \Psi$ gives
\begin{align}
S = \int dt\, \sum_j \Bigg\{& \bar{\Psi}'_j \left(\frac{\partial}{\partial t} - i \frac{1}{2} \frac{\partial \phi}{\partial t} \hat{\sigma}_3 \right) \Psi'_j
+ i \frac{J}{2} \left(\bar{\Psi}'_j \left[1 + i \frac{1}{2} (\phi_j - \phi_{j+1}) \hat{\sigma}_3 \right] \Psi'_{j+1} + \bar{\Psi}'_{j+1} \left[1 - i \frac{1}{2} (\phi_j - \phi_{j+1}) \hat{\sigma}_3 \right] \Psi'_j \right) \nonumber \\
& - \frac{\gamma}{2} \rho_j + \frac{\gamma}{2} \bar{\Psi}'_j \left[\rho_j \hat{\sigma}_3 + \sqrt{1 - \rho_j^2} \hat{\sigma}_1 \right] \Psi'_j \Bigg\} ~.
\label{eq:re-parametrised_action_primedPsi}
\end{align}
We explicitly see that $\phi$ enters only with temporal or spatial derivatives and is hence expected to be gapless field.

In addition to fluctuations of $\phi$, we can consider small fluctuations of $\rho$ near the saddle point value.
The half-filling state corresponds to the saddle point $\rho = 0$, so we can simply expand the action in powers of $\rho$.
Expanding Eq.~(\ref{eq:re-parametrised_action_primedPsi}) up to the quadratic order in $\rho$ and upon going to the Fourier modes (using conventions as in the main text) we get
\begin{equation}
\begin{aligned}
S &= \sum_K \bar{\Psi}'_K \left[-i(\omega - J\cos(ka)) + \frac{\gamma}{2} \hat{\sigma}_1 \right] \Psi'_K
- \frac{\gamma}{2} \sqrt{\frac{L}{a}} \rho_{Q=0}\; + \\
& + \sqrt{\frac{a}{L}} \sum_K \sum_Q \bar{\Psi}'_{K+Q} \left[\left(\frac{\gamma}{2} \rho_Q - \left\{\frac{1}{2} \nu + J \sin\frac{qa}{2} \sin\left[\left(k + \frac{q}{2}\right) a \right] \right\} \phi_Q \right) \hat{\sigma}_3 - \bigg(\frac{\gamma}{4} \sqrt{\frac{a}{L}} \sum_{Q'} \rho_{Q-Q'} \rho_{Q'} \bigg) \hat{\sigma}_1 \right] \Psi'_K ~.
\end{aligned}
\label{eq:re-parametrised_expanded_action}
\end{equation}
Evaluating $\text{Tr}[\hat{G}_0 \hat{V}]$, $\text{Tr}[\hat{G}_0 \hat{V} \hat{G}_0 \hat{V}]$ similarly to the main text, we obtain the effective action
\begin{equation}
S_{\text{eff}} =  \frac{1}{4}\sum_{Q=(q,\nu)}
\begin{pmatrix}
\phi_{-Q} & \rho_{-Q} \end{pmatrix}
\begin{pmatrix}
\frac{(Ja)^2}{2\gamma} q^2 & -\nu \\
\nu & \frac{(Ja)^2}{2\gamma}q^2
\end{pmatrix}
\begin{pmatrix} \phi_Q \\ \rho_Q \end{pmatrix} ~.
\end{equation}

We can, in principle, retain the fluctuations in $n_0$ and $|n|$ in the quadratic order.
Because of the integration measure change, Eq.~(\ref{eq:measure_change}), it is convenient to work with $\mu = |n|^3 \leftrightarrow |n| = \mu^{1/3}$.
Expanding near the saddle point $n_0 = \tilde{n}_0$, $\mu = 1 + \tilde{\mu}$ and proceeding with the regular perturbative expansion in fluctuations, we get
\begin{equation}
\begin{aligned}
S_{\text{eff}} &= \sum_Q \left( \frac{\gamma}{4} \tilde{n}_{0,-Q} \, \tilde{n}_{0,Q} + \frac{\gamma}{36} \tilde{\mu}_{-Q} \, \tilde{\mu}_{Q} \right)
+ \frac{1}{4} \sum_Q
\begin{pmatrix}
\phi_{-Q} & \rho_{-Q} \end{pmatrix}
\begin{pmatrix}
\frac{(Ja)^2}{2\gamma} q^2 & -\nu \\
\nu & \frac{(Ja)^2}{2\gamma} q^2 ~.
\end{pmatrix}
\begin{pmatrix} \phi_Q \\ \rho_Q \end{pmatrix} ~.
\end{aligned}
\end{equation}

It is important to note that, since the variables $\rho$ and $\phi$ parametrize the saddle-point manifold, all higher order terms containing them would enter with a multiplier of at least order $\nu$ or $q^2$, which makes them small in the RG sense and renders our perturbation theory well-defined after introducing a cut-off.
This is not true for the variables $\bar{\Delta}$ and $\Delta$ defined in Eq.~(\ref{eq:perturbations with magnons}), that can have higher order terms of the form $\bar{\Delta} \bar{\Delta} \Delta \Delta$ that are RG-relevant.
In our work such terms play very limited role.
However, in general one needs to work in the ``phase'' variables when considering higher order terms.
This is one possible resolution to such known issue when going to higher order for Goldstone modes.

\section{Quadratically dispersing excitations on top of the ground states in the fermion double-space in the super-Hamiltonian language}
\label{app:exacthydro4freeferm}
As discussed in App.~\ref{app:fermionic_double_space}, the ground states of the super-Hamiltonian Eq.~(\ref{eq:superH4ferm}) are ``perfect condensates'' (BEC-like states) of zero-momentum Cooper pairs.
These states can be viewed as forming a QMBS eta-pairing tower protected by the very structure of the super-Hamiltonian approach for the Brownian circuits (``scar symmetries'' as discussed in~\cite{Moudgalya2023Symm2GS}).
Coming from the QMBS perspectives, we then expect quadratically dispersing ``asymptotic scar'' states~\cite{Gotta2023asymptotic} that can be constructed on top of these ground states.
For the parts of the super-Hamiltonian $\mathcal{P}_{\text{kin}}$ and $\mathcal{P}_{\text{dis}}$ originating from fermion bilinear generators of the bond algebra, we can actually construct the corresponding exact excitations and see that they have the same dispersion irrespective of the ground state chosen in the fermion double-space.

For concreteness, we work on the Bravais lattice and use the translationally invariant super-Hamiltonian defined in Eqs.~(\ref{eq:Pkin_kspace})-(\ref{eq:Pdis_kspace}).
We fix one of the ground states $\ket{\Psi_{\text{g.s.}}}$ and consider states spanned by $\{ |\Theta_k^{(q)} \rangle := c_{k,t}^\dagger c_{-k+q,b}^\dagger \ket{\Psi_{\text{g.s.}}},~ k \in \text{B.Z.} \}$ with fixed momentum $q$ of by the added ``Cooper pair.''
A direct calculation gives
\begin{align}
& \mathcal{P}_{\text{kin}} |\Theta_k^{(q)} \rangle = \Big[\mathcal{P}_{\text{kin}},\; c_{k,t}^\dagger c_{-k+q,b}^\dagger \Big] \ket{\Psi_{\text{g.s.}}} = -i (\xi_k - \xi_{k-q}) |\Theta_k^{(q)} \rangle ~, 
\label{eq:Pkin_Thetakq} \\
& \mathcal{P}_{\text{dis}} |\Theta_k^{(q)} \rangle = \Big[\mathcal{P}_{\text{dis}},\; c_{k,t}^\dagger c_{-k+q,b}^\dagger \Big] \ket{\Psi_{\text{g.s.}}} = \gamma |\Theta_k^{(q)} \rangle - \gamma \frac{1}{\Vol} \sum_{k'} |\Theta_{k'}^{(q)} \rangle ~,
\label{eq:Pdis_Thetakq}
\end{align}
where we have employed the commutator trick using that $\mathcal{P}_{\text{kin}}$ and $\mathcal{P}_{\text{dis}}$ annihilate $\ket{\Psi_{\text{g.s.}}}$ but no other information about the ground state.
The result in the first line is obtained immediately by using the momentum-space form Eq.~(\ref{eq:Pkin_kspace}), while the second line is more easily derived by starting in the real space and noting that $(n_{r,t} - n_{r,b}) c_{r_1,t}^\dagger c_{r_2,b}^\dagger \ket{\Psi_{\text{g.s.}}} = \big[(n_{r,t} - n_{r,b}),\, c_{r_1,t}^\dagger c_{r_2,b}^\dagger \big] \ket{\Psi_{\text{g.s.}}} = (\delta_{r,r_1} - \delta_{r,r_2}) c_{r_1,t}^\dagger c_{r_2,b}^\dagger \ket{\Psi_{\text{g.s.}}}$.

The result that the span of $\{|\Theta_k^{(q)} \rangle \}$ is closed under the action of $\mathcal{P}_{\text{kin}}$ and $\mathcal{P}_{\text{dis}}$ is a consequence of the fact that these super-Hamiltonian terms originate from quadratic physical fermion generators, plus momentum conservation.
For fixed $q$, we then have a $\Vol \times \Vol$ matrix equation, with ``basis states'' labeled by $k$.
While we do not have an analytical solution for arbitrary dispersion $\xi_k$ and general $q$, we can obtain the eigenspectrum in the limit of small $q$ when $|\xi_k - \xi_{k-q}| \ll \gamma$.
In this case, we can solve the $\mathcal{P}_{\text{dis}}$ part first, which has one eigenvalue equal to $0$ [the lowest eigenvalue, with the corresponding eigenstate $\frac{1}{\sqrt{\Vol}} (1, 1, \dots, 1)^T$] and the other $\Vol - 1$ eigenvalues equal to $\gamma$ (thus all separated by the same gap $\gamma$ from the lowest one).
We can then include $\mathcal{P}_{\text{kin}}$ perturbatively using standard perturbation theory (since the unperturbed matrix $\mathcal{P}_{\text{dis}}$ is Hermitian) and obtain corrections to the lowest eigenvalue $\epsilon^{(q)}_{\text{magnon}}$, where we call this state ``magnon excitation'' with momentum $q$, similar to the language used in the main text.
The first-order correction vanishes, while the second-order correction gives
\begin{equation}
\epsilon^{(q)}_{\text{magnon}} \approx \frac{1}{\Vol} \sum_k \frac{(\xi_k - \xi_{k-q})^2}{\gamma} = \int_{\text{B.Z.}} \frac{d^d k}{(2\pi)^d} \frac{(\xi_k - \xi_{k-q})^2}{\gamma} 
= \int_{\text{B.Z.}} \frac{d^d k}{(2\pi)^d} \frac{(\xi_{k+q/2} - \xi_{k-q/2})^2}{\gamma} ~.
\label{eq:hydroepsilonq_freeferm}
\end{equation}
Note that the second-order correction to the lowest eigenvalue is positive because the perturbation $\mathcal{P}_{\text{kin}}$ is pure-imaginary diagonal matrix, i.e., non-Hermitian.
From the general expression, we see that $\epsilon^{(-q)}_{\text{magnon}} = \epsilon^{(q)}_{\text{magnon}}$ and $\epsilon^{(q=0)}_{\text{magnon}} = 0$; thus, at small $q$ we expect $\epsilon^{(q)}_{\text{magnon}} \sim q^2$, which is $z = 2$ dynamical scaling, and we can view this excitation as the hydrodynamic mode for the diffusion.

As a concrete lattice example, we can consider a 1d chain with $\xi_{k, \text{1d-chain}} = -J \cos k - \mu$, which corresponds to the 1d model in the main text, Eq.~(\ref{eq:the_starting_action}).
We obtain
\begin{equation}
\epsilon^{(q)}_{\text{magnon,} \text{1d-chain}} = \frac{J^2}{\gamma} (1 - \cos q) \approx \frac{J^2}{2 \gamma} q^2 ~.
\end{equation}
This is in agreement with the diffusion mode dispersion, Eq.~(\ref{eq:diffusive_action}), obtained using the field theory approach in the main text (as well as in previous studies using other approaches, e.g., Refs.~\cite{Medvedyeva_Eisler_Prosen, Penc2026linear, MFT_Diffusion, Bernard_Jin_QSEP_original,Bauer_Bernard_Jin_Spin_Chains,Chang_Shu_SWSSB}).

We note that the $z = 2$ dispersion is valid in any dimension.
As an example, using continuum limit, we can consider $\xi_{k, \text{continuum}} \approx \frac{\vec{k}^2}{2m} - \mu$ and approximate the B.Z.\ by a spherical B.Z.\ with momentum cutoff $\Lambda \sim 1/a$, obtaining
\begin{equation}
\epsilon^{(q)}_{\text{magnon}, \text{continuum}} \approx \frac{1}{\gamma} \int^\Lambda \frac{d^d k}{(2\pi)^d} \left(\frac{\vec{k} \cdot \vec{q}}{m} \right)^2 \sim \frac{\Lambda^{d+2}}{\gamma m^2} \vec{q}^{\,2} ~.
\end{equation}
This is the super-Hamiltonian counterpart of the field-theoretic treatment obtaining quadratically dispersing mode of the ``pairing field'' (also referred to as ``magnon'') in the main text.

\subsection{Understanding of the dispersion from the physical operator dynamics perspective}
For completeness, we show that we can understand this dispersion also directly thinking about the dynamics of physical fermion operators without invoking the double space formalism.
Consider fermion bilinear operators $a_k^{(q)} \equiv c_k^\dagger c_{k-q}$ and action of the super-operators $\mathcal{P}_{\text{kin}}$ and $\mathcal{P}_{\text{dis}}$ on them:
\begin{align}
& \mathcal{P}_{\text{kin}}(a_k^{(q)}) = -i[H_{\text{kin}}, a_k^{(q)}] = -i (\xi_k - \xi_{k-q}) a_k^{(q)} ~, \qquad \\
& \mathcal{P}_{\text{dis}}(a_k^{(q)}) = \frac{\gamma}{2} \sum_r [n_r, [n_r, a_k^{(q)}]] = \gamma a_k^{(q)} - \gamma \frac{1}{\Vol} \sum_{k'} a_{k'}^{(q)} ~.
\end{align}
We see exactly the same structure as in Eqs.~(\ref{eq:Pkin_Thetakq})-(\ref{eq:Pdis_Thetakq}) describing the dispersion of the Cooper pair with momentum $q$ on top of any of the ground states in the fermion double-space.
The agreement is not surprising, since the fermion double-space formalism is an exact representation of the super-operator action.
However, slight care is needed as to the precise relation between the physical operators and the fermion double-space states.
Specifically, we can apply Eq.~(\ref{eq:CdagC2state_ferms}) to see that operators $a_k^{(q)}$ map to states $|\Theta_k^{(q)} \rangle$ built upon $\ket{\Psi_{\text{g.s.}}} = (-1)^{N_{\text{tot},t} - 1} |\mathbb{1} \rangle\!\rangle$ in the fermion double-space.
While it is good to be aware of the precise correspondence, for most of our purposes, we do not need this level of detail and just matching the dispersions suffices.

We conclude here with a side note.
If we are interested to get diffusion from a Brownian circuit in the simplest possible way, we can consider, e.g., generators of the form $T_{r,r'} = c_r^\dagger c_{r'} + c_{r'}^\dagger c_r$, and $\mathcal{P}$ obtained using the corresponding dissipative terms.
A simple calculation gives
\begin{equation}
[T_{rr'}, [T_{rr'}, n_r]] = 2 (n_r - n_{r'}) \quad \implies \quad \mathcal{P} \kett{n_r} = \sum_{r' \in r} \kappa_{rr'} \, 2 (n_r - n_{r'}) ~~~\text{for}~~~ \mathcal{P} = \sum_{\langle rr' \rangle} \kappa_{rr'} {\mathcal{L}}^2_{T_{rr'}} ~,
\end{equation}
which we recognize as describing diffusion on a general lattice, cf.\ discussion in Sec.~\ref{subsec:spin12_direct_operator_dynamics}.

\section{Perturbative super-Hamiltonian treatment of effects of physical fermion interactions on the hydrodynamic mode} \label{appendix:Perturvative_super-Hamiltonian}
In App.~\ref{app:exacthydro4freeferm}, we constructed exact low-energy eigenstates of $\mathcal{P}_{\text{kin}} + \mathcal{P}_{\text{dis}}$ on top of any of the exact ground states of the total super-Hamiltonian $\mathcal{P}$, Eq.~(\ref{eq:superH4ferm}).
These low-energy eigenstates are hydrodynamic modes, and we are primarily interested in such excitations constructed on top of the representation of the identity operator in the fermion double-space, $\kett{\mathbb{1}}$, which has average fermion density of $\frac{\braa{\mathbb{1}} n_{r,t} \kett{\mathbb{1}}}{\braa{\mathbb{1}} \mathbb{1}\rangle\!\rangle} = \frac{\braa{\mathbb{1}} n_{r,b} \kett{\mathbb{1}}}{\braa{\mathbb{1}} \mathbb{1}\rangle\!\rangle} = \frac{1}{2}$.
Thus, we are led to study such excitations and effects of interactions encoded by $\mathcal{P}_{\text{int}}$ on them at non-zero fermion density in the double-space.

In this section, it will be convenient to work with real-space expressions for the terms in $\mathcal{P}$, Eq.~(\ref{eq:superH4ferm}).
First, at zero density, working on top of the ground state $\ket{\Psi_0} = \ket{\text{vac}_{c_t,c_b}}$, the exact low-energy excitation of $\mathcal{P}_{\text{kin}} + \mathcal{P}_{\text{dis}}$ constructed in App.~\ref{app:exacthydro4freeferm} resides in the subspace spanned by $\{ c_{r,t}^\dagger c_{r',b}^\dagger \ket{\text{vac}_{c_t,c_b}} \}$.
Assuming from the outset (w.l.o.g.) that $u_{rr} = 0$, $\forall r$, we clearly have that $\mathcal{P}_{\text{int}}$ annihilates this subspace.
Hence, the constructed excitation is exact also in the presence of $\mathcal{P}_{\text{int}}$.

Moving to non-zero density, we will consider effects of interactions on excitations on top of the following ground state at density $\rho$:
\begin{equation}
\ket{\Psi_\theta} = \prod_r \left(\cos\frac{\theta}{2} + \sin\frac{\theta}{2}\, c_{r,t}^\dagger c_{r,b}^\dagger \right) \ket{\text{vac}_{c_t,c_b}} ~, \qquad \rho := \bra{\Psi_\theta} n_{r,t} \ket{\Psi_\theta} = \bra{\Psi_\theta} n_{r,b} \ket{\Psi_\theta} = \frac{1 - \cos\theta}{2} ~.
\label{eq:Psitheta_rho}
\end{equation}
We obtain a half-filled state when $\theta = \pi/2$. Note that this state differs from $\kett{\mathbb{1}}$ by relative signs between sectors with different $N_{\text{tot},t}$, Eq.~(\ref{eq:One2state_ferms}).
However, we use the simpler BCS-like state expecting that effects of interactions on the excitations will be similar.

To simplify the analysis, we introduce new fermion operators $d_{r,1}$, $d_{r,2}$:
\begin{equation}
\begin{matrix}
& d_{r,1} := \cos\frac{\theta}{2}\, c_{r,t} - \sin\frac{\theta}{2}\, c_{r,b}^\dagger \\
& d_{r,2} := \sin\frac{\theta}{2}\, c_{r,t}^\dagger + \cos\frac{\theta}{2}\, c_{r,b}
\end{matrix}
\qquad \Longleftrightarrow \qquad
\begin{matrix}
& c_{r,t} = \cos\frac{\theta}{2}\, d_{r,1} + \sin\frac{\theta}{2}\, d_{r,2}^\dagger \\
& c_{r,b} = -\sin\frac{\theta}{2}\, d_{r,1}^\dagger + \cos\frac{\theta}{2}\, d_{r,2}
\end{matrix} ~.
\end{equation}
It is easy to check that this is a canonical transormation, $\{ d_{r,1}, d_{r,2} \} = \{ d_{r,1}, d_{r,2}^\dagger \} = 0$, etc., and we have also exhibited the inverse transformation for convenience.
We have introduced these fermions because they annihilate $\ket{\Psi_\theta}$, and we can then view this state as vacuum of the $d_{r,1}$, $d_{r,2}$ fermions:
\begin{equation}
d_{r,1} \ket{\Psi_\theta} = d_{r,2} \ket{\Psi_\theta} = 0 ~, \quad \implies \quad \ket{\Psi_{\theta}} = \ket{\text{vac}_{d_1, d_2}} ~.
\label{eq:Psitheta2vacd}
\end{equation}

Next, we express the super-Hamiltonian in terms of the new fermions.
We have,
\begin{align}
& c_{r,t}^\dagger c_{r,t} - c_{r,b}^\dagger c_{r,b} = d_{r,1}^\dagger d_{r,1} - d_{r,2}^\dagger d_{r,2} ~, \qquad
c_{r,t}^\dagger c_{r',t} - c_{r',b}^\dagger c_{r,b} = d_{r,1}^\dagger d_{r',1} - d_{r',2}^\dagger d_{r,2} ~, \\
& n_{r,t} n_{r',t} - n_{r,b} n_{r',b} = \cos\theta\, (n_{r,1} n_{r',1} - n_{r,2} n_{r',2}) 
+ \frac{1}{2} (n_{r,1} - n_{r,2}) \Big[ 1 - \cos\theta + \sin\theta \big( d_{r',1}^\dagger d_{r',2}^\dagger + d_{r',2} d_{r',1} \big) \Big] + \\
& \qquad + \frac{1}{2} (n_{r',1} - n_{r',2}) \Big[1 - \cos\theta + \sin\theta \big( d_{r,1}^\dagger d_{r,2}^\dagger + d_{r,2} d_{r,1} \big) \Big] ~,
\end{align}
where $n_{r,1} := d_{r,1}^\dagger d_{r,1}$ and $n_{r,2} := d_{r,2}^\dagger d_{r,2}$.
Hence, $\mathcal{P}_{\text{kin}}$ and $\mathcal{P}_{\text{dis}}$ will have exactly the same form in terms of the $d_1, d_2$ fermions as in terms of the $c_t, c_b$ fermions,
\begin{equation}
\mathcal{P}_{\text{kin}} = -i \sum_{rr'} (h_{rr'} d_{r,1}^\dagger d_{r',1} - h_{r'r} d_{r,2}^\dagger d_{r',2}) ~, \qquad
\mathcal{P}_{\text{dis}} = \sum_r \frac{\gamma_r}{2} (n_{r,1} - n_{r,2})^2 ~, 
\end{equation}
while $\mathcal{P}_{\text{int}}$ becomes
\begin{equation}
\mathcal{P}_{\text{int}} = 
-i \frac{1}{2} \sum_{rr'} u_{rr'} \cos\theta (n_{r,1} n_{r',1} - n_{r,2} n_{r',2}) 
-i \frac{1}{2} \sum_{rr'} u_{rr'} (n_{r,1} - n_{r,2}) \Big[ 1 - \cos\theta + \sin\theta \big( d_{r',1}^\dagger d_{r',2}^\dagger + d_{r',2}d_{r',1} \big) \Big] ~,
\end{equation}
where we have used $u_{r'r} = u_{rr'}$.
To simplify some calculations and expressions, we will note that on regular lattices where all sites have the same lattice environment, the term multiplying $1 - \cos\theta$ in the second contribution becomes simply
\begin{equation}
\sum_{rr'} u_{rr'} (n_{r,1} - n_{r,2}) = C (N_{\text{tot},1} - N_{\text{tot},2}) ~, \quad \text{assuming} \quad \sum_{r'} u_{rr'} = C = \text{const}, \forall r ~,
\label{eq:vsameenviron}
\end{equation}
where $N_{\text{tot},a} := \sum_r n_{r,a}$, $a = 1,2$.
We have that $N_{\text{tot},1} - N_{\text{tot},2} = N_{\text{tot},t} - N_{\text{tot},b}$ is conserved, and hence the term in Eq.~(\ref{eq:vsameenviron}) is just a $c$-number when working in a fixed sector labeled by the conserved quantity.
Below, we will work in the sector $N_{\text{tot},1} - N_{\text{tot},2} = 0$, and hence this term is zero.

To illustrate effects of interactions, it is convenient to perform perturbative treatment in the limit of large dissipation, treating $\mathcal{P}_{\text{dis}} =: \mathcal{H}_0$ as the unperturbed super-Hamiltonian and $\mathcal{P}_{\text{kin}} + \mathcal{P}_{\text{int}} =: \mathcal{V}$ as the perturbation.
Since $\mathcal{H}_0$ is Hermitian, we can apply familiar perturbation theory also to the non-Hermitian perturbation $\mathcal{V}$.
We are interested in the low-energy subspace of $\mathcal{H}_0$ specified by $n_{r,1} = n_{r,2}, \forall r$.
Denoting projector to this subspace as $\Pi_0$, we perform degenerate perturbation theory using language of effective Hamiltonians.
The first-order effective Hamiltonian in the low-energy subspaces clearly vanishes, $\Pi_0 \mathcal{V} \Pi_0 = 0$.
The second-order effective Hamiltonian in this subspace is
\begin{equation}
\Pi_0 \mathcal{V} \frac{1 - \Pi_0}{-\mathcal{H}_0} \mathcal{V} \Pi_0 = \Pi_0 \mathcal{P}_{\text{kin}} \frac{1 - \Pi_0}{-\mathcal{H}_0} \mathcal{P}_{\text{kin}} \Pi_0 ~,
\end{equation}
where we have used that $\mathcal{H}_0$ has eigenvalue zero in this subspace and $\mathcal{P}_{\text{int}} \Pi_0 = \Pi_0 \mathcal{P}_{\text{int}} = 0$.

It is possible to calculate the full effective Hamiltonian in the low-energy subspace.
However, to make things simpler, here and below we will specialize to working near the vacuum of the $d_1$, $d_2$ fermions and consider action on single-Cooper-pair states in the low-energy subspace:
\begin{equation}
\begin{aligned}
& \Pi_0 \mathcal{P}_{\text{kin}} \frac{1 - \Pi_0}{-\mathcal{H}_0} \mathcal{P}_{\text{kin}} \, d_{r,1}^\dagger d_{r,2}^\dagger \ket{\text{vac}_{d_1,d_2}}
= \Pi_0 \mathcal{P}_{\text{kin}} \sum_{r' \neq r} \frac{i}{\frac{\gamma_r}{2} + \frac{\gamma_{r'}}{2}} \left( h_{r'r} d_{r',1}^\dagger d_{r,2}^\dagger \ket{\text{vac}_{d_1,d_2}} - h_{rr'} d_{r,1}^\dagger d_{r',2}^\dagger \ket{\text{vac}_{d_1,d_2}} \right) \\
& = \sum_{r' \neq r} \frac{4 |h_{rr'}|^2}{\gamma_r + \gamma_{r'}} \left( d_{r,1}^\dagger d_{r,2}^\dagger \ket{\text{vac}_{d_1,d_2}} - d_{r',1}^\dagger d_{r',2}^\dagger \ket{\text{vac}_{d_1,d_2}} \right) ~.
\end{aligned}
\label{eq:Heff2ndorder_Dr}
\end{equation}
We recognize this form as familiar positive-semidefinite hopping problem encountered when analyzing the diffusion mode (see, e.g., Sec.~\ref{subsec:spin12_direct_operator_dynamics}), here described by the effective Hamiltonian in the subspace spanned by local Cooper pair states $\{ d_{r,1}^\dagger d_{r,2}^\dagger \ket{\text{vac}_{d_1,d_2}} \}$.
For a translationally invariant system on a Bravais lattice, this ``effective Cooper pair hopping'' problem reproduces the dispersion in Eq.~(\ref{eq:hydroepsilonq_freeferm}) derived earlier in App.~\ref{app:exacthydro4freeferm}.
From those earlier considerations, we also know that this dispersion becomes exact---i.e., not perturbative in the bare hopping amplitudes for the super-Hamiltonian $\mathcal{P}_{\text{kin}} + \mathcal{P}_{\text{dis}}$ (i.e., excluding $\mathcal{P}_{\text{int}}$)---in the limit of small momentum $q$, where the smallness of $q$ instead becomes control parameter for the treatment in App.~\ref{app:exacthydro4freeferm} leading to Eq.~(\ref{eq:hydroepsilonq_freeferm}).
In the present formal perturbative treatment in both the hopping and interactions, we will henceforth neglect higher-order corrections that contain only $\mathcal{P}_{\text{kin}}$, as they would only give some further renormalizations of the hydrodynamic mode dispersion away from small $q$, while from now on we will focus solely on the effects coming from $\mathcal{P}_{\text{int}}$.

In the third-order effective Hamiltonian, because $\Pi_0 \mathcal{V} \Pi_0 = 0$, the only contribution is $\Pi_0 \mathcal{V} \frac{1 - \Pi_0}{-\mathcal{H}_0} \mathcal{V} \frac{1 - \Pi_0}{-\mathcal{H}_0} \mathcal{V} \Pi_0$.
Here, $\mathcal{P}_{\text{int}}$ can enter only as
\begin{equation}
\Pi_0 \mathcal{P}_{\text{kin}} \frac{1 - \Pi_0}{-\mathcal{H}_0} \mathcal{P}_{\text{int}} \frac{1 - \Pi_0}{-\mathcal{H}_0} \mathcal{P}_{\text{kin}} \Pi_0 ~.
\label{eq:Heff_3rdorder}
\end{equation}
We are interested in the action on $d_{r,1}^\dagger d_{r,2}^\dagger \ket{\text{vac}_{d_1,d_2}}$, and we have already exhibited how $\frac{1 - \Pi_0}{-\mathcal{H}_0} \mathcal{P}_{\text{kin}}$ acts on this state in the first line in Eq.~(\ref{eq:Heff2ndorder_Dr}).
We then need to consider (assuming $r' \neq r$ below):
\begin{equation}
\begin{aligned}
& \mathcal{P}_{\text{int}} 
\left( h_{r'r} d_{r',1}^\dagger d_{r,2}^\dagger \ket{\text{vac}_{d_1,d_2}} - h_{rr'} d_{r,1}^\dagger d_{r',2}^\dagger \ket{\text{vac}_{d_1,d_2}} \right) = \\
& = -i \frac{1}{2} \sin\theta \sum_{\widetilde{r}} (u_{r'\widetilde{r}} - u_{r\widetilde{r}}) \big( d_{\widetilde{r},1}^\dagger d_{\widetilde{r},2}^\dagger + d_{\widetilde{r},2} d_{\widetilde{r},1} \big)
\left( h_{r'r} d_{r',1}^\dagger d_{r,2}^\dagger \ket{\text{vac}_{d_1,d_2}} + h_{rr'} d_{r,1}^\dagger d_{r',2}^\dagger \ket{\text{vac}_{d_1,d_2}} \right) ~.
\end{aligned}
\label{eq:PintPkinCooperPair}
\end{equation}
Here we have in addition used condition in Eq.~(\ref{eq:vsameenviron}) to get a simpler expression.
In the last equation, we can actually drop the $d_{\widetilde{r},2} d_{\widetilde{r},1}$ terms as they will give zero acting on the states in the parentheses on the right. Furthermore, in the sum over $\widetilde{r}$, only terms with $\widetilde{r} \neq r, r'$ will survive.
Note specifically the change in the relative sign between the terms in the last parenthesis in the second line compared to the same terms in the first line.
Because of this, when we next apply $\Pi_0 \mathcal{P}_{\text{kin}}$ (after $\frac{1 - \Pi_0}{-\mathcal{H}_0}$ that acts as a scalar on the above state), we find that, unlike what happened in the second line in Eq.~(\ref{eq:Heff2ndorder_Dr}), here contributions are canceling instead of doubling.
The final result is that the third-order term Eq.~(\ref{eq:Heff_3rdorder}) acts as zero in the subspace spanned by $\{ d_{r,1}^\dagger d_{r,2}^\dagger \ket{\text{vac}_{d_1,d_2}} \}$.
This is consistent with the fact that we do not find any correction to the hydrodynamic mode at first order in the interaction strength $u$ in the field theory treatment in the main text.

Turning to the fourth-order term in $\mathcal{V}$, for reasons similar to the preceding discussions, we are interested in the term that contains two $\mathcal{P}_{\text{int}}$ factors:
\begin{equation}
\Pi_0 \mathcal{P}_{\text{kin}} \frac{1 - \Pi_0}{-\mathcal{H}_0} \mathcal{P}_{\text{int}} \frac{1 - \Pi_0}{-\mathcal{H}_0} \mathcal{P}_{\text{int}} \frac{1 - \Pi_0}{-\mathcal{H}_0} \mathcal{P}_{\text{kin}} \Pi_0 ~.
\label{eq:Heff_4thdorder}
\end{equation}
[This term is of order $O(J^2 u^2/\gamma^3)$.
We do not write terms of $O(J^3 u/\gamma^3)$ obtained by replacing one of the $\mathcal{P}_{\text{int}}$ above with $\mathcal{P}_{\text{kin}}$ since they give zero in the 1d chain example that we will consider in the end.]
Continuing from Eq.~(\ref{eq:PintPkinCooperPair}), we can calculate the following required action:
\begin{equation}
\begin{aligned}
& \mathcal{P}_{\text{int}} \mathcal{P}_{\text{int}} 
\left( h_{r'r} d_{r',1}^\dagger d_{r,2}^\dagger \ket{\text{vac}_{d_1,d_2}} - h_{rr'} d_{r,1}^\dagger d_{r',2}^\dagger \ket{\text{vac}_{d_1,d_2}} \right) = \\
& = -\Bigg[ \frac{1}{2} \cos\theta \sin\theta \sum_{\substack{\widetilde{r} \\ \widetilde{r} \neq r,r'}} (u_{r'\widetilde{r}} - u_{r\widetilde{r}})^2 d_{\widetilde{r},1}^\dagger d_{\widetilde{r},2}^\dagger 
+ \frac{1}{4} \sin^2\theta \sum_{\substack{\dbtilde{r}, \widetilde{r} \\
\dbtilde{r}, \widetilde{r} \neq r,r'; \dbtilde{r} \neq \widetilde{r}}} 
(u_{r'\dbtilde{r}} - u_{r\dbtilde{r}}) (u_{r'\widetilde{r}} - u_{r\widetilde{r}}) \,
d_{\dbtilde{r},1}^\dagger d_{\dbtilde{r},2}^\dagger d_{\widetilde{r},1}^\dagger d_{\widetilde{r},2}^\dagger + \\
& \quad\quad~~ + \frac{1}{4} \sin^2\theta \sum_{\substack{\widetilde{r} \\ \widetilde{r} \neq r,r'}} (u_{r'\widetilde{r}} - u_{r\widetilde{r}})^2 \Bigg] \times 
\left( h_{r'r} d_{r',1}^\dagger d_{r,2}^\dagger \ket{\text{vac}_{d_1,d_2}} - h_{rr'} d_{r,1}^\dagger d_{r',2}^\dagger \ket{\text{vac}_{d_1,d_2}} \right) ~.
\end{aligned}
\end{equation}
Note that after two applications of $\mathcal{P}_{\text{int}}$, the sign between the two terms in the parentheses in the last line is the same as in the first line, and the subsequent application of $\mathcal{P}_\text{kin}$ in the fourth-order calculation will produce ``Cooper pair hopping'' structure similar to that in Eq.~(\ref{eq:Heff2ndorder_Dr}).
The complete calculation gives
\begin{equation}
\begin{aligned}
& \Pi_0 \mathcal{P}_{\text{kin}} \frac{1 - \Pi_0}{-\mathcal{H}_0} \mathcal{P}_{\text{int}} \frac{1 - \Pi_0}{-\mathcal{H}_0} \mathcal{P}_{\text{int}} \frac{1 - \Pi_0}{-\mathcal{H}_0} \mathcal{P}_{\text{kin}} \Pi_0 \, \DD_r^\dagger \ket{\text{vac}_{d_1,d_2}} = \\
& = - \sum_{r'\neq r} \frac{4|h_{rr'}|^2}{(\gamma_r + \gamma_{r'})^3}
\Bigg[ 2 \cos\theta \sin\theta \sum_{\substack{\widetilde{r} \\ \widetilde{r} \neq r,r'}} (u_{r'\widetilde{r}} - u_{r\widetilde{r}})^2 \DD_{\widetilde{r}}^\dagger 
\;+\; \sin^2\theta \sum_{\substack{\dbtilde{r}, \widetilde{r} \\
\dbtilde{r}, \widetilde{r} \neq r,r'; \dbtilde{r} \neq \widetilde{r}}} 
(u_{r'\dbtilde{r}} - u_{r\dbtilde{r}}) (u_{r'\widetilde{r}} - u_{r\widetilde{r}}) \,
\DD_{\dbtilde{r}}^\dagger \, \DD_{\widetilde{r}}^\dagger \; + \\
& \qquad\qquad\qquad\qquad\qquad + \sin^2\theta \sum_{\substack{\widetilde{r} \\ \widetilde{r} \neq r,r'}} (u_{r'\widetilde{r}} - u_{r\widetilde{r}})^2 \Bigg]
\times \left(\DD_r^\dagger \ket{\text{vac}_{d_1,d_2}} - \DD_{r'}^\dagger \ket{\text{vac}_{d_1,d_2}} \right) ~,
\end{aligned}
\label{eq:Heff_4thorder}
\end{equation}
where we have introduced shorthand for the Cooper pair creation operator, $D_r^\dagger := d_{r,1}^\dagger d_{r,2}^\dagger$.
We see that that the last term in the square brackets renormalizes down the effective Cooper pair hopping amplitude of Eq.~(\ref{eq:Heff2ndorder_Dr}).
On the other hand, the first two terms in the square brackets take us outside of the single Cooper pair subspace spanned by $\{\DD_r^\dagger \ket{\text{vac}_{d_1,d_2}}\}$ and instead create an additional one or two Cooper pairs respectively.
The former is the super-Hamiltonian treatment of the renormalization of the diffusion constant by the interactions at order $u^2$ discussed in the main text in Sec.~\ref{subsec:Drenorm}.
On the other hand, the latter terms connect to low-energy states with more Cooper pairs, and they eventually lead to qualitative corrections (i.e., subleading but singular corrections) to the diffusion mode propagator at order $u^4$ of the type discussed in Sec.~\ref{subsec:Dqualcorr}.

As an illustration close to the system studied in the main text, consider a 1d chain with only nearest-neighbor hopping $h_{jj'} = \delta_{j' = j \pm 1} \frac{J}{2}$ and with only nearest-neighbor interaction $u_{jj'} = \delta_{j' = j \pm 1} u_0$ (hence $u_{q=0} = 2u_0$).
Switching to the 1d notation, $r = j \in \mathbb{Z}$, the r.h.s.\ of Eq.~(\ref{eq:Heff_4thorder}) then has only contribution from $r' = j \pm 1$ and reads
\begin{equation}
\begin{aligned}
\DD_j^\dagger \ket{\text{vac}_{d_1,d_2}} \to
\frac{J^2 u_0^2}{4 \gamma^3} \Bigg\{ 
& \Big[ -\sin^2\theta - \sin\theta \cos\theta \, (\DD_{j-1}^\dagger + \DD_{j+2}^\dagger) + \sin^2\theta \, \DD_{j-1}^\dagger \DD_{j+2}^\dagger \Big] \left(\DD_j^\dagger - \DD_{j+1}^\dagger \right) \ket{\text{vac}_{d_1,d_2}} + \\
& \Big[ -\sin^2\theta - \sin\theta \cos\theta \, (\DD_{j-2}^\dagger + \DD_{j+1}^\dagger) + \sin^2\theta \, \DD_{j-2}^\dagger \DD_{j+1}^\dagger \Big] \left(\DD_j^\dagger - \DD_{j-1}^\dagger \right) \ket{\text{vac}_{d_1,d_2}} \Bigg\} ~.
\end{aligned}
\end{equation}
This is then the interaction effect to be added to the action of the second-order term, Eq.~(\ref{eq:Heff2ndorder_Dr}), which on the 1d chain reads:
\begin{equation}
\DD_j^\dagger \ket{\text{vac}_{d_1,d_2}} \to \frac{J^2}{2 \gamma} \left(\DD_j^\dagger - \DD_{j+1}^\dagger + \DD_j^\dagger - \DD_{j-1}^\dagger \right) \ket{\text{vac}_{d_1,d_2}} ~.
\end{equation}
Recall also that the $d$-fermion vacuum is the original double-space fermion state $\ket{\Psi_\theta}$ at density $\rho$, Eq.~(\ref{eq:Psitheta2vacd}).
From Eq.~(\ref{eq:Psitheta_rho}), we have
\begin{equation}
\sin^2\theta = 4 \rho (1 - \rho) ~, \qquad 2\sin\theta \cos\theta = 4 \sqrt{\rho (1 - \rho)} (1 - 2\rho) ~.
\end{equation}
We see that all interaction effects vanish when $\rho \to 0$ or $\rho \to 1$, as expected already working in the original $c_t, c_b$ variables:
For example, near the vacuum of the $c_t, c_b$ fermions, the corresponding density-density interactions clearly have very little action (in particular, $\mathcal{P}_{\text{int}}$ vanishes when acting on any single Cooper pair state on top of this vacuum).
Away from these limits, we see the downwards renormalization of the Cooper pair hopping, and the renormalization is strongest at half-filling where $\sin^2 \theta = 1$.
We also see a new term where the Cooper pair hopping is accompanied with the creation of two additional Cooper pairs nearby (see also schematic effective Hamiltonian discussion below where this term is represented as $b^\dagger b^\dagger b^\dagger b$), and the amplitude of this terms is also strongest near $\rho = 1/2$.
On the other hand, there is another new term where the Cooper pair hopping is accompanied with the creation of one additional Cooper pair (schematically represented as $b^\dagger b^\dagger b$ below), and the amplitude of this term vanishes at half-filling, which is related to the charge conjugation symmetry at $\rho = 1/2$.

To discuss effects of the interactions further, we first note that we can view the Cooper pairs here $D_j^\dagger$ as hard-core bosons and the above effective Hamiltonian actions as taking place in the corresponding hard-core boson Hilbert space.
We can reproduce the above action on the single-boson states by the following effective boson Hamiltonian:
\begin{equation}
\begin{aligned}
\mathcal{P}_{\text{eff}, \text{near-vacuum}} &= \frac{J^2}{2 \gamma} \left(1 - \frac{u_0^2}{2\gamma^2} \sin^2\theta \right) \sum_j (b_j^\dagger b_j + b_{j+1}^\dagger b_{j+1} - b_j^\dagger b_{j+1} - b_{j+1}^\dagger b_j) \; - \\
& - \frac{J^2 u_0^2}{4 \gamma^3} \sin\theta \cos\theta \sum_j (b_j^\dagger b_j + b_{j+1}^\dagger b_{j+1} - b_j^\dagger b_{j+1} - b_{j+1}^\dagger b_j) (b_{j-1}^\dagger + b_{j+2}^\dagger + \hc) \; + \\ 
& + \frac{J^2 u_0^2}{4 \gamma^3} \sin^2\theta \sum_j (b_j^\dagger b_j + b_{j+1}^\dagger b_{j+1} - b_j^\dagger b_{j+1} - b_{j+1}^\dagger b_j) (b_{j-1}^\dagger b_{j+2}^\dagger + \hc) ~.
\end{aligned}
\end{equation}
Here we have changed $D_j^\dagger \to b_j^\dagger$ to emphasize schematic character of this effective Hamiltonian, which is expected to be accurate only near the Cooper pair vacuum, also emphasized in the subscript ``near-vacuum.''
That is, this is not the true effective Hamiltonian in the space with an arbitrary number of Cooper pairs, which we have not derived (e.g., the above schematic Hamiltonian can be missing density-density type interactions of the Cooper pairs, which, however are not important for the single Cooper pair propagation).
Nevertheless, working near the vacuum is appropriate for the study of low-energy excitations near the ground state of interest.
Furthermore, we are anticipating treating $b_j$'s as regular bosons, e.g., when going to Fourier modes below.
In this respect, when ``guessing'' the effective Hamiltonian from the action on the single-boson states, we have also wanted that it should annihilate not only $b_{q=0}^\dagger \ket{\text{vac}_b} \sim \left(\sum_j b_j^\dagger \right) \ket{\text{vac}_b}$ but also any BEC state $\left(b_{q=0}^\dagger \right)^M \ket{\text{vac}_b}$, which is achieved by the factor $b_j^\dagger b_j + b_{j+1}^\dagger b_{j+1} - b_j^\dagger b_{j+1} - b_{j+1}^\dagger b_j$ present in each of the exhibited local terms.

Going to the boson Fourier modes, we have
\begin{equation}
\begin{aligned}
\mathcal{P}_{\text{eff}, \text{near-vacuum}} &= \frac{J^2}{2 \gamma} \left(1 - \frac{u_0^2}{2\gamma^2} \sin^2\theta \right) \sum_q 2 (1 - \cos q) \, b_q^\dagger b_q \; - \\
& - \frac{J^2 u_0^2}{4 \gamma^3} \sin\theta \cos\theta \, \frac{1}{\sqrt{L}} \, \sum_{q, k_1} \left[f(q;k_1)\; b_{k_1}^\dagger b_{q - k_1}^\dagger b_q + \hc \right] \\
& + \frac{J^2 u_0^2}{4 \gamma^3} \sin^2\theta \, \frac{1}{L} \, \sum_{q, k_1, k_2} \left[g(q;k_1,k_2)\; b_{k_1}^\dagger b_{k_2}^\dagger b_{q - k_1 -k_2}^\dagger b_q + \hc \right] ~,
\end{aligned}
\end{equation}
where
\begin{align}
& f(q;k_1) = 4 \sin\frac{q}{2} \left(\sin\frac{k_1}{2} \cos\frac{3k_2}{2} + \sin\frac{k_2}{2} \cos\frac{3k_1}{2} \right)\bigg\vert_{k_2 = q - k_1} 
\approx q^2 ~, \\
& g(q;k_1,k_2) = \frac{4}{3} \sin\frac{q}{2} \left[\sin\frac{k_1}{2} \cos\frac{3(k_2-k_3)}{2} + \sin\frac{k_2}{2} \cos\frac{3(k_3-k_1)}{2} + \sin\frac{k_3}{2} \cos\frac{3(k_1-k_2)}{2} \right]\bigg\vert_{k_3 = q - k_1 - k_2}
\approx \frac{1}{3} q^2 ~.
\end{align}
Here we have fully symmetrized the cubic vertex $f$ (with respect to $k_1$, $k_2$ satisfying $k_1 + k_2 = q$) and the quartic vertex $g$ (with respect to $k_1$, $k_2$, $k_3$ satisfying $k_1 + k_2 + k_3 = q$).
In each case, we have also shown the behavior in the limit of small $q$ and small other momenta, where dependence on these other momenta happens to drop out, which simplifies analysis below.
Crucially, both the cubic and the quartic vertices scale as $q^2$ in each case.

The quadratic term shows the renormalization of the diffusion constant that determines the scaling (magnon dispersion) $\epsilon_q = D q^2$, with
\begin{equation}
D = \frac{J^2}{2\gamma} \left[1 - \frac{u_0^2}{\gamma^2} 2 \rho (1-\rho) \right] ~.
\end{equation}
The fact that the diffusion constant is suppressed by the interactions matches qualitatively the field theory calculation in the main text at $\rho = 1/2$, and also matches the leading correction in the Microscopic Fluctuation Theory (MFT), obtained in Ref.~\cite{MFT_Diffusion}.

The cubic magnon non-conserving term, $b^\dagger b^\dagger b + \hc$, which in our case is present only away from half-filling, has qualitatively the same form as in Ref.~\cite{McRoberts2025exact}.
It is a vertex with amplitude $\sim q^2$, where $q$ is the incoming magnon momentum, and has overall factor $\sim \frac{J^2 u_0^2}{\gamma^3} \sqrt{\rho (1 - \rho)} (1 - 2\rho)$.
Reference~\cite{McRoberts2025exact} calculated contribution to the self-energy from such interactions and obtained scaling
\begin{equation}
\Sigma_{\text{cubic}}(\nu,q) \sim \frac{q^4}{\sqrt{Dq^2 - 2 i\nu}} ~,
\end{equation}
with the overall magnitude scaling with the interaction as $\frac{J^4 u_0^4}{\gamma^6}$.
This also qualitatively matches the scaling of the one-loop correction from interactions obtained in effective field theory treatment in Ref.~\cite{Corrections_to_Diffusion}, which then predicted subleading (but qualitative) modifications of the density autocorrelations $\frac{1}{\sqrt{t}} \to \frac{1}{\sqrt{t}} \left(1 + \frac{A}{\sqrt{t}} \right)$. 

Let us now consider the quartic magnon non-conserving term, which is present at any $\rho$ but is qualitatively the leading correction only at $\rho = 1/2$ where the cubic term is absent.
This vertex has amplitude $\sim q^2 \frac{J^2 u_0^2}{\gamma^3} \rho (1 - \rho)$ and qualitatively matches the field theory calculation of such a vertex at $\rho = 1/2$ in the main text in Sec.~\ref{subsec:Dqualcorr}.
Calculation of the self-energy described in the main text, Fig.~\ref{fig:IR-divergent_contribution}, gives singular contribution
\begin{equation}
\Sigma_{\text{quartic}}(\nu,q) \sim q^4 \ln (D q^2 - 3 i\nu) ~,
\end{equation}
with the overall magnitude scaling with the interaction as $\frac{J^4 u_0^4}{\gamma^6}$.
Qualitatively similar singular scaling was also obtained in the EFT treatment in Ref.~\cite{Corrections_to_Diffusion}, which then predicted modifications of the density autocorrelations $\frac{1}{\sqrt{t}} \to \frac{1}{\sqrt{t}} (1 + B \frac{\log t}{t})$.


\section{$CP^{N-1}$ formulation and Haar's measure}
\label{app:CPN}
In this appendix we show how one can view $CP^1$ formulation as a spinor parametrisation of an arrow on a sphere.
Using this fact, we can construct the path integral using a measure over all possible random states.
Indeed, let us take a random spin-$frac{1}{2}$ state
\begin{equation}
\ket{i} = z_1 \ket{\uparrow} + z_2 \ket{\downarrow}~, \text{~~such that~~}
|z_1|^2 + |z_2|^2 = 1 ~.
\label{CP1}
\end{equation}
We can obtain a resolution of identity as
\begin{equation}
    \mathbb{1}= \mathcal{N}\int d\bar{z}_1 dz_1 d\bar{z}_2 dz_2\;  \delta(|z_1|^2+|z_2|^2-1) \; \ketbra{i}{i} ~.
\end{equation}
We then follow standard construction of the path integral:
\begin{equation}
    K(s,f,t)=\bra{f}e^{-iH\delta t}\mathbb{1}e^{-iH\delta t}...\mathbb{1}e^{-iH\delta t}\ket{s}=\int\mathcal{D}[\bar{z}_i, z_i]\;\delta(|z_1|^2+|z_2|^2-1)\;\exp{\Big[-i\int_0^tdt \braket{\partial_t i|i} + \bra{i}H\ket{i} \Big]}
    \label{pathintegral}
\end{equation}
Now, using Eq.~(\ref{CP1}) for the terms in the Hamiltonian we obtain
\begin{equation}
    \bra{i}\hat{S}^\alpha\ket{i}=\frac{1}{2}\begin{pmatrix} \bar{z}_1, \bar{z}_2\end{pmatrix} \sigma^\alpha \begin{pmatrix} z_1 \\ z_2 \end{pmatrix} ~,
\end{equation}
which is exactly $CP^1$ parametrisation.

One can view this as a Haar's measure over a group $SU(2)$.
To make the connection more explicit, let us parametrize the matrix through complex variables and integrate over all possible matrices that preserve unitarity:
\begin{equation}
    U=\begin{pmatrix} c_1 \ketbra{\uparrow}{\uparrow} & c_2 \ketbra{\uparrow}{\downarrow} \\ c_3 \ketbra{\downarrow}{\uparrow} & c_4\ketbra{\downarrow}{\downarrow}\end{pmatrix},\, \quad dU=\prod_{i=1..4}d\bar{c}_idc_i\delta(U^\dagger U-\mathbb{1)} ~.
\end{equation}
Then, our resolution of identity is immediately seen from the definition of Haar's measure
\begin{equation}
    \mathbb{1}=\mathcal{N}\int dU\, U\ket{\uparrow}\bra{\uparrow}U^\dagger = \mathcal{N} \int d\bar{c}_1 d\bar{c}_2dc_1dc_2\, \delta(|c_1|^2+|c_2|^2-1) \ket{i}\bra{i} ~.
\end{equation}
This construction is naturally generalizable to higher number of components and corresponds to the $CP^{N-1}$ formulation.

The fact that the breaking of $SU(2)$ symmetry results into a quadratically dispersing mode is due to the presence of the Wess-Zumino term.
It is useful to revisit how to obtain it from 
\begin{equation}
    \int \mathcal{D}[\bar{z}_1, z_1] \mathcal{D}[\bar{z}_2, z_2]e^{\int dt [\bar{z}_1\partial_tz_1 + \bar{z}_2\partial_tz_2]}\delta(\bar{z}_1z_1+\bar{z}_2z_2 - 1) ~.
\end{equation}
One can do a variable transformation, such that
\begin{equation}
    \begin{pmatrix}
        z_1 \\ z_2
    \end{pmatrix}
    = \sqrt{\rho}\hat{U}
    \begin{pmatrix}
        1 \\ 0
    \end{pmatrix}, \quad
    \begin{pmatrix}
        \bar{z}_1 & \bar{z}_2
    \end{pmatrix}
    = \sqrt{\rho}
    \begin{pmatrix}
        1 & 0
    \end{pmatrix} \hat{U}^{-1} ~,
\end{equation}
where $\hat{U}=e^{-i\frac{\phi}{2}\sigma_3}e^{-i\frac{\theta}{2}\sigma_2}e^{-i\frac{\psi}{2}\sigma_3}$ is an element of the $SU(2)$ group.
Our path integral then turns into
\begin{equation}
    \int \mathcal{D}\rho \mathcal{D}Ue^{\int dt \begin{pmatrix} 1 & 0 \end{pmatrix}[\rho \hat{U}^{-1}\partial_t\hat{U} + \frac{1}{2}\partial_t\rho \hat{I}]\begin{pmatrix} 1 \\ 0 \end{pmatrix}}\delta(\rho - 1) ~.
\end{equation}
Integrating out the $\rho$ field, we are left with $\begin{pmatrix} 1 & 0 \end{pmatrix}[\hat{U}^{-1}\partial_t\hat{U} ]\begin{pmatrix} 1 \\ 0 \end{pmatrix}$.
One can show that
\begin{equation}
    \begin{pmatrix} 1 & 0 \end{pmatrix}[\hat{U}^{-1}\partial_t\hat{U} ]\begin{pmatrix} 1 \\ 0 \end{pmatrix}=\begin{pmatrix} 1 & 0 \end{pmatrix}\sigma_1 \sigma_1[\hat{U}^{-1}\partial_t\hat{U} ] \sigma_1 \sigma_1\begin{pmatrix}1 \\ 0 \end{pmatrix}=\begin{pmatrix} 0 & 1 \end{pmatrix}[\hat{U}\partial_t\hat{U}^{-1} ]\begin{pmatrix} 0 \\ 1 \end{pmatrix} = -\begin{pmatrix} 0 & 1 \end{pmatrix}[\hat{U}^{-1}\partial_t\hat{U} ]\begin{pmatrix} 0 \\ 1 \end{pmatrix} ~.
\end{equation}
Then our action turns into
\begin{equation}
    S_{eff}=\frac{1}{2}\text{Tr}[\sigma_3\hat{U}^{-1}\partial_t\hat{U}]= \Gamma[n] ~,
\end{equation}
which is exactly the Wess-Zumino term for a spin-$\frac{1}{2}$.

\section{Some details of the super-Hamiltonians in spin-1/2 models}
\subsection{Transformation to alternative good variables and relation to rung spin/pseudospin operators}\label{appendix:good_variables}

In the main text, we analyzed the super-Hamiltonian in Eq.~(\ref{eq:superH4spinhalf}) in the field theory language using CP$^{N-1}$ formulation.
Here we provide an alternative description using somewhat different variables working directly in the spin language on the bilayer.
While the main physics of the ground states and low-energy excitations is described equally well by both approaches, the alternative description uses unconstrained variables and may have some technical potential for future uses.

Recapping the setup from the main text, for each physical site, working in the double space formulation for operators, we have two spin-1/2 degrees of freedom, described by independent Pauli matrices $\vec{\sigma}_t = (X_t, Y_t, Z_t)$ and $\vec{\sigma}_b = (X_b, Y_b, Z_b)$.
We now introduce two new independent spin-1/2 degrees of freedom defined by $\vec{\sigma}_{\mathrm{I}} = (\XI, \YI, \ZI)$ and $\vec{\sigma}_{\mathrm{II}} = (\XII, \YII, \ZII)$:
\begin{equation}
\begin{aligned}
& \XI = X_t X_b ~, \quad 
\YI = Y_t X_b ~, \quad 
\ZI = Z_t ~; \\
& \XII = X_b ~, \quad 
\YII = Z_t Y_b ~, \quad 
\ZII = Z_t Z_b ~.
\end{aligned}
\end{equation} 
We will see that they are particularly good variables for describing the ground states and low-energy properties of the super-Hamiltonian.
Note that we can think of them as describing two qubits in tensor product, i.e., with no additional constraints, as will be clear from explanations on their construction below.

It is easy to check that $\vec{\sigma}_{\mathrm{I}}$ and $\vec{\sigma}_{\mathrm{II}}$ commute with each other and individually obey the Pauli algebra.
It is also easy to verify the following identification of states, labeled by the eigenvalues of $Z_t, Z_b$ on one side and of $\ZI, \ZII$ on the other side:
\begin{equation}
\begin{aligned}
& \ket{\up_t, \up_b} = \ket{\up_{\mathrm{I}}, \up_{\mathrm{II}}} ~, \quad
\ket{\dn_t, \dn_b} = \ket{\dn_{\mathrm{I}}, \up_{\mathrm{II}}} ~, \\
& \ket{\up_t, \dn_b} = \ket{\up_{\mathrm{I}}, \dn_{\mathrm{II}}} ~, \quad
\ket{\dn_t, \up_b} = \ket{\dn_{\mathrm{I}}, \dn_{\mathrm{II}}} ~.
\end{aligned}
\end{equation}
We make this change of variables so that the subspace formed by ``composite spins''---$\text{span}\{ \ket{\up_t, \up_b}, \,
\ket{\dn_t, \dn_b} \}$---corresponds to $\ZII = +1$ eigenvalue, i.e., $\vec{\sigma}_{\mathrm{II}}$ polarized in the $+\hat{z}$ direction.

It is convenient to also have the inverse transformation, which in terms of the Pauli operators reads:
\begin{equation}
\begin{aligned}
& X_t = \XI \XII ~, \quad
Y_t = \YI \XII ~, \quad
Z_t = \ZI ~; \\
& X_b = \XII ~, \quad
Y_b = \ZI \YII ~, \quad
Z_b = \ZI \ZII ~.
\end{aligned}
\end{equation} 
We can now easily translate expressions from the top/botom layer spin variables to the new spin variables.

\subsection{The super-Hamiltonian in terms of the alternative variables}
We will use the super-Hamiltonian in Eq.~(\ref{eq:superH4spinhalf}) as our main example and will build upon it.
For the on-site ``$Z$-field'' generators, we obtain:
\begin{equation}
\mathcal{L}_{Z_j}^2 = 2 (1 - Z_{j,\mathrm{II}}) ~.
\end{equation}
Such onsite terms with coupling $h > 0$ lead to composite spins as low-energy degrees of freedom~\cite{Moudgalya2023Symm2GS}.
In the new variables, this corresponds to $Z_{j,\mathrm{II}} = +1$, which is then the candidate low-energy space.
This is exact for these terms but in general is not exact for all states in this sector; however, it is always exact for the ground states.

For the two-site ``$XXZ$-interaction'' generators, we obtain:
\begin{equation}
\mathcal{L}_{XXZ_{jk}}^2 = 2 \Big[2 - (1 + Z_{j,\mathrm{II}} Z_{k,\mathrm{II}}) \, \vec{\sigma}_{j,\mathrm{I}} \cdot \vec{\sigma}_{k,\mathrm{I}} \Big]
+ 2 \Delta^2 (1 - Z_{j,\mathrm{II}} Z_{k,\mathrm{II}})
- 2 \Delta (X_{j,\mathrm{II}} X_{k,\mathrm{II}} + Y_{j,\mathrm{II}} Y_{k,\mathrm{II}}) \, (1 + \vec{\sigma}_{j,\mathrm{I}} \cdot \vec{\sigma}_{k,\mathrm{I}}) ~.
\end{equation}
Let us consider first the case $\Delta = 0$, which was already studied in Ref.~\cite{Moudgalya2023Symm2GS}.
We already know from the $h > 0$ on-site terms that the ground state has type-II spins polarized in the $+\hat{z}$ direction, $Z_{j,\mathrm{II}} = +1, \forall j$.
In this ``composite spin'' space, the Hamiltonian controlling the type-I spins is the ferromagnetic Heisenberg interaction, $J_{jk} 4 \big[1 - \vec{\sigma}_{j,\mathrm{I}} \cdot \vec{\sigma}_{k,\mathrm{I}} \big]$.
The ground state manifold is exactly specified by $\ket{\text{FM}}_{\mathrm{I}} \otimes \ket{ \{Z_{j,\mathrm{II}} = +1\}}_{\mathrm{II}}$, where $\ket{\text{FM}}$ is any state in the $(L+1)$-dimensional ferromagnetic ground state manifold of spin-I's.
Note that the considered on-site and two-site terms with $\Delta = 0$ have more conservation laws than expected in general: 
They conserve each $Z_{i,\mathrm{II}}$ and also the total SU(2) spin of the type-I spins.
We can remove these extraneous conservation laws by adding additional generators.
However, the above ground state manifold remains unchanged, as it is already equal to what we expect in the general case; hence, already with these generators we expect fairly generic results for the hydrodynamic tails, as discussed in Ref.~\cite{Moudgalya2023Symm2GS}.
The above specification of the ground state manifold of the super-Hamiltonian as the ferromagnet of the type-I spins and the gapped paramagnet of the type-II spins is the precise meaning of the Strong-to-Weak Spontaneous Symmetry Breaking in this system.

Turning to general $\Delta$ case, such two-site terms already allow dynamics of the type-II spins, i.e., $Z_{i,\mathrm{II}}$ are no longer conserved.
There is still some extraneous property in that the new terms containing $\Delta$ annihilate the $\{Z_{i,\mathrm{II}} = +1 \}$ sector, hence the full super-Hamiltonian term preserves this sector, while this is not expected to be true in general.
Furthermore, in the subspace defined by $\{Z_{i,\mathrm{II}} = +1 \}$, this reduces to the same SU(2)-symmetric Heisenberg ferromagnetic term for the type-I spins as in the $\Delta = 0$ case.
Such extraneous SU(2) symmetry for the type-I spin Hamiltonian after restricting to the $\{Z_{i,\mathrm{II}} = +1 \}$ sector is actually required for two-site terms:
Any two-site Hermitian operator that annihilates the two-site ferromagnetic manifold---spanned by the triplet states on the two sites---must be proportional to the singlet projector, which is proportional to $1 - \vec{\sigma}_j \cdot \vec{\sigma}_k$.

As a side note, we can take this super-Hamiltonian all the way to $\Delta = 1$, where the two-site terms become
\begin{equation}
\mathcal{L}_{XXX_{jk}}^2 = 2 \Big[4 - 
(1 + \vec{\sigma}_{j,\mathrm{II}} \cdot \vec{\sigma}_{k,\mathrm{II}}) \,
(1 + \vec{\sigma}_{j,\mathrm{I}} \cdot \vec{\sigma}_{k,\mathrm{I}}) \Big] ~.
\end{equation}
This has the structure of a ``spin-orbital'' Kugel-Khomski model at a special high-symmetry point with SU(4) symmetry.
In fact, this is SU(4) ferromagnetic interaction that appeared in the discussion of hydrodynamics tails in systems with SU(2) physical spin symmetry in Ref.~\cite{Moudgalya2023Symm2GS} (of course, such physical SU(2) symmetry also requires $h = 0$, while $h > 0$ always gaps the type-II spins).

We now return to the generic U(1) symmetry case and the issue of extraneous symmetries in the above specific super-Hamiltonian.
To break the extraneous SU(2) symmetry for the type-I spins, we can consider three-site generators.
As an example, assuming $j, k, \ell$ are distinct, consider generator $g_{jk\ell} = (X_j X_k + Y_j Y_k) (1 + a Z_\ell)$.
A tedious but straightforward calculation gives:
\begin{equation}
\begin{aligned}
\mathcal{L}_{g_{jk\ell}}^2 &= 2(1 + a^2) \left[ 2 - (1 + Z_{j,\mathrm{II}} Z_{k,\mathrm{II}}) \; \vec{\sigma}_{j,\mathrm{I}} \cdot \vec{\sigma}_{k,\mathrm{I}} \right] - 2 a^2 (X_{j,\mathrm{I}} X_{k,\mathrm{I}} + Y_{j,\mathrm{I}} Y_{k,\mathrm{I}}) (Z_{\ell,\mathrm{II}} - 1) \\
& + 4 a \left[ 1 - Z_{j,\mathrm{I}} Z_{k,\mathrm{I}} + (1 - Z_{j,\mathrm{I}} Z_{k,\mathrm{I}} Z_{j,\mathrm{II}} Z_{k,\mathrm{II}}) Z_{\ell,\mathrm{II}} \right] Z_{\ell,\mathrm{I}} - 2 a (1 + Z_{j,\mathrm{II}} Z_{k,\mathrm{II}}) (X_{j,\mathrm{I}} X_{k,\mathrm{I}} + Y_{j,\mathrm{I}} Y_{k,\mathrm{I}}) Z_{\ell,\mathrm{I}} (1 + Z_{\ell,\mathrm{II}}) ~.
\end{aligned}
\end{equation}
In the $\{Z_{i,\mathrm{II}} = +1 \}$ sector, this acts as
\begin{equation}
\mathcal{L}_{g_{jk\ell}}^2|_{\text{comp.}} = 4(1 + a^2) \left[ 1 - \vec{\sigma}_{j,\mathrm{I}} \cdot \vec{\sigma}_{k,\mathrm{I}} \right]
+ 8 a \left[ 1 - \vec{\sigma}_{j,\mathrm{I}} \cdot \vec{\sigma}_{k,\mathrm{I}} \right] Z_{\ell,\mathrm{I}} ~,
\end{equation}
which manifestly breaks the SU(2) of the type-I spins, showing indeed that this was extraneous.
As expected, the way this SU(2) is removed is such that the ferromagnetic manifold is still annihilated by this term.

For $a = -1$, the above $g_{jk\ell}$ term can be viewed as a constrained hopping problem---the particle can hop between $j$ and $k$ only if the state at $\ell$ is $\dn$.
The corresponding super-Hamiltonian term is
\begin{equation}
\mathcal{L}_{g_{jk\ell}}^2|_{\text{comp.}} = 8 \left[1 - \vec{\sigma}_{j,\mathrm{I}} \cdot \vec{\sigma}_{k,\mathrm{I}} \right] (1 - Z_{\ell,\mathrm{I}}) ~,
\end{equation}
which has the same form as in Ref.~\cite{McRoberts2025exact}.
This generator still has extraneous property that the super-Hamiltonian acts within the $Z_{i,\mathrm{II}} = +1$ sector, but it is already generic enough as far as the spin-I's are concerned.
It can therefore be used to start studying ``interaction effects'' effects on the diffusion propagator, i.e., effects beyond the exactly solvable diffusion propagator discussed earlier for the two-site generators.
Reference~\cite{McRoberts2025exact} has already explored such effects in the context of spin-$\frac{1}{2}$ systems, while in this work we focus on the fermionic systems and connection with the results obtained from the effective field theory \cite{Corrections_to_Diffusion}.
\end{document}